\documentclass[a4paper,fleqn]{cas-sc}

\usepackage[numbers,sort&compress]{natbib}
\usepackage{subcaption}
\usepackage{graphicx}
\usepackage{float}
\usepackage{placeins}

\usepackage{amsmath}
\usepackage{booktabs}
\usepackage{adjustbox}
\usepackage{booktabs}
\usepackage{algorithm}
\usepackage{algpseudocode}
\usepackage{comment}
\algrenewcommand{\algorithmicrequire}{\textbf{Initial:}}
\algrenewcommand{\algorithmicensure}{\textbf{Output:}}

\allowdisplaybreaks

\graphicspath{{figs/}}

\newdefinition{rmk}{Remark}

\def\tsc#1{\csdef{#1}{\textsc{\lowercase{#1}}\xspace}}
\tsc{WGM}
\tsc{QE}
\tsc{EP}
\tsc{PMS}
\tsc{BEC}
\tsc{DE}

\begin{document}

\let\WriteBookmarks\relax
\def\floatpagepagefraction{1}
\def\textpagefraction{.001}
\shorttitle{Low-storage CFV with EKI optimization}
\shortauthors{Y. Shi et~al.}

\title [mode = title]{A low-storage compact finite volume method on unstructured grids with ensemble Kalman inversion-based optimization}                      
%
%

\author[1]{Yanqing Shi}[
        orcid=0009-0007-7117-5528
]
\ead{shiyq@csrc.ac.cn}
\credit{Writing–original draft, Visualization, Software, Methodology, Investigation}

\affiliation[1]{organization={Mechanics Division, Beijing Computational Science Research Center},
                city={Beijing},
                postcode={100193}, 
                country={China}}

\author[1]{Qian Wang}[
orcid=0000-0001-5409-1663]
\cormark[1]
\ead{qian.wang@csrc.ac.cn}
\credit{Writing –review \& editing, Supervision,  Resources, Project administration, Methodology, Investigation, Funding acquisition, Conceptualization}

\cortext[cor1]{Corresponding author}



\begin{abstract}
High-order variational finite volume (VFV) methods achieve high-order accuracy on compact stencils but can incur substantial memory overhead due to the storage of reconstruction matrices. In this work, we propose a low-storage VFV method for compressible flows on unstructured grids and develop an optimization framework to improve its computational efficiency and robustness. The proposed reconstruction replaces interfacial jump integrals in the global cost function with jump functions evaluated exclusively at interface centers. By exploiting the sparsity of the basis function derivatives, the right-hand side of the reconstruction equations can be evaluated efficiently on the fly, substantially reducing matrix storage requirements. On three-dimensional hexahedral meshes, reconstruction matrix storage is reduced by up to $85.7\%$, with no additional computational cost observed relative to the full-matrix implementation. Furthermore, we optimize the derivative weights of the low-storage reconstruction using ensemble Kalman inversion (EKI). The optimization minimizes a weighted sum of the products of solution error and CPU time obtained from long-time simulations of linear advection on high- and low-quality meshes. A wave packet spanning a broad range of wavenumbers is used as the initial condition to assess the combined effects of numerical dispersion and dissipation in a single simulation. Numerical results for two- and three-dimensional benchmark problems demonstrate that the optimized low-storage VFV method is robust and achieves a more favorable balance between accuracy and computational cost than both the reference and non-optimized schemes.
\end{abstract}


\maketitle

\section{Introduction}

Over recent decades, a variety of high-order methods have been developed for flow simulations on unstructured grids. These include high-order finite volume (FV)~\cite{ollivier1997quasi,dumbser2007quadrature,wang2017compact,nishikawa2023efficient}, discontinuous Galerkin (DG)~\cite{reed1973triangular,cockburn2001runge}, hybrid FV/DG~\cite{dumbser2008unified,li2022reconstructed,zhang2012class}, residual distribution (RD)~\cite{abgrall2003construction}, and flux reconstruction (FR)~\cite{huynh2007flux,vincent2011new,wang2009unifying} methods.
Compared with the second-order FV methods~\cite{van1997towards,aftosmis1995behavior,haselbacher2000accurate} widely used in commercial and open-source computational fluid dynamics (CFD) codes, high-order methods offer higher formal orders of accuracy and exhibit lower numerical dissipation and dispersion while retaining the geometric flexibility of unstructured grids. These advantages are particularly valuable for time-resolved and multiscale simulations, including direct numerical simulation (DNS) and large eddy simulation (LES) of turbulent flows, as well as computational aeroacoustics (CAA). In these applications, high-order methods have demonstrated considerable potential to achieve a prescribed level of accuracy at a lower computational cost than conventional low-order methods.

Large reconstruction stencils constitute a major bottleneck in the development of high-order FV methods on unstructured grids~\cite{abgrall2011construction,zhang2012class,li2014efficient}. To overcome this limitation of traditional high-order FV methods~\cite{abgrall1994essentially,ollivier1997quasi,dumbser2007quadrature}, compact high-order FV methods~\cite{wang2016compact1,wang2016compact2,wang2017compact,zhang2019compact} have been developed that achieve high-order accuracy using a reconstruction stencil comprising only the target cell and its face neighbors.
A representative example is variational reconstruction~\cite{wang2017compact}, in which a piecewise polynomial approximation to the solution is obtained by minimizing a global cost function defined as the sum of interfacial jump integrals (IJIs). Each IJI measures the jumps in the reconstructed solution and its spatial derivatives across a cell interface. The weights assigned to the derivative jump terms, referred to as derivative weights, are free parameters of the reconstruction. Minimizing the cost function with respect to the unknown polynomial coefficients yields a linear system that can be solved using iterative methods such as block Gauss--Seidel to preserve the compact data structure. To maintain computational efficiency, the reconstruction iteration is coupled with the inner iteration of the dual-time stepping procedure~\cite{wang2016compact2}.
Despite its compact stencil and nonsingular reconstruction system~\cite{wang2017compact}, variational reconstruction can incur substantial memory overhead. Direct evaluation of the right-hand side (RHS) of the reconstruction equations for each cell requires computing the spatial derivatives of the reconstruction polynomials in its face neighbors at multiple quadrature points on each shared interface. To avoid repeating these expensive operations at every reconstruction iteration, the RHS is expressed in terms of matrix--vector products, with the associated matrices precomputed and stored during initialization. This strategy improves computational efficiency at the expense of substantial memory consumption. For example, cubic reconstruction on a hexahedral mesh containing $10^7$ cells requires approximately $188$~GiB of memory for the reconstruction matrices alone in double precision.

To reduce this memory overhead, we propose a low-storage variational reconstruction. In the global cost function, each IJI is replaced by an interfacial jump function that measures jumps in the reconstructed solution and its spatial derivatives only at the interface center. This eliminates the need to evaluate these jumps at multiple quadrature points. Furthermore, the sparsity of the basis function derivatives allows the derivatives of the reconstruction polynomials to be evaluated efficiently at interface centers. Consequently, the RHS of the reconstruction equations can be computed efficiently on the fly, eliminating the need to precompute and store the associated matrices. For example, on a three-dimensional hexahedral mesh, the number of stored matrices per cell decreases from seven to one, reducing reconstruction matrix storage by up to $85.7\%$.
The proposed variational reconstruction based on the interfacial jump function admits both low-storage and full-matrix implementations. Numerical results show that the low-storage implementation achieves these substantial memory savings without incurring any additional computational cost relative to its full-matrix counterpart.

In low-storage variational reconstruction, the derivative weights are free parameters defined at cell interfaces that control the relative contributions of the jump terms. Although different choices of these weights preserve the $k$-exactness of the reconstruction and the formal order of accuracy of the resulting FV scheme, they can significantly affect numerical errors, convergence, and robustness. In particular, the derivative weights influence both the reconstructed solution and the conditioning of the linear reconstruction system. 
Several studies have investigated the optimization of derivative weights for variational reconstruction. In~\cite{huang2022high}, the derivative weights were optimized by minimizing dispersion and dissipation errors derived through Fourier analysis on structured meshes. However, this approach cannot be directly extended to general unstructured meshes. To overcome this limitation, Zhou et al.~\cite{zhou2024machine} trained an artificial neural network (ANN) to predict optimal derivative weights at individual interfaces from the geometry of the two adjacent cells. Inspired by spectral optimization, they trained the ANN by minimizing numerical errors in the solution of the linear advection equation on a set of generated compact stencils, using sinusoidal waves of various wavenumbers as initial conditions.
However, their training procedure advances the variational FV solver by only a single small time step on each stencil. Consequently, the optimization focuses primarily on short-term accuracy and does not directly account for computational efficiency or robustness in practical long-time simulations. These considerations are particularly important for variational reconstruction because its implicit nature makes computational efficiency sensitive to the convergence rate of the coupled reconstruction and time-integration procedure. This motivates the development of an optimization framework for low-storage variational reconstruction that explicitly accounts for accuracy, computational efficiency, and robustness in long-time simulations.

To balance accuracy, computational efficiency, and robustness in long-time simulations, we propose an \emph{a posteriori} optimization framework for low-storage variational reconstruction based on ensemble Kalman inversion (EKI) \cite{iglesias2013ensemble}. Inspired by spectral optimization, we evaluate candidate derivative weights through long-time simulations of the linear advection equation on unstructured meshes, using a wave packet as the initial condition. The wave packet comprises sinusoidal modes spanning a broad range of wavenumbers, allowing the combined effects of dispersion and dissipation to be assessed in a single simulation. A numerical scheme is considered more efficient if it achieves a prescribed accuracy at a lower computational cost or higher accuracy at a fixed computational cost. To capture this trade-off, we define the loss on each mesh as the product of the solution error and the CPU time. To account for robustness to mesh distortion, we perform simulations on both high- and low-quality meshes and define the overall loss as a weighted sum of the losses on the two meshes.
Because CPU time is measured using operating-system timing functions, its dependence on the derivative weights cannot be evaluated directly through standard automatic differentiation. Discrete changes in the number of solver iterations and fluctuations in runtime further complicate gradient estimation, motivating the use of derivative-free optimization. Moreover, the meshes used for optimization do not provide sufficient geometric diversity to train a neural network that reliably predicts derivative weights from local mesh geometry. We therefore use EKI to optimize a set of derivative weights shared by all cell interfaces for each mesh type. EKI estimates the relationship between the parameters and model outputs through ensemble-based cross-covariances, providing update directions without requiring explicit derivatives. It requires only forward model evaluations, which can be performed in parallel across ensemble members~\cite{iglesias2013ensemble,schillings2017analysis,weissmann2022gradient,chada2018parameterizations}.
Numerical results for a range of benchmark problems demonstrate that the optimized low-storage VFV scheme substantially improves both computational efficiency and robustness over the reference and non-optimized schemes, confirming the effectiveness of the proposed EKI-based optimization framework.

The remainder of this paper is organized as follows. Section~\ref{sec:low-storage-vfv} presents the low-storage variational finite volume method on unstructured grids. Section~\ref{sec:EKI-optimization} describes the EKI-based framework for optimizing the derivative weights. Section~\ref{Numerical results} presents the numerical results, and Section~\ref{sec:conclusion} summarizes the main conclusions and outlines directions for future work.

\section{Low-storage compact high-order finite volume method on unstructured grids}
\label{sec:low-storage-vfv}
\subsection{Semi-discrete finite-volume scheme}
Compressible inviscid flows are governed by the Euler equations, which express the conservation of mass, momentum, and total energy. In conservative form, these equations read
\begin{equation}\label{governing_equation}
    \frac{\partial \mathbf{U}}{\partial t} + \nabla \cdot \mathbf{F} = 0,
\end{equation}
where $\mathbf{U}$ is the vector of conservative variables and $\mathbf{F}$ is the inviscid flux tensor, defined as
\begin{equation*}
    \mathbf{U} =
    \begin{pmatrix}
        \rho \\
        \rho \mathbf{u} \\
        \rho E
    \end{pmatrix},
    \qquad
    \mathbf{F} =
    \begin{pmatrix}
        \rho \mathbf{u} \\
        \rho \mathbf{u} \otimes \mathbf{u} + p\mathbf{I} \\
        (\rho E + p)\mathbf{u}
    \end{pmatrix}.
\end{equation*}
Here, $\rho$, $p$, and $\mathbf{u}$ denote the density, pressure, and velocity, respectively, and $\mathbf{I}$ is the identity tensor. For a calorically perfect gas, the specific total energy $E$ is given by
\begin{equation*}
    E = \frac{p}{(\gamma-1)\rho} + \frac{1}{2}\mathbf{u}\cdot\mathbf{u},
\end{equation*}
where $\gamma$ is the ratio of specific heats. The temperature $T$ is obtained from the ideal-gas equation of state,
\begin{equation}\label{equation-of-state}
    p = \rho R T,
\end{equation}
where $R = (\gamma-1)C_p/\gamma$ is the specific gas constant and $C_p$ is the specific heat capacity at constant pressure.


A cell-centered finite volume scheme on unstructured grids is used to solve the compressible Euler equations.
The computational domain $\Omega$ is partitioned into $N$ non-overlapping control volumes, also referred to as elements or cells, such that $\Omega = \bigcup_{i=1}^{N} \Omega_i$.
Integrating \eqref{governing_equation} over the control volume $\Omega_i$ and applying the divergence theorem yields the cell-averaged evolution equation
\begin{equation}\label{integral}
    \frac{\mathrm{d}\overline{\mathbf{U}}_i}{\mathrm{d}t}
    = -\frac{1}{\overline{\Omega}_i}
    \oint_{\partial \Omega_i} \mathbf{F}\cdot\mathbf{n}\,\mathrm{dA},
\end{equation}
where
\[
    \overline{\mathbf{U}}_i
    = \frac{1}{\overline{\Omega}_i}
    \int_{\Omega_i} \mathbf{U}(\mathbf{x},t)\,\mathrm{dV}
\]
is the cell-averaged vector of conservative variables, $\overline{\Omega}_i$ is the volume of $\Omega_i$, $\partial\Omega_i$ is its boundary, and $\mathbf{n}$ is the outward unit normal to $\partial\Omega_i$. 
The cell averages $\{\overline{\mathbf{U}}_i\}_{i=1}^{N}$ constitute the degrees of freedom (DOFs) of the finite volume discretization.
The flux integral on the right-hand side of \eqref{integral} is approximated using Gaussian quadrature:
\begin{equation}\label{Gauss}
    \oint_{\partial \Omega_i} \mathbf{F}\cdot\mathbf{n}\,\mathrm{d}A
    \approx
    \sum_{f\in\partial\Omega_i}
    A_f \sum_{g=1}^{N_g}\omega_g
    \mathbf{F}\bigl(\mathbf{U}(\mathbf{x}_{f,g})\bigr)
    \cdot\mathbf{n}_f,
\end{equation}
where $A_f$ and $\mathbf{n}_f$ are the area and outward unit normal of face $f$, respectively. Here, $N_g$ is the number of quadrature points, and $\mathbf{x}_{f,g}$ and $\omega_g$ denote the position and normalized weight of the $g$-th quadrature point, respectively.

\begin{figure}
    \centering
    \includegraphics[width=.26\textwidth]{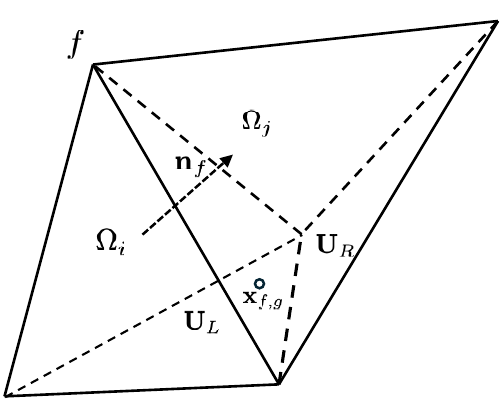}
    \caption{Riemann problem on cell interface.}
    \label{Riemann}
\end{figure}

To evaluate the fluxes at the quadrature points, a piecewise polynomial approximation to the solution is reconstructed from the cell averages using the procedure described in Section~\ref{low}. At each quadrature point $\mathbf{x}_{f,g}$ on the interface between cells $\Omega_i$ and $\Omega_j$, the left and right states, $\mathbf{U}_L$ and $\mathbf{U}_R$, are obtained by evaluating the reconstruction polynomials in $\Omega_i$ and $\Omega_j$, respectively. Since the reconstructed solution is generally discontinuous across cell interfaces, the numerical flux is determined by approximately solving a local Riemann problem at each quadrature point, as illustrated in Figure~\ref{Riemann}. We use Roe's approximate Riemann solver~\cite{roe1981approximate}, which gives
\begin{equation}\label{flux}
    \mathbf{F}\left(\mathbf{U}\left(\mathbf{x}_{f,g}\right)\right)
    \cdot\mathbf{n}_f
    \approx
    \widetilde{\mathbf{F}}
    \left(\mathbf{U}_L,\mathbf{U}_R,\mathbf{n}_f\right)
    =
    \frac{1}{2}
    \left[
        \mathbf{F}\left(\mathbf{U}_L\right)
        +
        \mathbf{F}\left(\mathbf{U}_R\right)
    \right]\cdot\mathbf{n}_f
    -
    \frac{1}{2}
    \left|\widetilde{A}_n\right|
    \left(\mathbf{U}_R-\mathbf{U}_L\right).
\end{equation}
Here, $\widetilde{A}_n$ is the normal flux Jacobian evaluated at the Roe-averaged state, and $\left|\widetilde{A}_n\right|$ denotes its spectral absolute value, modified using the entropy fix of Sanders et al.~\cite{sanders1998multidimensional}.

Substituting the quadrature approximation \eqref{Gauss} and numerical flux \eqref{flux} into \eqref{integral} yields the semi-discrete system of ordinary differential equations (ODEs)
\begin{equation}\label{semi_discrete}
    \frac{\mathrm{d}\overline{\mathbf{U}}_i}{\mathrm{d}t}
    = \mathbf{R}_i,
    \qquad i=1,\ldots,N,
\end{equation}
where $\mathbf{R}_i$ is the residual associated with cell $\Omega_i$, defined by
\begin{equation*}
    \mathbf{R}_i =
    -\frac{1}{\overline{\Omega}_i}
    \sum_{f\in\partial\Omega_i}
    A_f\sum_{g=1}^{N_g}\omega_g
    \widetilde{\mathbf{F}}
    \left(
        \mathbf{U}_L\left(\mathbf{x}_{f,g}\right),
        \mathbf{U}_R\left(\mathbf{x}_{f,g}\right),
        \mathbf{n}_f
    \right).
\end{equation*}
This system is advanced in time using the time-integration method described in Section~\ref{time}.


\subsection{Conventional variational reconstruction}\label{con_VR}

\begin{figure}
	\centering
	\includegraphics[width=.27\textwidth]{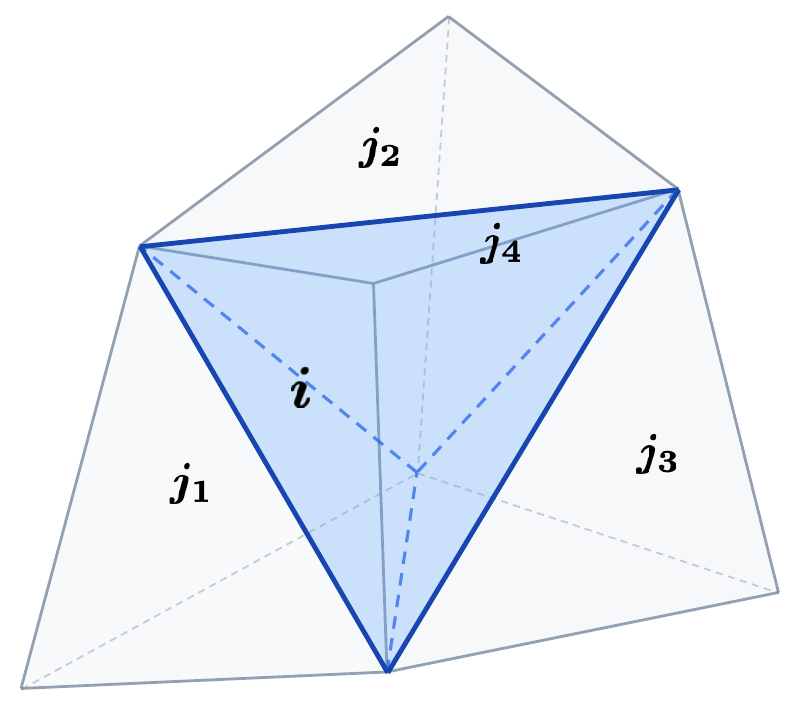}
	\caption{Compact reconstruction stencil.}
	\label{stencil}
\end{figure}

This subsection presents a variational reconstruction~\cite{wang2017compact} that can achieve arbitrarily high orders of accuracy using a compact stencil comprising only the target cell and its face neighbors. For a tetrahedral cell $i$, this stencil is denoted by $S_i=\{i,j_1,j_2,j_3,j_4\}$, as illustrated in Figure~\ref{stencil}. 
By avoiding large reconstruction stencils, this approach addresses the associated challenges in numerical stability and computational efficiency, thereby overcoming a major bottleneck in the development of high-order finite volume methods on unstructured grids~\cite{abgrall2011construction,zhang2012class,li2014efficient}.

In general, high-order finite volume methods reconstruct the conservative variables component by component. Therefore, for simplicity, the reconstruction procedure is described for a single component of the conservative variable vector $\mathbf{U}(x,y,z)$, denoted by $u(x,y,z)$.
Within each control volume \(\Omega_i\), the reconstructed solution is represented by a polynomial of degree \(k\),
\begin{equation}\label{reconst-polynomial}
	u_i(x,y,z)
	=
	\overline{u}_i
	+
	\sum_{l=1}^{N_c(k)}
	u_i^l \varphi_{l,i}(x,y,z),
\end{equation}
where $\left\{u_i^l\right\}_{l=1}^{N_c(k)}$ are the unknown polynomial coefficients. For a three-dimensional polynomial of degree \(k\), the number of nonconstant basis functions is
$
	N_c(k)=(k+1)(k+2)(k+3)/6-1.
$
To ensure that the reconstruction preserves the prescribed cell average, the basis functions are constructed to have zero mean over \(\Omega_i\). Specifically,
\begin{equation}
	\varphi_{l,i}
	=
	\delta x_i^{p_l}\delta y_i^{q_l}\delta z_i^{r_l}
	-
	\overline{
		\delta x_i^{p_l}\delta y_i^{q_l}\delta z_i^{r_l}
	},
\end{equation}
where the normalized local coordinates and the corresponding cell-averaged monomial are defined as
\begin{equation}
	\delta x_i=\frac{x-x_i}{\Delta x_i},\qquad
	\delta y_i=\frac{y-y_i}{\Delta y_i},\qquad
	\delta z_i=\frac{z-z_i}{\Delta z_i}, \qquad
	\overline{
		\delta x_i^{p_l}\delta y_i^{q_l}\delta z_i^{r_l}
	}
	=
	\frac{1}{|\Omega_i|}
	\int_{\Omega_i}
	\delta x_i^{p_l}\delta y_i^{q_l}\delta z_i^{r_l}
	\, \mathrm{dV}.
\end{equation}
Here, \((x_i,y_i,z_i)\) denotes the centroid of \(\Omega_i\), while \((p_l,q_l,r_l)\) gives the powers associated with the \(l\)-th basis function. 
The basis functions are nondimensionalized using characteristic cell lengths to limit growth in the condition number of the reconstruction matrix under mesh refinement~\cite{abgrall1994essentially,friedrich1998weighted}. Following Luo et al.~\cite{luo2008discontinuous}, these lengths are half the cell's coordinate spans:
\begin{equation}
    \Delta x_i=\frac{x_{\max}-x_{\min}}{2},\qquad
    \Delta y_i=\frac{y_{\max}-y_{\min}}{2},\qquad
    \Delta z_i=\frac{z_{\max}-z_{\min}}{2},
\end{equation}
where the coordinate extrema are taken over $\Omega_i$.

The reconstruction determines the polynomial coefficients $\{u_i^l\}_{l=1}^{N_c(k)}$ in all cells $\{\Omega_i\}_{i=1}^{N}$ from the known cell averages $\{\overline{u}_i\}_{i=1}^{N}$. In variational reconstruction, these coefficients are obtained by minimizing a global cost function
\begin{equation}\label{cost}
    I = \sum_{f=1}^{N_f} I_f,
\end{equation}
where $N_f$ is the total number of cell interfaces and $I_f$ is the interfacial jump function associated with interface $f$. Different choices of $I_f$ yield different reconstruction schemes.
In conventional variational reconstruction formulations~\cite{wang2017compact,huang2022high,zhou2026positivity}, $I_f$ is defined as the interfacial jump integral (IJI):
\begin{equation}\label{IJI}
	I_f =
	\sum_{n_x+n_y+n_z=0}^{k}
	\int_f \omega_{f,n_xn_yn_z}
	\left(
	\frac{\partial^{n_x+n_y+n_z}u_L}
	{\partial x^{n_x}\partial y^{n_y}\partial z^{n_z}}
	\left(d_{LR}\right)^{n_x+n_y+n_z}
	-
	\frac{\partial^{n_x+n_y+n_z}u_R}
	{\partial x^{n_x}\partial y^{n_y}\partial z^{n_z}}
	\left(d_{LR}\right)^{n_x+n_y+n_z}
	\right)^2 \mathrm{dA},
\end{equation}
which penalizes jumps in the reconstructed solution and its spatial derivatives up to order $k$ across interface $f$. Here, $u_L$ and $u_R$ are the reconstruction polynomials in the two cells adjacent to $f$, and $d_{LR}$ is the distance between their centroids. The adjustable positive coefficients $\omega_{f,n_xn_yn_z}$, termed derivative weights, control the relative contributions of the jump terms, with $\omega_{f,000}=1$.

Minimizing the global cost function with respect to the reconstruction coefficients yields the stationarity conditions
\begin{equation}\label{variational method}
    \frac{\partial I}{\partial u_i^l}=0,
    \qquad
    l=1,\ldots,N_c(k),\quad i=1,\ldots,N.
\end{equation}
These conditions determine the smoothest piecewise polynomial approximation in the sense of minimizing the total interfacial jump measure. The resulting linear system can be written in block form as
\begin{equation}\label{linear matrix}
	\mathbf{A}_i\mathbf{u}_i = \sum\limits_{j \in {S_i},j \ne i} \mathbf{B}_i^j \mathbf{u}_j + \mathbf{b}_i ,\ i=1,...,N,
\end{equation}
where the matrices $\mathbf{A}_i,\mathbf{B}_i^j\in\mathbb{R}^{N_c(k)\times N_c(k)}$ and vectors $\mathbf{u}_i,\mathbf{u}_j,\mathbf{b}_i\in\mathbb{R}^{N_c(k)}$ are defined componentwise by
\begin{align}
 		&	\mathbf{A}_i[l,q] =
		\sum_{\substack{j\in S_i,\, j\ne i}} \sum_{\substack{n_x+n_y+n_z=0}}^{k}
		\int_f\omega_{f,n_xn_yn_z}d_{ij}^{\,2n_x+2n_y+2n_z}
		\frac{\partial^{n_x+n_y+n_z}\varphi_{l,i}}{\partial x^{n_x} \partial y^{n_y} \partial z^{n_z}}
		\frac{\partial^{n_x+n_y+n_z}\varphi_{q,i}}{\partial x^{n_x} \partial y^{n_y} \partial z^{n_z}} \, \mathrm{dA},\notag \\
		&\mathbf{B}_i^j[l,q] =
		\sum_{\substack{n_x+n_y+n_z=0}}^{k}\int_f
		\omega_{f,n_xn_yn_z}
		d_{ij}^{\,2n_x+2n_y+2n_z}
		\frac{\partial^{n_x+n_y+n_z}\varphi_{l,i}}{\partial x^{n_x} \partial y^{n_y} \partial z^{n_z}}
		\frac{\partial^{n_x+n_y+n_z}\varphi_{q,j}}{\partial x^{n_x} \partial y^{n_y} \partial z^{n_z}} \, \mathrm{dA},\notag\\
		&\mathbf{b}_i[l] =
		\sum_{\substack{j\in S_i,\, j\ne i}}
		\omega_{f,000}\int_f\, \varphi_{l,i}\,(\bar{u}_j - \bar{u}_i) \, \mathrm{dA} , \\
		& \mathbf{u}_i[l]=u_i^l	, \quad \mathbf{u}_j[l]=u_j^l. \notag  
\end{align}
Here, $f$ is the common face of cells $\Omega_i$ and $\Omega_j$, and $d_{ij}$ is the distance between their centroids. 
The face integral terms in the reconstruction matrices can be computed exactly using Gauss quadrature formulas with an adequate number of quadrature points.
Equation~\eqref{linear matrix} couples each cell's unknown reconstruction coefficients only to those of its face neighbors, making the reconstruction both compact and implicit.
Assembling \eqref{linear matrix} over all cells yields the global linear system
\begin{equation}\label{linear-sys}
	\mathbf{A}\mathbf{u} =\mathbf{b},
\end{equation}
where
\begin{equation}
	\mathbf{A}=\mathbf{D}-\mathbf{L}-\mathbf{U},  \mathbf{D}=\left\{ \mathbf{A}_i \right\}, \mathbf{L}=\left\{ \mathbf{B}_i^j, j< i \right\}, \mathbf{U}=\left\{ \mathbf{B}_i^j, j>i \right\}, \mathbf{u}=\left\{ \mathbf{u}_i \right\}, \mathbf{b}=\left\{ \mathbf{b}_i \right\}.
\end{equation}
The matrix $\mathbf{A}$ has been shown to be symmetric and positive definite~\cite{wang2017compact}, ensuring that \eqref{linear-sys} has a unique solution. This system can be solved iteratively using the block successive over-relaxation (SOR) method:
\begin{equation}\label{sor}
	\mathbf{u}_i^{(s+1)}
	=  \left(1- \omega_{\mathrm{SOR}} \right)\mathbf{u}_i^{(s)} + \omega_{\mathrm{SOR}}
	\left[\sum_{j\in S_i,\; j<i}
	\mathbf{A}_i^{-1} \mathbf{B}_i^j\mathbf{u}_j^{(s+1)}
	+
	\sum_{j\in S_i,\; j>i}
	\mathbf{A}_i^{-1} \mathbf{B}_i^j\mathbf{u}_j^{(s)}
	+
	\mathbf{A}_i^{-1}\mathbf{b}_i \right] ,
	\quad i=1,\ldots,N,
\end{equation}
where $s$ is the iteration index and $\omega_{\mathrm{SOR}} \ge 1$ is the relaxation factor. Setting $\omega_{\mathrm{SOR}}=1$ recovers the block Gauss--Seidel method.
Computing the matrices and vectors in \eqref{sor} on the fly at each reconstruction iteration is expensive, as it requires evaluating basis function derivatives at multiple quadrature points and inverting local matrices. To reduce this cost, the matrices $\mathbf{A}_i^{-1}$ and $\mathbf{A}_i^{-1}\mathbf{B}_i^j$ are typically precomputed and stored.

High-order reconstruction may produce nonphysical oscillations near strong discontinuities. To suppress oscillations while preserving accuracy in smooth regions, the WBAP limiter~\cite{li2011multi,li2012multi} is applied to the piecewise polynomials obtained by variational reconstruction. Limiting is restricted to cells flagged by a troubled-cell detector~\cite{li2012high}. In each flagged cell, the high-order polynomial coefficients are limited successively in characteristic space~\cite{li2012multi}.

\subsection{Low-storage variational reconstruction}\label{low}

The variational reconstruction presented in the previous subsection achieves high-order accuracy on a compact stencil and has been successfully applied to finite volume simulations of compressible laminar~\cite{wang2017compact,zhou2026positivity} and turbulent~\cite{jianhua2018high,huang2022high} flows. However, its memory requirements can be substantial, as the matrices $\mathbf{A}_i^{-1}$ and $\mathbf{A}_i^{-1}\mathbf{B}_i^j$ are typically precomputed and stored to accelerate the iterative solution of \eqref{linear matrix}. For example, cubic ($k=3$) reconstruction on a three-dimensional hexahedral mesh involves storing seven $19\times19$ matrices per cell: $\mathbf{A}_i^{-1}$ and $\{\mathbf{A}_i^{-1}\mathbf{B}_i^{j_m}\}_{m=1}^{6}$. For a mesh containing $10^7$ cells, these matrices contain a total of $19\times19\times7\times10^7$ entries, requiring approximately $188$~GiB of memory in double precision.

\begin{figure}
	\centering
	\includegraphics[width=.24\textwidth]{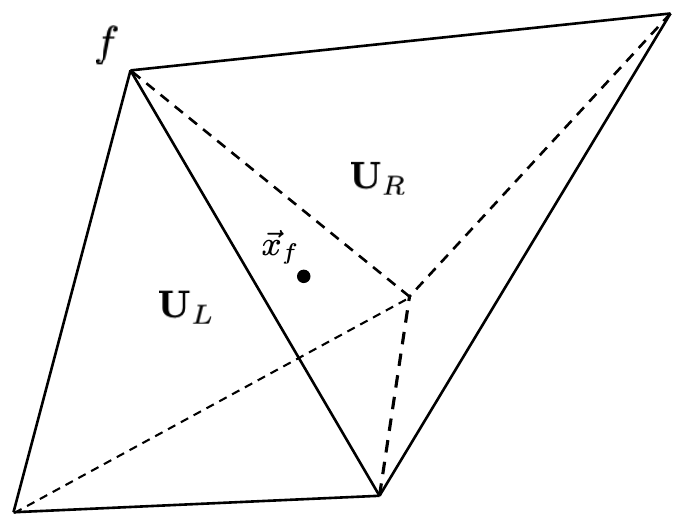}
	\caption{The tetrahedral element interface.}
	\label{face}
\end{figure}

To reduce the memory requirements of conventional variational reconstruction, we propose a low-storage formulation that evaluates jumps in the reconstructed solution and its spatial derivatives only at interface centers. This enables efficient evaluation of the right-hand side of the linear reconstruction equation system on the fly, so only the matrix $\mathbf{A}_i^{-1}$ needs to be precomputed and stored for each cell, substantially reducing memory consumption.
Specifically, the interfacial jump function is defined as
\begin{equation}\label{interface function}
    I_f = \sum_{n_x+n_y+n_z=0}^{k}
    \omega_{f,n_x n_y n_z}\,(d_{LR})^{2(n_x+n_y+n_z)}
    \left(
    \left.
    \frac{\partial^{\,n_x+n_y+n_z} u_L}
    {\partial x^{n_x}\,\partial y^{n_y}\,\partial z^{n_z}}
    \right|_{\vec{x}=\vec{x}_f}
    -
    \left.
    \frac{\partial^{\,n_x+n_y+n_z} u_R}
    {\partial x^{n_x}\,\partial y^{n_y}\,\partial z^{n_z}}
    \right|_{\vec{x}=\vec{x}_f}
    \right)^{2},
\end{equation}
where $\vec{x}_f$ denotes the center of interface $f$, as illustrated in Figure~\ref{face}.

Substituting \eqref{reconst-polynomial} into \eqref{interface function} and applying the stationarity conditions \eqref{variational method} to the global cost function \eqref{cost}, we obtain the linear system for the low-storage variational reconstruction:
\begin{equation}
\label{low-storage-reconstruction-equation}
	\mathbf{A}_i{\mathbf{u}}_i ={\mathbf{r}}_i, \quad i=1, ..., N,
\end{equation}
where $\mathbf{A}_i\in\mathbb{R}^{N_c(k)\times N_c(k)}$ and $\mathbf{r}_i\in\mathbb{R}^{N_c(k)}$ have entries
\begin{equation}
	\begin{aligned}
        &\mathbf{A}_i[l,q] =
		\sum_{\substack{j\in S_i,\, j\ne i}} \sum_{\substack{n_x+n_y+n_z=0}}^{k}
		\omega_{f,n_xn_yn_z}d_{ij}^{\,2n_x+2n_y+2n_z}
		\left.\frac{\partial^{n_x+n_y+n_z}\varphi_{l,i}}{\partial x^{n_x} \partial y^{n_y} \partial z^{n_z}} \right|_{\vec{x}=\vec{x}_f}
		\left.\frac{\partial^{n_x+n_y+n_z}\varphi_{q,i}}{\partial x^{n_x} \partial y^{n_y} \partial z^{n_z}} \right|_{\vec{x}=\vec{x}_f},\\
		&\mathbf{r}_i[l]=	\sum\limits_{\substack{j\in S_i,\, j\ne i}}
		\sum\limits_{\substack{n_x+n_y+n_z=0}}^{k}	\omega_{f,n_xn_yn_z}d_{ij}^{\,2n_x+2n_y+2n_z}
        \left. \frac{\partial ^{n_x+n_y+n_z} u_j}{\partial x^{n_x}\partial y^{n_y}\partial z^{n_z}} \right|_{\vec{x}=\vec{x}_f}
        \left. \frac{\partial ^{n_x+n_y+n_z} \varphi_{l,i}}{\partial x^{n_x}\partial y^{n_y} \partial z^{n_z}} \right|_{\vec{x}=\vec{x}_f}
		-	\sum\limits_{j\in S_i,\, j\ne i}\varphi_{l,i}(\vec{x}_f)\overline{u}_i
        .
	\end{aligned}
\end{equation}
As shown in Appendix~\ref{R}, the expressions for the basis function derivatives contain only a few nonzero terms and can therefore be evaluated efficiently. The derivatives of the reconstruction polynomials in face-neighboring cells are then computed as
\begin{equation*}
    \left. \frac{\partial ^{n_x+n_y+n_z} u_j}{\partial x^{n_x}\partial y^{n_y}\partial z^{n_z}} \right|_{\vec{x}=\vec{x}_f}= \delta^0_{n_x+n_y+n_z} \overline{u}_j+\sum^{N_c(k)}_{m=1} u^{m}_j \left. \frac{\partial ^{n_x+n_y+n_z} \varphi_{m,j}}{\partial x^{n_x}\partial y^{n_y}\partial z^{n_z}} \right|_{\vec{x}=\vec{x}_f}.
\end{equation*}
Here, $\delta^0_n$ equals $1$ for $n=0$ and $0$ otherwise.
This allows the right-hand side of \eqref{low-storage-reconstruction-equation} to be evaluated efficiently on the fly at each reconstruction iteration. With $\mathbf{A}_i^{-1}$ precomputed and stored, the block SOR update takes the form
\begin{equation}
    \label{SOR-low-storage}
    \mathbf{u}_i^{(s+1)}
	=  \left(1- \omega_{\mathrm{SOR}} \right)\mathbf{u}_i^{(s)} + \omega_{\mathrm{SOR}} \mathbf{A}_i^{-1} \mathbf{r}_i\left(  
	\left\{\mathbf{u}_j^{(s+1)}\right\}_{j\in S_i,\; j<i}
    ,
    \left\{\mathbf{u}_j^{(s)}\right\}_{j\in S_i,\; j>i}
	\right),
	\quad i=1,\ldots,N.
\end{equation}

In conventional variational reconstruction, both $\mathbf{A}_i^{-1}$ and $\mathbf{A}_i^{-1}\mathbf{B}_i^j$ are precomputed and stored for computational efficiency. By evaluating interfacial jumps only at interface centers and exploiting the sparsity of basis function derivatives, the low-storage formulation requires only $\mathbf{A}_i^{-1}$ to be precomputed and stored. This substantially reduces the memory required for reconstruction matrices. For example, on a three-dimensional hexahedral mesh, the number of stored matrices per cell decreases from seven to one, yielding a storage reduction of up to $85.7\%$. The corresponding reductions for different mesh types are summarized in Table~\ref{tab:memory-cost-reduction-reconstruction}.


\begin{table}[width=0.6\linewidth,cols=5] 
    \caption{Reduction in reconstruction matrix storage achieved by the low-storage implementation on different mesh types.}
    \label{tab:memory-cost-reduction-reconstruction}
	\begin{tabular*}{\tblwidth}{@{}CCCCC@{} }
		\toprule
		Hexahedral & Prismatic & Tetrahedral & Quadrilateral & Triangular \\
		\midrule
        85.7\% & 83.3\% & 80.0\% & 80.0\% & 75\% \\
		\bottomrule   
	\end{tabular*}
\end{table}


The variational reconstruction based on the interfacial jump function \eqref{interface function} can be implemented in either low-storage or full-matrix form. Numerical results show that the low-storage implementation incurs no additional computational cost relative to its full-matrix counterpart. For the three-dimensional isentropic vortex test in Section~\ref{3d-isentropic}, the comparison in Table~\ref{tal:cost3d} shows that the low-storage implementation is slightly faster. The low-storage approach therefore reduces memory requirements while maintaining computational efficiency.


\subsection{Reconstruction and time integration coupled iteration procedure}\label{time}	

Variational reconstruction is implicit and requires the iterative solution of a linear system. Fully converging this system at every physical time step can be computationally expensive. To address this issue, a coupled iteration procedure for reconstruction and implicit dual-time stepping was proposed in~\cite{wang2016compact2}. In this procedure, only one reconstruction iteration is performed per pseudo-time step, allowing the reconstruction coefficients and the flow solution to converge together. This coupling avoids the overhead of separately converging the reconstruction at each physical time step, thereby maintaining the computational efficiency of the variational finite volume method.

For steady-state flow simulations, temporal accuracy does not affect the fully converged solution. We therefore employ the backward Euler method for pseudo-time stepping and solve the resulting large sparse linear systems using the generalized minimal residual (GMRES) method with an LU-SGS preconditioner~\cite{luo1998fast}.
The numerical experiments in Section~\ref{Numerical results} employ cubic variational reconstruction to achieve fourth-order spatial accuracy. For unsteady simulations, this spatial discretization is combined with a three-stage, fourth-order singly diagonally implicit Runge--Kutta (SDIRK) method~\cite{ferracina2008strong}, ensuring fourth-order accuracy in both space and time. The corresponding Butcher tableau and further details can be found in~\cite{wang2016compact2}.


\subsection{Derivative weights} \label{derivative-weights-subsection}

The positive derivative weights $\omega_{f,n_xn_yn_z}$ control the relative contributions of the interfacial jump terms in the low-storage variational reconstruction. Different choices preserve the $k$-exactness of the reconstruction and the formal order of accuracy of the resulting finite volume scheme, while affecting numerical errors, convergence, and robustness. First, the weights define the global cost function and hence the reconstructed piecewise polynomial solution, influencing dispersion and dissipation errors. Second, they affect the conditioning of the reconstruction matrices and, consequently, the convergence of the coupled reconstruction and time-integration iterations. Third, unsuitable choices may cause numerical instability on challenging meshes. Appropriate weight selection is therefore essential for balancing accuracy, robustness, and computational efficiency.

Following~\cite{zhou2026positivity}, we choose the derivative weights to preserve rotational invariance of the reconstruction. This requirement fixes the ratios among weights associated with derivatives of the same total order. For cubic low-storage variational reconstruction on three-dimensional meshes, these relationships are
\begin{equation}
    \begin{aligned}
        &\omega_{f,100}=\omega_{f,010}=\omega_{f,001}=\omega_{f,1},\\
        &\omega_{f,200}=\omega_{f,020}=\omega_{f,002}=\omega_{f,2},\\
        &\omega_{f,110}=\omega_{f,101}=\omega_{f,011}=2\omega_{f,2},\\
        &\omega_{f,300}=\omega_{f,030}=\omega_{f,003}=\omega_{f,3},\\
        &\omega_{f,210}=\omega_{f,201}=\omega_{f,120}=\omega_{f,102}
        =\omega_{f,021}=\omega_{f,012}=3\omega_{f,3},\\
        &\omega_{f,111}=6\omega_{f,3},
    \end{aligned}
\end{equation}
where $\{\omega_{f,m}\}_{m=1}^{3}$ are the remaining free parameters. Our numerical experiments show that the uniform choice
\begin{equation}
    \label{non-optimized-weights}
    \omega_{f,1}=\omega_{f,2}=\omega_{f,3}=1
\end{equation}
is robust but produces relatively large numerical errors. The weights
\begin{equation}
    \label{reference-weights}
    \omega_{f,1}=1, \quad \omega_{f,2}=\dfrac{1}{4}, \quad \omega_{f,3}=\dfrac{1}{36},
\end{equation}
were adopted in~\cite{zhou2026positivity} for conventional variational reconstruction and yielded high-resolution results in simulations of supersonic and hypersonic flows. Our numerical results show that these weights are also effective for the low-storage formulation, and we therefore use them as reference weights.

In this work, we optimize the derivative weights to balance accuracy, computational efficiency, and robustness. 
The optimization procedure is presented in the next section.

\section{Ensemble Kalman inversion-based optimization}\label{sec:EKI-optimization}

This section presents an optimization framework based on ensemble Kalman inversion for the fourth-order low-storage variational reconstruction. The objective is to improve computational efficiency by achieving a prescribed accuracy at a lower computational cost or higher accuracy at a fixed computational cost.

\subsection{Free parameters}\label{Free parameters}

As discussed in Section~\ref{derivative-weights-subsection}, the derivative weights significantly influence the accuracy, robustness, and computational efficiency of the low-storage variational finite volume method. For fourth-order reconstruction, rotational invariance leaves three independent parameters on each interface $f$: $\left(\omega_{f,1},\omega_{f,2},\omega_{f,3}\right)$. Their optimal values depend on the local mesh geometry. In a previous study of conventional variational reconstruction, an artificial neural network (ANN) was used to predict the derivative weights on triangular meshes from the normalized side lengths of the two cells sharing an interface. These inputs characterize the shapes of the adjacent cells.

In this work, we focus on optimizing derivative weights on isotropic meshes. Such meshes are commonly used for inviscid flows and in regions away from walls in viscous flow simulations. Strongly anisotropic meshes are often used near walls, particularly in turbulent flows at high Reynolds numbers, to resolve steep boundary-layer gradients efficiently.
On isotropic meshes, cell shape is a key geometric factor affecting the optimal weights. However, the optimization procedure described in Section~\ref{optimization-problem} uses simulations on only two meshes of each mesh type: one of high quality and one of low quality. This limited set of meshes does not provide sufficiently diverse training data to develop a geometry-dependent prediction model covering the range of cell shapes encountered in practical applications. 
We therefore prescribe uniform derivative weights across all cell interfaces as
\begin{equation}
    \label{uniform-derivative-weights}
    \omega_{f,1}= \omega_1, \quad \omega_{f,2}= \dfrac{1}{4}\omega_2, \quad \omega_{f,3}= \dfrac{1}{36}\omega_3,
\end{equation}
leaving only three global parameters, $\left(\omega_1,\omega_2,\omega_3\right)$, to be optimized. Setting $\omega_1=\omega_2=\omega_3=1$ recovers the reference weights in \eqref{reference-weights}.

Future work will extend the optimization to anisotropic meshes, for which large cell aspect ratios are expected to strongly influence the optimal weights.

\subsection{Optimization problem}\label{optimization-problem}

Spectral analysis is widely used to optimize free parameters in numerical schemes for compressible flow simulations. On structured meshes, Fourier analysis provides an \emph{a priori} optimization framework: the modified wavenumber of a Fourier mode is derived for the linear advection equation to characterize the dispersion and dissipation errors of the numerical scheme~\cite{ponziani2003development,sun2011class,wang2013low}. The derivative weights of variational reconstruction can then be optimized by minimizing a weighted combination of these errors~\cite{huang2022high}. Extending this approach to general unstructured meshes is challenging because their irregular geometry makes Fourier analysis infeasible. To address this limitation, Zhou et al.~\cite{zhou2024machine} trained an artificial neural network (ANN) to predict derivative weights at individual interfaces from the local mesh geometry by minimizing numerical errors in the advection of sinusoidal waves. Their training procedure evaluates the finite volume scheme over a single small time step on generated compact stencils.

In this work, we retain the objective of reducing dispersion and dissipation errors, but evaluate candidate derivative weights through long-time simulations of the linear advection equation on practical meshes. Unlike Fourier-based a priori optimization~\cite{huang2022high} or optimization based on a single time step~\cite{zhou2024machine}, this approach accounts for errors accumulated over many time steps and explicitly considers computational cost. To balance accuracy and cost, we maximize the accuracy-cost efficiency index
\begin{equation}
    \label{accuracy-cost-efficiency-index}
    \eta= \dfrac{1}{E_{L_2} \cdot T_{\mathrm{CPU}}},
\end{equation}
where $E_{L_2}$ is the $L_2$ solution error and $T_{\mathrm{CPU}}$ is the CPU time. At fixed computational cost, $\eta$ increases as the error decreases; at fixed error, it increases as the computational cost decreases.


Specifically, we consider the linear advection equation
\begin{equation}\label{convection}
    \frac{\partial u}{\partial t}
    + \mathbf{a} \cdot\nabla u=0,
\end{equation}
where $\mathbf{a}=(a\cos\phi\cos\psi,a\cos\phi\sin\psi,a\sin\phi)$ is the constant advection velocity, with magnitude $a$. The equation is solved on the cubic domain $[0,10]^3$ with boundary conditions prescribed by the exact solution. The initial condition is a weighted superposition of sinusoidal modes:
\begin{equation}\label{initial_1}
        u_0(\mathbf{x})
        =
        \sum_{k_m} w_{k_m}
        \sin\left[
            k_m\left(x\cos\delta\cos\theta
            +y\cos\delta\sin\theta+z\sin\delta\right)
        \right],
\end{equation}
with weights
\begin{equation}
    w_{k_m}=
        \frac{e^{-\mu k_mh}}
        {E_{L2,\text{ref}}^{k_m}
        \sum_{k_j}e^{-\mu k_jh}}.
\end{equation}
The azimuth angle $\theta$ and elevation angle $\delta$ specify the wavevector direction. The simulations are advanced to $T=10$ using the low-storage variational finite volume method. The exact solution is
\begin{equation}
    \label{advection-equation-exact-solution}
    u(\mathbf{x},t)
        =u_0(\mathbf{x}-\mathbf{a}t).
\end{equation}
Since numerical errors at different wavenumbers can differ by orders of magnitude, we follow the normalization approach of Zhou et al.~\cite{zhou2024machine} and scale each mode by its corresponding reference error. These errors are computed using the reference low-storage VFV scheme with the derivative weights in \eqref{reference-weights}.
Here, $E_{L2,\text{ref}}^{k_m}$ denotes the $L_2$ error at time $T=10$ obtained by applying this reference scheme to \eqref{convection} with the single sinusoidal mode
$\sin\left[k_m\left(x\cos\delta\cos\theta+y\cos\delta\sin\theta+z\sin\delta\right)\right]$
as the initial condition. The exponential factor $e^{-\mu k_mh}$ further controls the relative importance of errors at different wavenumbers, where $h$ is the characteristic length of the computational domain and $\mu$ is an adjustable parameter. In this work, we set $a=1$, $\mu=1$, $\psi=\theta$, and $\phi=\delta$.

Using a wave packet, defined as a weighted superposition of sinusoidal modes, allows multiple wavenumbers to be considered in a single simulation, substantially reducing the cost of optimizing the derivative weights. Treating each sinusoidal mode as a separate initial condition, as in~\cite{zhou2024machine}, requires many simulations to sample a sufficiently dense set of wavenumbers and optimize the spectral properties of the reconstruction over a broad wavenumber range.


To account for robustness, we perform long-time simulations on both a high-quality mesh and a low-quality mesh. The former consists primarily of regularly shaped elements, whereas the latter contains predominantly skewed elements. The total optimization loss is defined as a weighted sum of the losses on the two meshes. Candidate derivative weights must allow the long-time simulation on the low-quality mesh to complete successfully, thereby incorporating robustness to mesh distortion into parameter selection.

\subsection{Data set generation}

As described in the previous subsection, we optimize the three free parameters $(\omega_1,\omega_2,\omega_3)$ by maximizing the accuracy-cost efficiency index \eqref{accuracy-cost-efficiency-index} for simulations of the linear advection equation \eqref{convection} on both high- and low-quality meshes. The computational mesh and the initial condition define the sampling space for data set generation. This subsection describes the generation of the data set for three-dimensional optimization. The corresponding procedure for two-dimensional optimization is presented in Appendix~\ref{2d_para}.

We consider three types of three-dimensional meshes, namely tetrahedral, prismatic, and hexahedral meshes. For each type, we generate one high-quality mesh and one low-quality mesh. To quantify element shape quality consistently across mesh types, we use the signed inverse condition number (SICN) provided by Gmsh~\cite{Gmsh}. For valid elements, the SICN lies in $(0,1]$, with higher values indicating better element quality. Table~\ref{3d_mesh} summarizes the characteristic mesh sizes and the mean and range of SICN values for the six meshes used in the optimization.

\begin{table}[width=.8\linewidth,cols=5]
    \caption{Characteristics of the meshes used for three-dimensional optimization.}
    \label{3d_mesh}
    \begin{tabular*}{\tblwidth}{@{}CCCCC@{}}
        \toprule
        Mesh type & $h$ & Quality & Mean SICN & SICN range \\
        \midrule
        Tetrahedral & 0.7 & High & 0.8371 & $[0.5209,1]$ \\
                    &     & Low  & 0.6273 & $[0.1908,1]$ \\
        \midrule
        Prismatic   & 0.6 & High & 0.9895 & $[0.9251,1]$ \\
                    &     & Low  & 0.5149 & $[0.2661,0.7573]$ \\
        \midrule
        Hexahedral  & 0.5 & High & 1.0000 & $[1,1]$ \\
                    &     & Low  & 0.4361 & $[0.04158,0.8174]$ \\
        \bottomrule
    \end{tabular*}
\end{table}

The initial condition \eqref{initial_1} is characterized by the wavenumbers $k_m$ and the wavevector orientation $(\delta,\theta)$. The parameter ranges are
\begin{equation*}
    0<k_m h\leq\pi, \quad (\delta,\theta)\in[0,2\pi)^2.
\end{equation*}
For three-dimensional optimization, we sample 30 logarithmically spaced wavenumbers in the interval $[0.05\pi/h,0.5\pi/h]$ and fix the wavevector orientation at $\delta=\theta=\pi/4$.

For each mesh type, we precompute the reference errors $E_{L_2,\mathrm{ref}}^{k_m}$ for all sampled wavenumbers on the corresponding high-quality mesh. These errors are then used to determine the modal weights in the initial wave packet. Consequently, the high- and low-quality meshes of each type share the same initial condition, although the initial condition may differ across mesh types.

All simulations are advanced to $T=10$, corresponding to an advection distance equal to the side length of the computational domain at unit advection speed. A physical time step of $\Delta t=0.1$ is used for all three mesh types. The local pseudo-time step is computed as
\begin{equation*}
    \Delta \tau_i =
    \mathrm{CFL}\frac{\overline{\Omega}_i}
    {\sum_{f\in\partial\Omega_i}\lambda_f A_f},
    \qquad
    \lambda_f=\left|\mathbf{a}\cdot\mathbf{n}_f\right|.
\end{equation*}
The pseudo-time CFL number is set to $10$, and the inner iterations terminate once the residual has decreased by $\mathrm{res}_{\mathrm{ord}}$ orders of magnitude. 
The time-stepping parameters are listed in Table \ref{3d_EKI_par}.

\begin{table}[width=.9\linewidth,cols=10]
    \caption{EKI optimization parameters on three-dimensional meshes.}
    \label{3d_EKI_par}
    \begin{tabular*}{\tblwidth}{@{}CCCCCCCCCC@{}}
        \toprule
        Mesh type & $J$ & $\boldsymbol{\sigma}_{\mathrm{psd}}$ &
        $\boldsymbol{\omega}_{\mathrm{sta}}$ &
        $\gamma_{\min}$ & $\gamma_{\max}$ &
        $N_{\text{max}}$ & $N_{\mathrm{tol}}$ & $W$   &
        $\mathrm{res}_{\mathrm{ord}}$ \\
        \midrule
        Tetrahedral & 32 & 0.2 & 1.0 & $1.0\times10^{-4}$ &
        $1.0\times10^{6}$ & 200 & 13 & 7 &9 \\
        \midrule
        Prismatic & 32 & 0.5 & 2.0 & $1.0\times10^{-4}$ &
        $1.0\times10^{6}$ & 200 & 13 & 7 &8 \\
        \midrule
        Hexahedral & 32 & 0.5 & 2.0 & $1.0\times10^{-4}$ &
        $1.0\times10^{6}$ & 200 & 13 & 7& 6 \\
        \bottomrule
    \end{tabular*}
\end{table}

\subsection{Loss function}\label{target}

As pointed out in Section \ref{optimization-problem}, the objective of the optimization is to maximize the accuracy-cost efficiency index \eqref{accuracy-cost-efficiency-index}, which is equivalent to minimize
\begin{equation}
    C (\boldsymbol{\omega}) = \left(E_{L_2} \cdot T_{\mathrm{CPU}}\right)^2,
\end{equation}
where $\boldsymbol{\omega}= \left(\omega_1,\omega_2,\omega_3\right)$ is the vector of parameters, $T_{\mathrm{CPU}}$ is the CPU time, and $E_{L_2}$ is the solution error defined as
\begin{equation}
    E_{L_2}= \left(\dfrac{\sum^N_{i=1} \overline{\Omega}_i\left(\bar{u}_i-\bar{u}^e_i\right)^2}{\sum^N_{i=1} \overline{\Omega}_i}\right)^{\frac{1}{2}}.
\end{equation}
Here, $\bar{u}_i$ and $\bar{u}^e_i$ are the numerical and exact cell averages at final time $T=10$, respectively.
To evaluate the results of the optimization, we apply a normalization as
\begin{equation}\label{single-loss}
    \mathcal  L (\boldsymbol{\omega})= \frac{C (\boldsymbol{\omega})}{C (\boldsymbol{\omega}_{\mathrm{ref}})},
\end{equation}
where $C (\boldsymbol{\omega}_{\mathrm{ref}})$ is precomputed using the reference weights in \eqref{reference-weights}.

For each mesh type, we have both low- and high-quality meshes, and thus choose to minimize the following loss function
\begin{equation}
    \mathcal  L_{\mathrm{all}}(\boldsymbol{\omega})= \frac{1}{1+\kappa^2} \mathcal  L_{\mathrm{low}} (\boldsymbol{\omega}) + \frac{\kappa^2}{1+\kappa^2} \mathcal  L_{\mathrm{high}} (\boldsymbol{\omega}),
\end{equation}
where $\kappa>1$ is a hyperparameter to control the relative importance of the low- and high-quality meshes. 

The optimization problem can be reformulated as a weighted least-squares problem. Specifically, the optimal weights are obtained by minimizing the loss function
\begin{equation}\label{least-squares}
	\boldsymbol{\omega}^{*}
	=
	\underset{\boldsymbol{\omega}}{\operatorname{argmin}}\,
	\mathcal{L}_{\mathrm{all}}(\boldsymbol{\omega}),
\end{equation}
which makes it well suited for the ensemble Kalman inversion presented in the next subsection.

\subsection{EKI optimization procedure}\label{EKI}	
As discussed in Section \ref{target}, the optimization objective includes CPU time $T_{\mathrm{CPU}}$ measured using operating-system timing functions. Its dependence on the weights cannot be differentiated directly using standard automatic differentiation. Discrete changes in the solver iteration count and
runtime fluctuations also complicate gradient estimation, motivating derivative-free optimization. Furthermore, as discussed in Section \ref{optimization-problem},
the practical meshes do not provide sufficient diversity to train a reliable neural network for parameter prediction. We therefore use EKI
to solve the least-squares problem \eqref{least-squares} and obtain the optimized derivative weights.

EKI is suited to the residual-based formulation because it uses variations across an ensemble to estimate
the relationship between parameters and model outputs, providing update directions without explicit derivatives. It requires only forward model evaluations at the ensemble members, which can be performed in parallel.
These properties make EKI a practical choice for optimizing the derivative weights of the low-storage VFV scheme. The optimization procedure is summarized in
Algorithm~\ref{alg:eki_procedure} and the parameter settings are listed in Table \ref{3d_EKI_par}.

To maintain positive weights, the optimization is performed in logarithmic coordinates, $\boldsymbol{\zeta}=\log(\boldsymbol{\omega})$. Given a prescribed
starting parameter vector $\boldsymbol{\omega}_{\mathrm{sta}}$, we initialize \(J\)
members around $\boldsymbol{\zeta}_{\mathrm{sta}}=\log(\boldsymbol{\omega}_{\mathrm{sta}})$
using Gaussian perturbations with component-wise scales
$\boldsymbol{\sigma}_{\mathrm{psd}}$, centered by subtracting their sample mean,
\begin{equation}\label{eq:eki_initialization}
	\boldsymbol{\zeta}_0^{(j)}
	=\boldsymbol{\zeta}_{\mathrm{sta}}+
	\boldsymbol{\varrho}^{(j)}-\bar{\boldsymbol{\varrho}},
	\qquad
	\boldsymbol{\varrho}^{(j)}
	\sim\mathcal N\!\left(\mathbf0,\operatorname{diag}
	(\boldsymbol{\sigma}_{\mathrm{psd}}^2)\right),
	\qquad j=1,\ldots,J ,
\end{equation}
where $\bar{\boldsymbol{\varrho}}$ is the sample mean of the perturbations.
At iteration $n$, the current ensemble $\{\boldsymbol{\zeta}_n^{(j)}\}_{j=1}^{J}$ yields the model outputs
$\mathbf g_n^{(j)}=G(\exp(\boldsymbol{\zeta}_n^{(j)}))$, where
\begin{equation}\label{output}
	\ G(\boldsymbol{\omega})= [ G_1(\boldsymbol{\omega}), ..., G_N(\boldsymbol{\omega})  ]^T, \quad G_i(\boldsymbol{\omega})= \frac{(\overline{u}_i - \overline{u}^e_i) \sqrt{\Omega_i} T_{\text{cpu}} } { \sqrt{C(\boldsymbol{\omega}_{\mathrm{ref}})} \sqrt{\sum_{i=1}^N\Omega_i } } \quad  i=1,...,N.
\end{equation}
The candidate ensemble is generated through the Kalman-type correction
\begin{equation}\label{kalman-gain}
	\boldsymbol{\zeta}_{n+1,\mathrm{cand}}^{(j)}
	=
	\boldsymbol{\zeta}_n^{(j)}
	+
	\mathbf C_n^{\zeta g}
	\left(\mathbf C_n^{gg}+\gamma_n\mathbf\Gamma\right)^{-1}
	\left(\mathbf y-\mathbf g_n^{(j)}\right),
	\qquad j=1,\ldots,J.
\end{equation}
Since every component of \(G\) in~\eqref{output}
is a residual whose target value is zero,
we set the target observation to \(\mathbf y=\mathbf0\). Here \(\mathbf C_n^{\zeta g}\) and \(\mathbf C_n^{gg}\) are the sample
log-parameter--output cross-covariance and output covariance, respectively,
\begin{equation*}
  \begin{aligned}
    \mathbf C_n^{\zeta g}
    &=\frac{1}{J-1}\sum_{j=1}^J
      (\boldsymbol{\zeta}_n^{(j)}-\bar{\boldsymbol{\zeta}}_n)
      (\mathbf g_n^{(j)}-\bar{\mathbf g}_n)^T,\\
    \mathbf C_n^{gg}
    &=\frac{1}{J-1}\sum_{j=1}^J
      (\mathbf g_n^{(j)}-\bar{\mathbf g}_n)
      (\mathbf g_n^{(j)}-\bar{\mathbf g}_n)^T,
  \end{aligned}
\end{equation*}
where \(\bar{\boldsymbol{\zeta}}_n=J^{-1}\sum_{j=1}^J\boldsymbol{\zeta}_n^{(j)}\)
and \(\bar{\mathbf g}_n=J^{-1}\sum_{j=1}^J\mathbf g_n^{(j)}\).
The cross-covariance \(\mathbf C_n^{\zeta g}\) captures the empirical
relationship between parameter and output variations, supplying
sensitivity information without explicitly evaluating the Jacobian.
We use
\(\boldsymbol{\Gamma}=\sigma^2\operatorname{diag}
(\mathbf I_{\mathrm{high}},\kappa^2\mathbf I_{\mathrm{low}})\),
where \(\sigma=0.1\) sets the overall residual scale and \(\kappa>0\) controls
the relative weighting of the two conditions, the high- and low-quality meshes. The damping parameter \(\gamma_n>0\) regularizes the update.
The Woodbury matrix identity \cite{henderson1981deriving}
is used to compute the correction by solving
a \(J\times J\) linear system.

For a log-parameter ensemble
$Z=\{\boldsymbol{\zeta}^{(j)}\}_{j=1}^{J}$,
the mean losses used for candidate screening are
\begin{equation}\label{eq:eki_mean_losses}
  \overline{\mathcal L}_q(Z)
  =\frac{1}{J}\sum_{j=1}^{J}
    \mathcal L_q\!\left(\exp(\boldsymbol{\zeta}^{(j)})\right),
  \qquad
  q\in\mathcal Q=\{\mathrm{all},\mathrm{high},\mathrm{low}\}.
\end{equation}
A valid candidate is accepted only if all three mean losses are below those of a retained reference ensemble \(Z_\star\), initially set to
the starting ensemble. Acceptance updates the current ensemble. The reference is replaced only when the relative decrease exceeds
\(\tau_{\mathcal L}\) overall and for at least one condition, as specified in Algorithm~\ref{alg:eki_procedure}.
This separation limits reference updates driven by small improvements
comparable to timing variability.
The acceptance-based damping rule in Algorithm~\ref{alg:eki_procedure} is motivated by adaptive regularization approaches for EKI \cite{iglesias2021adaptive}, with \(\gamma_0=1\) and \(\gamma_n\in[\gamma_{\min},\gamma_{\max}]\).
The iterations terminate after \(N_{\mathrm{tol}}\) attempts without a
reference update, when the window-based stopping test is satisfied,
or after \(N_{\max}\) iterations. The detailed stopping criteria are given in Appendix~\ref{app:eki_convergence}.

The final estimate is the component-wise geometric mean of the retained
reference ensemble,
\begin{equation}\label{eq:eki_final}
  \boldsymbol{\omega}_{\mathrm{opt}}
  =\exp\!\left(\frac1J\sum_{j=1}^J
    \boldsymbol{\zeta}_\star^{(j)}\right).
\end{equation}

Unlike conventional Fourier-analysis-based optimization, in which the parameters are selected by directly examining spectral quantities such as dispersion and dissipation errors, the present approach evaluates candidate parameters based on numerical solutions obtained from actual simulations. 
The parameters are then updated using EKI according to the resulting numerical performance, making the optimization process essentially \emph{a posteriori}. 
Meanwhile, the model equation and initial condition used to formulate the optimization problem are chosen following principles commonly employed in Fourier analysis.
The proposed approach can therefore be regarded as an \emph{a posteriori} optimization framework informed by Fourier analysis, in which Fourier analysis guides the formulation of the optimization problem, while parameter selection is driven by the numerical response of the scheme.

\begin{algorithm} 
\caption{EKI parameter optimization with adaptive damping}
\label{alg:eki_procedure}
\small
\renewcommand{\algorithmicrequire}{\textbf{Input:}}
\begin{algorithmic}[1]
  \Require \(\boldsymbol{\omega}_{\mathrm{sta}},\boldsymbol{\omega}_{\mathrm{ref}},
    J,\boldsymbol{\sigma}_{\mathrm{psd}},\boldsymbol{\Gamma}\), damping bounds and stopping parameters
  \State Estimate \(T_{\mathrm{CPU}}^{\mathrm{ref}}\) and \(\tau_{\mathcal L}\) from repeated baseline runs
  \State Initialize \(Z\) using \eqref{eq:eki_initialization} and evaluate its outputs and mean losses
  \State Set \(Z_\star\gets Z,\ \gamma\gets1,\ n\gets0,\ p\gets0\), and initialize the accepted-state history with \(Z\)
  \While{\(n<N_{\max}\) \textbf{and} \(p<N_{\mathrm{tol}}\)}
    \State \(n\gets n+1,\quad p\gets p+1\)
    \State Compute \(\mathbf C^{\zeta g}\) and \(\mathbf C^{gg}\) from the current ensemble \(Z\)
    \State Generate the candidate ensemble \(\widetilde Z\) using \eqref{kalman-gain}
    \State Evaluate the model outputs and mean losses for \(\widetilde Z\)
    \If{\(\widetilde Z\) is invalid \textbf{or}
      \(\overline{\mathcal L}_q(\widetilde Z)\ge\overline{\mathcal L}_q(Z_\star)\)
      for any \(q\in\mathcal Q\)}
      \State Reject \(\widetilde Z\), set \(\gamma\gets\min(\gamma_{\max},1.2\gamma)\), and \textbf{continue}
    \EndIf
    \State Accept \(Z\gets\widetilde Z\) and append \(Z\) to the accepted-state history
    \State Compute \(r_q\gets1-\overline{\mathcal L}_q(Z)/\overline{\mathcal L}_q(Z_\star)\) for \(q\in\mathcal Q\)
    \If{\(r_{\mathrm{all}}>\tau_{\mathcal L}\) \textbf{and}
      \(\max(r_{\mathrm{high}},r_{\mathrm{low}})>\tau_{\mathcal L}\)}
      \State \(Z_\star\gets Z,\quad\gamma\gets\max(\gamma_{\min},0.8\gamma),\quad p\gets0\)
    \EndIf
    \If{at least \(2W\) accepted states are available}
      \State Compute \(\Delta_\zeta,\Delta_{\mathcal L,q},\sigma_\omega^{\mathrm{rel}}\) from the latest two windows of \(W\) states
      \If{\(\Delta_\zeta<\zeta_{\mathrm{tol}}\) \textbf{and}
        \(\bigl(\min_{q\in\mathcal Q}\Delta_{\mathcal L,q}<\tau_{\mathcal L}
        \ \textbf{or}\ \sigma_\omega^{\mathrm{rel}}<\mathrm{std}_{\mathrm{tol}}\bigr)\)}
        \State \textbf{break}
      \EndIf
    \EndIf
  \EndWhile
  \State \Return \(\boldsymbol{\omega}_{\mathrm{opt}}\) from \(Z_\star\) using \eqref{eq:eki_final}
\end{algorithmic}
\smallskip
\noindent\footnotesize
\(Z\), \(\widetilde Z\), and \(Z_\star\) denote
the current, candidate, and retained reference ensembles
of log parameters, respectively.
\end{algorithm}

\begin{rmk}
Before the EKI iterations, the low-storage VFV solver is run repeatedly at a prescribed reference weight vector \(\boldsymbol{\omega}_{\mathrm{ref}}\) on each computational resource. For both high- and low-quality meshes, the respective median runtime defines the reference CPU time \(T_{\mathrm{cpu}}^{\mathrm{ref}}\) 
in \eqref{single-loss}.
The repeated runtimes are also used to estimate the loss tolerance \(\tau_{\mathcal L}\). The definitions and calculation procedures for all tolerances can be found in Appendix~\ref{app:eki_baseline}. 
\end{rmk}

\subsection{Optimization Results}
Since  the  optimization objective is to improve the computational efficiency  \eqref{accuracy-cost-efficiency-index}  , we use the  metric  $E, E_1$ and $E_2$
  \begin{equation}
	E = \frac{\kappa}{1 + \kappa} \frac{\eta_{\omega}^{\text{high}}}{\eta_{\text{ref}}^{\text{high}}} +  \frac{1}{1 + \kappa} \frac{\eta_{\omega}^{\text{low}}}{\eta_{\text{ref}}^{\text{low}}}, \quad E_1= \frac{\eta_{\omega}^{\text{high}}}{\eta_{\text{ref}}^{\text{high}}} ,\quad E_2=\frac{\eta_{\omega}^{\text{low}}}{\eta_{\text{ref}}^{\text{low}}}
\end{equation} 
to measure the optimization performance relative to the reference scheme, where $\eta_{\text{ref}}^{\text{high}}$,  $\eta_{\text{ref}}^{\text{low}}$  ( $\eta_{\omega}^{\text{high}}$, $\eta_{\omega}^{\text{low}}$) are the efficiency calculated by the reference scheme (the optimized scheme) on high- and low-quality meshes, respectively. When the weight $\boldsymbol{\omega}$ is set to the reference one, it is easy to see that the values of $E, E_1$ and $E_2$ are 1.  The results of the 3D and 2D optimization are shown in Tables \ref{3d_w} and \ref{3d_E}. 
\begin{table}[width=.7\linewidth,cols=6]
	\caption{Weights optimization results}\label{3d_w}
	\begin{tabular*}{\tblwidth}{@{} CCCCCC@{} }
		\toprule
			&	Hexahedron &   Prism    & Tetrahedron & Quadrilateral  &  Triangle  \\
		\midrule
		
		$\omega_1$ &  0.324033   & 0.671922   &  0.621369       &    0.210905       &    0.288590         \\
		\midrule
		
		$\omega_2$ &  0.228951   & 0.555911  &  1.029630        &    0.280440       &    0.377322         \\        
		\midrule
		
		$\omega_3$ &  0.175725    &  0.209846 &  1.060495       &   0.634424        &   0.487775          \\        
		\bottomrule
	\end{tabular*}
\end{table}
		
		
		
\begin{table}[width=.7\linewidth,cols=6]
	\caption{Efficiency ratio between optimized scheme and reference scheme}\label{3d_E}
	\begin{tabular*}{\tblwidth}{@{} CCCCCC@{} }
		\toprule
		&	Hexahedron &   Prism    & Tetrahedron & Quadrilateral  &  Triangle  \\
		\midrule
		
		$E$                 &  1.72    & 1.33  &  1.08     &  2.19        &   1.64          \\        
		\midrule
		
		$E_1$             &  2.04   & 1.59  &  1.15       &   2.13       &   1.56          \\        
		\midrule
		
		$E_2$             &  1.33    &  1.02 &  0.99       &   2.27        &   1.75          \\        
		\bottomrule
	\end{tabular*}
\end{table}
Numerical results in Section \ref{Numerical results} will show that
the low-storage VFV scheme defined by the weights optimized using EKI results in improvements in efficiency and robustness.

\section{Numerical results}\label{Numerical results}
This section presents numerical results obtained using the optimized fourth-order low-storage VFV schemes for several two- and three-dimensional benchmark test cases to assess their accuracy, efficiency, robustness, and resolution. For comparison, results obtained with the following three fourth-order low-storage VFV schemes are also included:
(1) \textbf{Non-optimized}: the  weights are set as $\omega_{1}= 1, \ \omega_{2}= 4, \ \omega_{3}=36 $, which maintain the rotational invariance of reconstruction, but  the  weights are non-optimized.\\
(2) \textbf{Reference}: the reference weights  $\omega_{1}=\omega_{2}=\omega_{3}=1$,	which performs  well in \cite{zhou2026positivity}.\\
(3) \textbf{Huang et al. \cite{huang2022high}}: The derivative weights are given by
\begin{equation}\label{huang}
	\begin{aligned}
		&	\omega_{f,10}=\omega_{f,01}=0.5295^2, \\
		& \omega_{f,20}=\omega_{f,11}=\omega_{f,02} = 0.2117^2, \\
		& \omega_{f,30}=\omega_{f,21}=\omega_{f,12} =\omega_{f,03} = 0.2117^2,
	\end{aligned}
\end{equation}
which were derived through one-dimensional Fourier analysis for the conventional variational reconstruction.

\subsection{Two-dimensional test cases}
\subsubsection{Isentropic vortex}\label{2d-isentropic}
The isentropic vortex transport problem \cite{hu1999weighted} is considered to assess the accuracy and computational efficiency of the low-storage VFV schemes, as well as their storage requirements relative to the conventional VFV scheme. An isentropic vortex is superimposed on a uniform mean flow $(\rho, u, v, p) = (1, 1, 1, 1)$. 
The vortex perturbations are prescribed as
\begin{equation}
		(\delta u,\delta v)
		=\frac{\chi}{2\pi}e^{0.5(1-r^2)}(-\bar{y},\bar{x}),\quad
		\delta T
		=-\frac{\gamma-1}{8\gamma\pi^2}\chi^2 e^{1-r^2},\quad
		\delta S
		=\delta\left(\frac{p}{\rho^\gamma}\right)=0,
\end{equation}
where
$(\bar{x}, \bar{y}) =(x-5, y-5), r^2 = x^2 + y^2$  
and the parameter $\chi$ is set to 5 to control the vortex strength. The computational domain is $[0,10]^2$, with periodic boundary conditions imposed on all boundaries. The solution is advanced to the final time $T=4.0$.

\begin{figure}
	\centering
	\begin{subfigure}[b]{0.45\textwidth}
		\centering
		\includegraphics[width=0.7\linewidth]{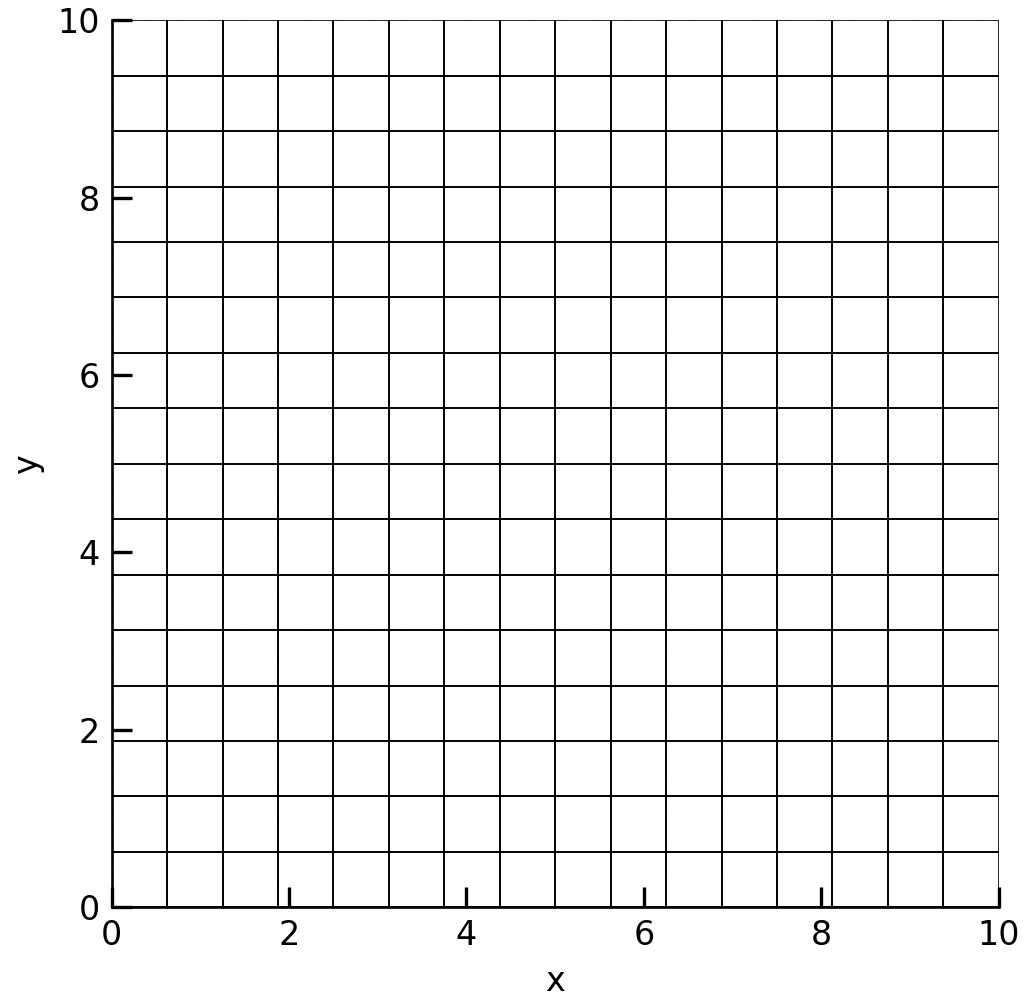}
		\caption{higher-quality}
	\end{subfigure}
	\begin{subfigure}[b]{0.45\textwidth}
		\centering
		\includegraphics[width=0.7\linewidth]{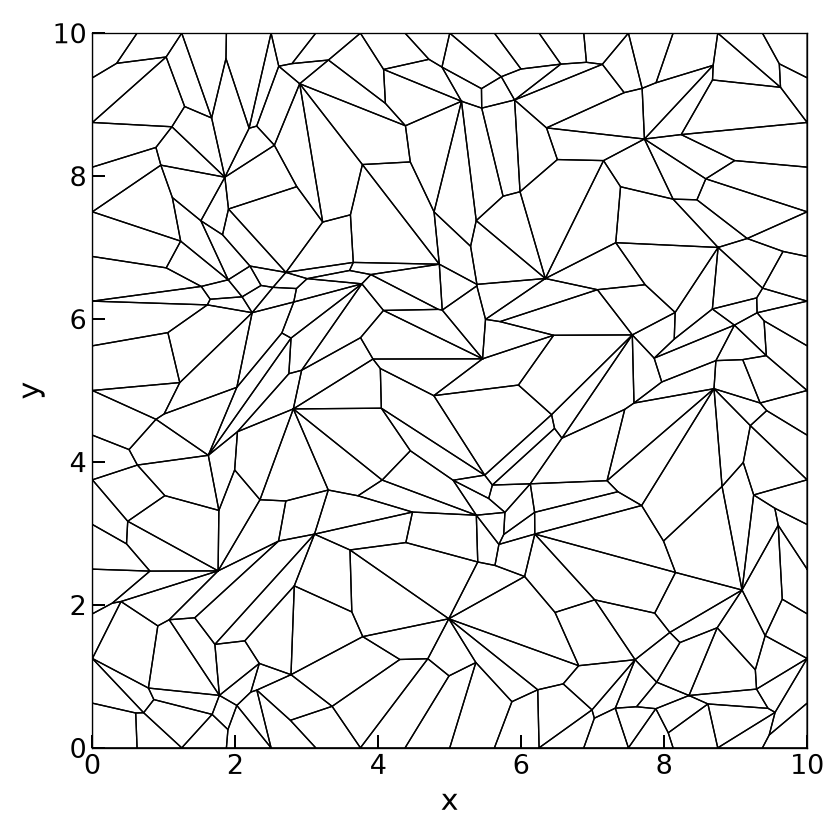}
	\caption{lower-quality}
	\end{subfigure}
\caption{ Quadrilateral  meshes for the isentropic vertex problem with size $h = 0.625$.}
	\label{fig:iso_quad_mesh}
\end{figure}

\begin{figure}
	\centering
	\begin{subfigure}{0.45\textwidth}
			\centering
			\includegraphics[width=0.7\linewidth]{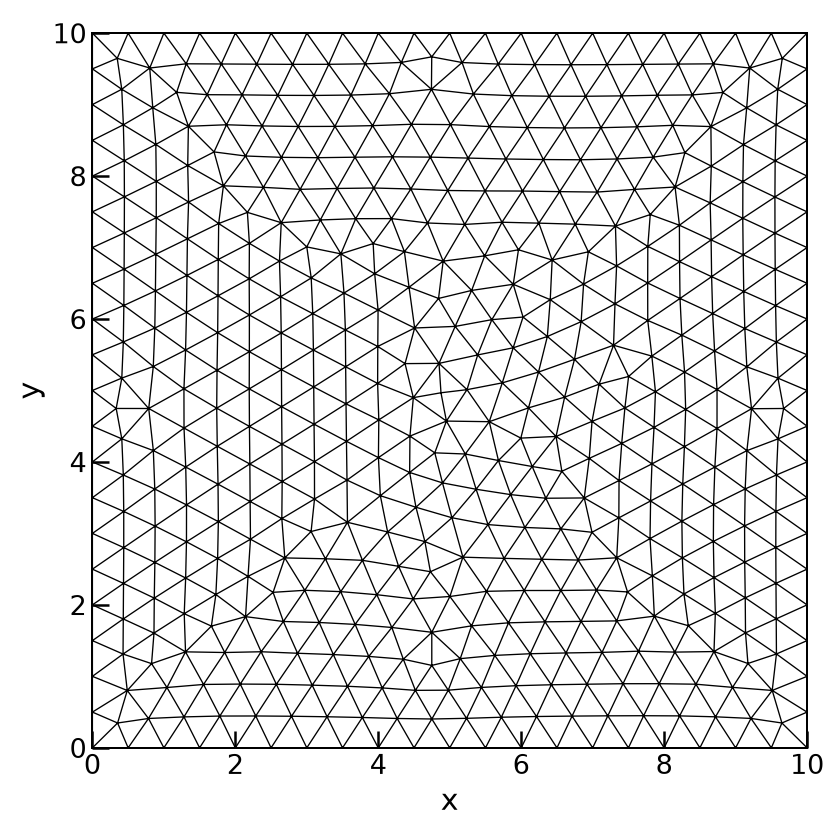}
			\caption{higher-quality}
		\end{subfigure}
	\begin{subfigure}{0.45\textwidth}
			\centering
			\includegraphics[width=0.7\linewidth]{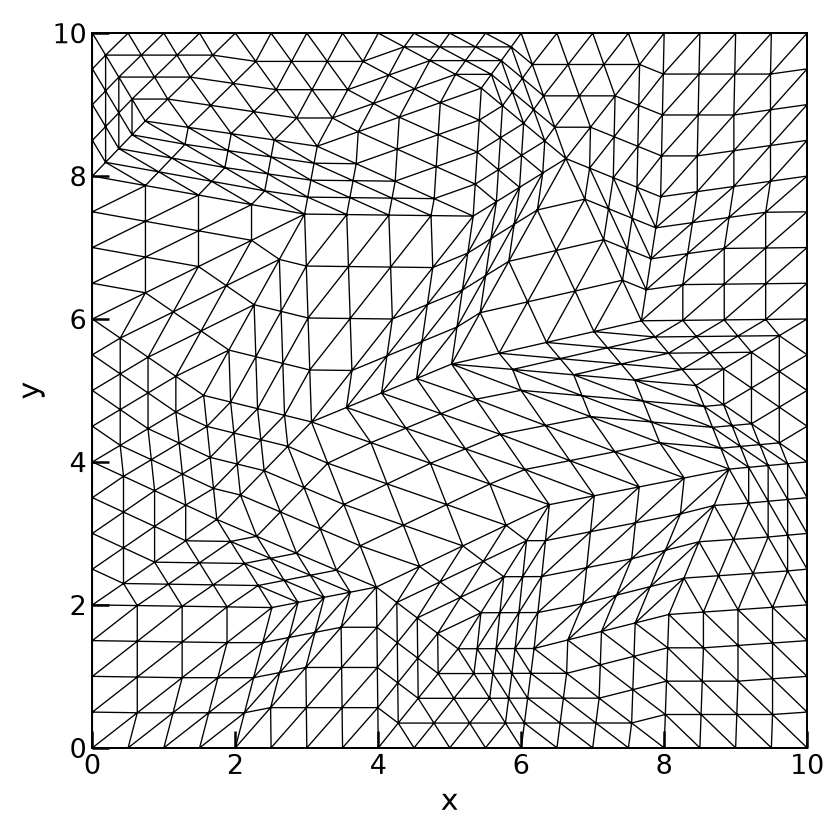}
			\caption{lower-quality}
		\end{subfigure}
	\caption{Triangular meshes for the isentropic vertex problem with size $h = 0.5$.}
	\label{fig:iso_tri_mesh}
\end{figure}

To evaluate the performance of the optimized schemes on meshes of different quality, two sets of successively refined meshes were considered for both quadrilateral and triangular element types,  one consisting of higher-quality meshes and the other of comparatively lower-quality meshes.
The coarsest quadrilateral and triangular meshes are shown in Figures \ref{fig:iso_quad_mesh}  and \ref{fig:iso_tri_mesh}, respectively. 
For the quadrilateral element type, the grid size is successively refined from $h=10/16$ to $h=10/256$, while the corresponding physical time step is reduced from $\Delta t=1/8$ to $\Delta t=1/128$.
For the triangular meshes, the grid size ranges from $h=1/2$ to $h=1/16$, with the corresponding physical time step ranging from $\Delta t=1/10$ to $\Delta t=1/80$.

In all computations, a CFL number of 40 is used to determine the local pseudo-time step, while the relaxation factor in the block SOR method is fixed at \(\omega_{\mathrm{SOR}}=1\).
The convergence of the inner iterations is monitored using the density residual. 
For the quadrilateral meshes, the inner iteration is terminated when the density residual is reduced by 9 orders of magnitude for the higher-quality meshes and by 8 orders of magnitude for the lower-quality meshes. For both higher- and lower-quality triangular meshes, a reduction of 9 orders of magnitude is required.

The \(L_1\), \(L_2\), and \(L_{\infty}\) errors of density and the corresponding convergence rates on the higher- and lower-quality quadrilateral meshes are summarized in Tables \ref{tal:iso_quad_high} and \ref{tal:iso_quad_low}, respectively. On the higher-quality meshes, all four  low-storage  VFV schemes recover the expected fourth-order accuracy. The behavior is markedly different on the lower-quality meshes.
The optimized  scheme and the scheme using the weights of Huang et al.  \eqref{huang} exhibit consistent error reduction under mesh refinement and recover fourth-order convergence on the finer meshes. 
In contrast, the reference and non-optimized schemes show deteriorated convergence behavior on the finest mesh. For the reference scheme, the \(L_2\) and \(L_\infty\) errors increase substantially, indicating a clear loss of convergence. For the non-optimized scheme, although the \(L_1\) error continues to decrease, its convergence order is reduced, while the \(L_2\) and \(L_\infty\) errors increase on the finest mesh.  This contrast suggests that the optimized scheme is less sensitive to mesh distortion and provides more robust accuracy on lower-quality meshes.
\begin{table}
	\centering
	\caption{Accuracy test results for the isentropic vortex problem on higher-quality quadrilateral meshes.}
	\begin{tabular}{c c c c c c c c}
		\hline
		Schemes & Grid size & $L_1$ error & Order & $L_2$ error & Order & $L_\infty$ error & Order \\
		\hline
	\multirow{5}{*}{Present}
& $5/8$   & $2.294\mathrm{E}{-3}$ & --   & $4.823\mathrm{E}{-3}$ & --   & $3.870\mathrm{E}{-2}$ & --   \\
& $5/16$  & $4.140\mathrm{E}{-4}$ & 2.47 & $1.072\mathrm{E}{-3}$ & 2.17 & $1.497\mathrm{E}{-2}$ & 1.37 \\
& $5/32$  & $1.125\mathrm{E}{-5}$ & 5.20 & $3.021\mathrm{E}{-5}$ & 5.15 & $3.995\mathrm{E}{-4}$ & 5.23 \\
& $5/64$  & $2.411\mathrm{E}{-7}$ & 5.54 & $5.316\mathrm{E}{-7}$ & 5.83 & $4.615\mathrm{E}{-6}$ & 6.44 \\
& $5/128$ & $1.071\mathrm{E}{-8}$ & 4.49 & $2.116\mathrm{E}{-8}$ & 4.65 & $1.650\mathrm{E}{-7}$ & 4.81 \\
		\hline
		\multirow{5}{*}{Reference}
		& $5/8$   & $3.715\mathrm{E}{-3}$ & --   & $9.193\mathrm{E}{-3}$ & --   & $7.037\mathrm{E}{-2}$ & --   \\
& $5/16$  & $7.829\mathrm{E}{-4}$ & 2.25 & $2.097\mathrm{E}{-3}$ & 2.13 & $3.021\mathrm{E}{-2}$ & 1.22 \\
& $5/32$  & $1.936\mathrm{E}{-5}$ & 5.34 & $5.259\mathrm{E}{-5}$ & 5.32 & $6.645\mathrm{E}{-4}$ & 5.51 \\
& $5/64$  & $2.300\mathrm{E}{-7}$ & 6.40 & $5.802\mathrm{E}{-7}$ & 6.50 & $5.983\mathrm{E}{-6}$ & 6.80 \\
& $5/128$ & $9.156\mathrm{E}{-9}$ & 4.65 & $1.718\mathrm{E}{-8}$ & 5.08 & $1.325\mathrm{E}{-7}$ & 5.50 \\
		\hline
		\multirow{5}{*}{Non-optimized}
		& $5/8$   & $1.200\mathrm{E}{-2}$ & --   & $3.092\mathrm{E}{-2}$ & --   & $2.605\mathrm{E}{-1}$ & --   \\
& $5/16$  & $1.961\mathrm{E}{-3}$ & 2.61 & $4.368\mathrm{E}{-3}$ & 2.82 & $3.556\mathrm{E}{-2}$ & 2.87 \\
& $5/32$  & $2.187\mathrm{E}{-4}$ & 3.17 & $5.339\mathrm{E}{-4}$ & 3.03 & $6.793\mathrm{E}{-3}$ & 2.39 \\
& $5/64$  & $5.149\mathrm{E}{-6}$ & 5.41 & $1.443\mathrm{E}{-5}$ & 5.21 & $1.711\mathrm{E}{-4}$ & 5.31 \\
& $5/128$ & $5.097\mathrm{E}{-8}$ & 6.66 & $1.447\mathrm{E}{-7}$ & 6.64 & $1.505\mathrm{E}{-6}$ & 6.83 \\
		\hline
		\multirow{5}{*}{Huang et al. \cite{huang2022high}}
& $5/8$   & $2.538\mathrm{E}{-3}$ & --   & $5.487\mathrm{E}{-3}$ & --   & $4.364\mathrm{E}{-2}$ & --   \\
& $5/16$  & $4.459\mathrm{E}{-4}$ & 2.51 & $1.166\mathrm{E}{-3}$ & 2.24 & $1.615\mathrm{E}{-2}$ & 1.43 \\
& $5/32$  & $1.291\mathrm{E}{-5}$ & 5.11 & $3.380\mathrm{E}{-5}$ & 5.11 & $4.215\mathrm{E}{-4}$ & 5.26 \\
& $5/64$  & $2.911\mathrm{E}{-7}$ & 5.47 & $6.617\mathrm{E}{-7}$ & 5.67 & $6.053\mathrm{E}{-6}$ & 6.12 \\
& $5/128$ & $1.251\mathrm{E}{-8}$ & 4.54 & $2.596\mathrm{E}{-8}$ & 4.67 & $2.090\mathrm{E}{-7}$ & 4.86 \\
		\hline
	\end{tabular}
	\label{tal:iso_quad_high}
\end{table}
\begin{table}
	\centering
	\caption{Accuracy test results for the isentropic vortex problem on lower-quality quadrilateral meshes.}
	\begin{tabular}{c c c c c c c c}
		\hline
		Schemes & Grid size & $L_1$ error & Order & $L_2$ error & Order & $L_\infty$ error & Order \\
		\hline
\multirow{5}{*}{Present}
& $5/8$    & $7.140\mathrm{E}{-3}$ & --   & $1.032\mathrm{E}{-2}$ & --   & $4.703\mathrm{E}{-2}$ & --   \\
& $5/16$   & $2.087\mathrm{E}{-3}$ & 2.10 & $4.178\mathrm{E}{-3}$ & 1.55 & $3.379\mathrm{E}{-2}$ & 0.57 \\
& $5/32$   & $2.738\mathrm{E}{-4}$ & 3.24 & $5.857\mathrm{E}{-4}$ & 3.14 & $6.151\mathrm{E}{-3}$ & 2.72 \\
& $5/64$   & $1.698\mathrm{E}{-5}$ & 4.20 & $3.456\mathrm{E}{-5}$ & 4.28 & $5.716\mathrm{E}{-4}$ & 3.59 \\
&$5/128$  & $6.216\mathrm{E}{-7}$ & 4.88 & $1.209\mathrm{E}{-6}$ & 4.94 & $2.499\mathrm{E}{-5}$ & 4.62 \\
\hline
\multirow{5}{*}{Referecne}
&$5/8$   & $7.731\mathrm{E}{-3}$ & --    & $1.697\mathrm{E}{-2}$ & --    & $1.225\mathrm{E}{-1}$ & --    \\
& $5/16$   & $2.491\mathrm{E}{-3}$ & 1.94  & $4.943\mathrm{E}{-3}$ & 2.11  & $3.897\mathrm{E}{-2}$ & 1.96  \\
& $5/32$  & $4.353\mathrm{E}{-4}$ & 2.79  & $9.856\mathrm{E}{-4}$ & 2.57  & $1.231\mathrm{E}{-2}$ & 1.84  \\
& $5/64$  & $2.550\mathrm{E}{-5}$ & 4.29  & $5.851\mathrm{E}{-5}$ & 4.27  & $1.079\mathrm{E}{-3}$ & 3.68  \\
& $5/128$  & $2.065\mathrm{E}{-5}$ & 0.31  & $7.544\mathrm{E}{-4}$ & -3.77 & $8.246\mathrm{E}{-1}$ & -9.79 \\
\hline
\multirow{5}{*}{Non-optimized}
& $5/8$  & $1.391\mathrm{E}{-2}$ & --    & $3.326\mathrm{E}{-2}$ & --    & $2.394\mathrm{E}{-1}$ & --    \\
& $5/16$  & $3.919\mathrm{E}{-3}$ & 2.17  & $7.689\mathrm{E}{-3}$ & 2.50  & $6.163\mathrm{E}{-2}$ & 2.32  \\
&$5/32$ & $1.318\mathrm{E}{-3}$ & 1.74  & $2.898\mathrm{E}{-3}$ & 1.56  & $3.739\mathrm{E}{-2}$ & 0.80  \\
&$5/64$   & $1.560\mathrm{E}{-4}$ & 3.22  & $3.338\mathrm{E}{-4}$ & 3.27  & $4.396\mathrm{E}{-3}$ & 3.23  \\
&$5/128$  & $2.044\mathrm{E}{-5}$ & 3.00  & $5.359\mathrm{E}{-4}$ & -0.70 & $6.058\mathrm{E}{-1}$ & -7.26 \\
		\hline
		 \multirow{5}{*}{Huang et al. \cite{huang2022high}}
& $5/8$   & $7.467\mathrm{E}{-3}$ & --   & $1.081\mathrm{E}{-2}$ & --   & $4.769\mathrm{E}{-2}$ & --   \\
& $5/16$   & $2.139\mathrm{E}{-3}$ & 2.14 & $4.284\mathrm{E}{-3}$ & 1.58 & $3.518\mathrm{E}{-2}$ & 0.52 \\
& $5/32$ & $3.044\mathrm{E}{-4}$ & 3.11 & $6.476\mathrm{E}{-4}$ & 3.02 & $7.400\mathrm{E}{-3}$ & 2.49 \\
& $5/64$ & $1.912\mathrm{E}{-5}$ & 4.18 & $4.006\mathrm{E}{-5}$ & 4.20 & $7.137\mathrm{E}{-4}$ & 3.53 \\
& $5/128$& $7.669\mathrm{E}{-7}$ & 4.74 & $1.522\mathrm{E}{-6}$ & 4.82 & $3.065\mathrm{E}{-5}$ & 4.64 \\
		\hline
	\end{tabular}
	\label{tal:iso_quad_low}
\end{table}

\begin{figure}
	\centering
	\begin{subfigure}{0.49\textwidth}
		\centering
		\includegraphics[width=0.7\linewidth]{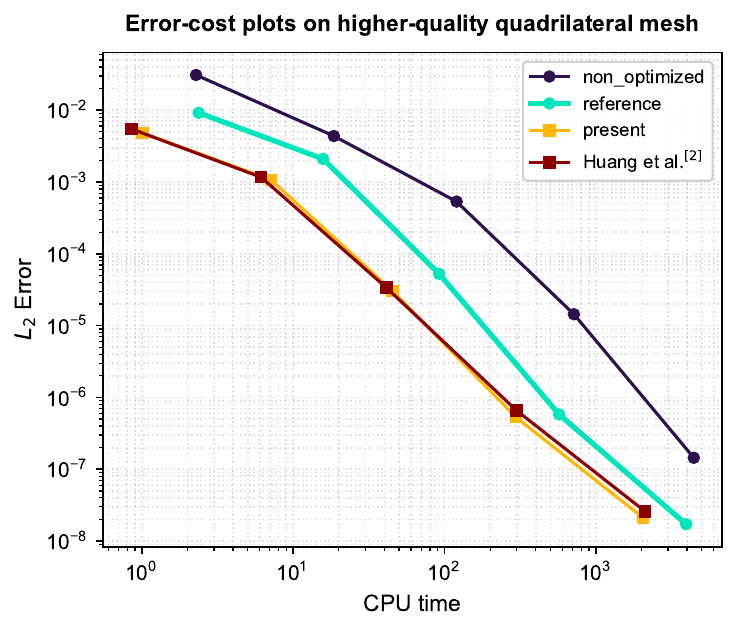}
		\caption{high-quality}
	\end{subfigure}
	\begin{subfigure}{0.49\textwidth}
		\centering
		\includegraphics[width=0.7\linewidth]{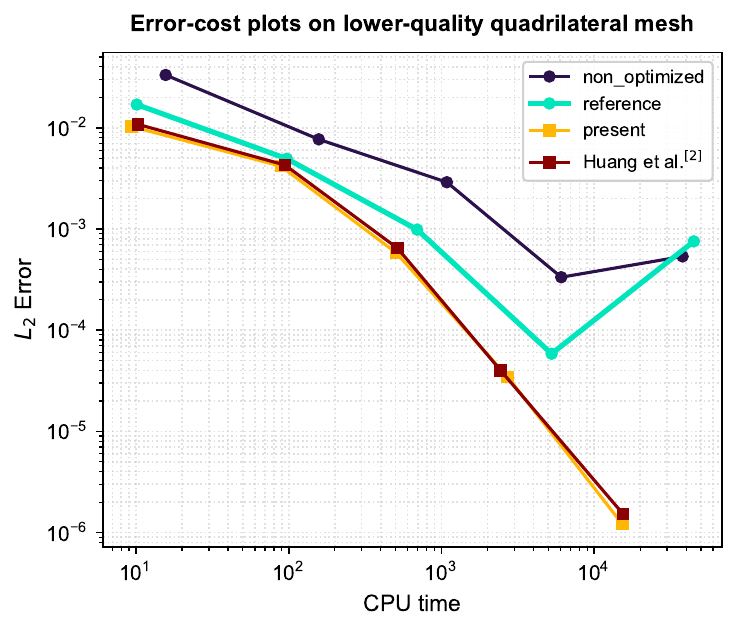}
		\caption{low-quality}
	\end{subfigure}
	\caption{Error-cost plots for the isentropic vortex problem on quadrilateral meshes.}
	\label{fig:iso_quad_cost}
\end{figure}

The error-cost plots  for comparisons with the aforementioned three low-storage VFV schemes on both higher-quality and lower-quality quadrilateral meshes are shown in Figure \ref{fig:iso_quad_cost}. In Figure  \ref{fig:iso_quad_cost}, we can notice that, the optimized  low-storage VFV scheme is much  more efficient than the reference and non-optimized low-storage VFV schemes, and performs closely to the scheme with the weights from Huang et al. \eqref{huang}.

The $L_1$, $L_2$ and $L_{\infty}$ density errors and rates of convergence on higher-quality and lower-quality  triangular  meshes are listed in Table \ref{tal:iso_tri_high}   and  \ref{tal:iso_tri_low}. The results in Table \ref{tal:iso_tri_high} and \ref{tal:iso_tri_low} show that  the  low-storage VFV schemes with the optimized, reference and non-optimized weights achieve the theoretical fourth-order accuracy.  The computation by the low-storage VFV scheme with the weights of Huang et al.  on the lower-quality mesh with $h=1/4$ produced NaN values during the simulation. Hence, the corresponding errors and convergence orders are not reported, and only the available results up to $h=1/2$ are included, which further indicates the necessity of optimizing the weights for the proposed scheme to improve its robustness.

\begin{table}
	\centering
	\caption{Accuracy test results for the isentropic vortex problem on higher-quality triangular meshes}
	\begin{tabular}{c c c c c c c c}
		\hline
		Schemes & Grid size & $L_1$ error & Order & $L_2$ error & Order & $L_\infty$ error & Order \\
		\hline
	\multirow{5}{*}{Present}
& $1/2$  & $2.3190\mathrm{E}{-4}$ & --   & $5.4041\mathrm{E}{-4}$ & --   & $6.5174\mathrm{E}{-3}$ & --   \\
& $1/4$  & $6.3560\mathrm{E}{-6}$ & 5.64 & $1.4738\mathrm{E}{-5}$ & 5.65 & $2.4454\mathrm{E}{-4}$ & 5.15 \\
& $1/8$  & $2.3788\mathrm{E}{-7}$ & 4.56 & $4.1984\mathrm{E}{-7}$ & 4.93 & $5.6252\mathrm{E}{-6}$ & 5.23 \\
& $1/16$ & $1.3107\mathrm{E}{-8}$ & 4.25 & $2.4224\mathrm{E}{-8}$ & 4.18 & $3.8568\mathrm{E}{-7}$ & 3.93 \\
				\hline
	\multirow{5}{*}{Reference}
& $1/2$  & $4.9661\mathrm{E}{-4}$ & --   & $1.3282\mathrm{E}{-3}$ & --   & $1.9438\mathrm{E}{-2}$ & --   \\
& $1/4$  & $1.2202\mathrm{E}{-5}$ & 5.81 & $3.2555\mathrm{E}{-5}$ & 5.82 & $4.6985\mathrm{E}{-4}$ & 5.84 \\
& $1/8$  & $2.2725\mathrm{E}{-7}$ & 5.52 & $4.1010\mathrm{E}{-7}$ & 6.07 & $7.7282\mathrm{E}{-6}$ & 5.70 \\
& $1/16$ & $1.2584\mathrm{E}{-8}$ & 4.24 & $2.3109\mathrm{E}{-8}$ & 4.21 & $3.9111\mathrm{E}{-7}$ & 4.37 \\
				\hline
	\multirow{5}{*}{Non-optimized}
& $1/2$  & $1.6306\mathrm{E}{-3}$ & --   & $3.8540\mathrm{E}{-3}$ & --   & $4.5837\mathrm{E}{-2}$ & --   \\
& $1/4$  & $1.3617\mathrm{E}{-4}$ & 3.89 & $3.0091\mathrm{E}{-4}$ & 4.00 & $2.7220\mathrm{E}{-3}$ & 4.43 \\
& $1/8$  & $2.6404\mathrm{E}{-6}$ & 5.47 & $7.2948\mathrm{E}{-6}$ & 5.16 & $9.7688\mathrm{E}{-5}$ & 4.61 \\
& $1/16$ & $2.7899\mathrm{E}{-8}$ & 6.67 & $6.3717\mathrm{E}{-8}$ & 6.95 & $9.7120\mathrm{E}{-7}$ & 6.76 \\
				\hline
	\multirow{5}{*}{Huang et al. \cite{huang2022high}}
& $1/2$  & $2.2585\mathrm{E}{-4}$ & --   & $4.9698\mathrm{E}{-4}$ & --   & $5.3262\mathrm{E}{-3}$ & --   \\
& $1/4$  & $1.1727\mathrm{E}{-5}$ & 4.64 & $2.8247\mathrm{E}{-5}$ & 4.50 & $4.0011\mathrm{E}{-4}$ & 4.06 \\
& $1/8$  & $5.7987\mathrm{E}{-7}$ & 4.17 & $1.3050\mathrm{E}{-6}$ & 4.26 & $9.4775\mathrm{E}{-6}$ & 5.19 \\
& $1/16$ & $2.4191\mathrm{E}{-8}$ & 4.65 & $5.5060\mathrm{E}{-8}$ & 4.64 & $5.2841\mathrm{E}{-7}$ & 4.23 \\
				\hline
	\end{tabular}
	\label{tal:iso_tri_high}
\end{table}
\begin{table}
	\centering
	\caption{Accuracy test results for the isentropic vortex problem on lower-quality triangular meshes.}
	\begin{tabular}{c c c c c c c c}
		\hline
		Schemes & Grid size & $L_1$ error & Order & $L_2$ error & Order & $L_\infty$ error & Order \\
		\hline
	\multirow{5}{*}{Present}
& $1/2$  & $2.8380\mathrm{E}{-3}$ & --   & $4.2873\mathrm{E}{-3}$ & --   & $1.9049\mathrm{E}{-2}$ & --   \\
& $1/4$  & $1.3742\mathrm{E}{-4}$ & 4.37 & $2.0365\mathrm{E}{-4}$ & 4.40 & $1.2586\mathrm{E}{-3}$ & 3.92 \\
& $1/8$  & $3.0961\mathrm{E}{-6}$ & 5.47 & $4.5129\mathrm{E}{-6}$ & 5.50 & $2.7328\mathrm{E}{-5}$ & 5.53 \\
& $1/16$ & $1.5883\mathrm{E}{-7}$ & 4.28 & $2.2621\mathrm{E}{-7}$ & 4.32 & $1.5423\mathrm{E}{-6}$ & 4.15 \\
				\hline
	\multirow{5}{*}{Reference}
& $1/2$  & $2.2162\mathrm{E}{-3}$ & --   & $4.0921\mathrm{E}{-3}$ & --   & $2.8945\mathrm{E}{-2}$ & --   \\
& $1/4$  & $1.6045\mathrm{E}{-4}$ & 3.79 & $2.5627\mathrm{E}{-4}$ & 4.00 & $2.1617\mathrm{E}{-3}$ & 3.74 \\
& $1/8$  & $3.3626\mathrm{E}{-6}$ & 5.58 & $5.5679\mathrm{E}{-6}$ & 5.52 & $5.5177\mathrm{E}{-5}$ & 5.29 \\
& $1/16$ & $1.4233\mathrm{E}{-7}$ & 4.56 & $2.0882\mathrm{E}{-7}$ & 4.74 & $1.6549\mathrm{E}{-6}$ & 5.06 \\
				\hline
\multirow{5}{*}{Non-optimized}
& $1/2$  & $3.8135\mathrm{E}{-3}$ & --   & $7.0324\mathrm{E}{-3}$ & --   & $6.3219\mathrm{E}{-2}$ & --   \\
& $1/4$  & $8.1914\mathrm{E}{-4}$ & 2.22 & $1.4812\mathrm{E}{-3}$ & 2.25 & $1.6262\mathrm{E}{-2}$ & 1.96 \\
& $1/8$  & $3.7842\mathrm{E}{-5}$ & 4.44 & $6.1674\mathrm{E}{-5}$ & 4.59 & $5.7102\mathrm{E}{-4}$ & 4.83 \\
& $1/16$ & $6.9997\mathrm{E}{-7}$ & 5.76 & $1.1581\mathrm{E}{-6}$ & 5.73 & $9.1670\mathrm{E}{-6}$ & 5.96 \\
		\hline
		\multirow{2}{*}{Huang et al. \cite{huang2022high}}
		& $1/2$ & $1.2814\mathrm{E}{-2}$ & -- & $2.2393\mathrm{E}{-2}$ & -- & $1.5868\mathrm{E}{-1}$ & -- \\
		& $1/4$     & --&--& --& --& -- & --\\		
		\hline
	\end{tabular}
	\label{tal:iso_tri_low}
\end{table}

\begin{figure}
	\centering
	\begin{subfigure}{0.49\textwidth}
		\centering
		\includegraphics[width=0.7\linewidth]{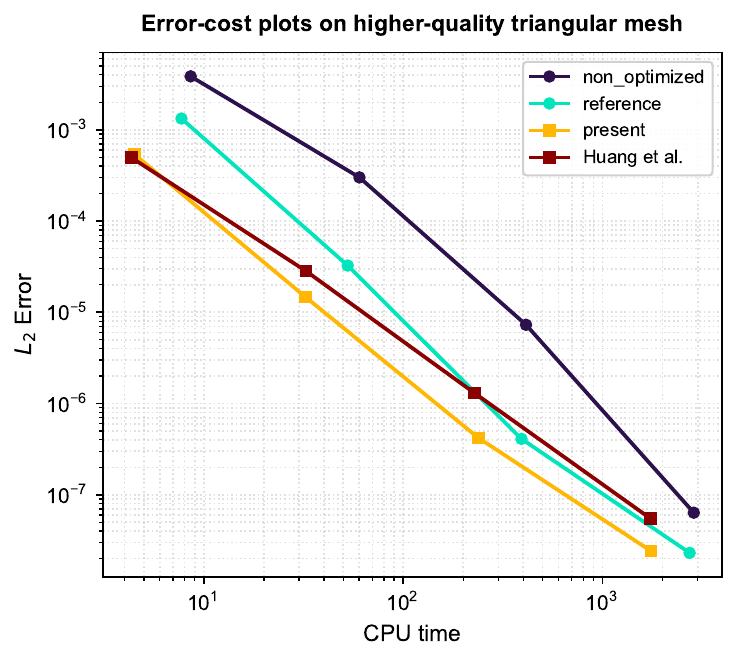}
		\caption{high-quality}
	\end{subfigure}
	\begin{subfigure}{0.49\textwidth}
		\centering
		\includegraphics[width=0.7\linewidth]{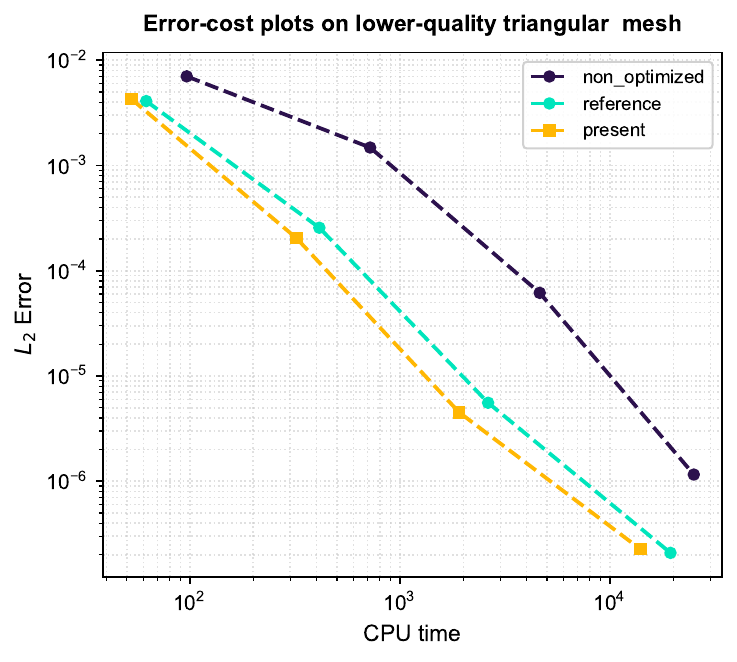}
		\caption{low-quality}
	\end{subfigure}
	\caption{Error-cost plots for the isentropic vortex problem on triangular meshes.}
	\label{fig:iso_tri_cost}
\end{figure}

The error-cost plots  for comparisons with the aforementioned low-storage VFV schemes on both higher-quality and lower-quality  triangular  meshes are shown in  Figure \ref{fig:iso_tri_cost}. Due to the occurrence of NaN values on the lower-quality meshes when using the weights of Huang et al., the corresponding case is excluded from Figure \ref{fig:iso_tri_cost}.
In Figure \ref{fig:iso_tri_cost}, we can notice that, the optimized  low-storage VFV scheme is much  more efficient than the reference and non-optimized low-storage VFV schemes.

We also use this isentropic vortex problem to test the memory cost reduction compared with the conventional VFV scheme with the reference weights on the quadrilateral and triangular meshes with grid size $h=10/256$ and $h=10/160$, respectively. The results are shown in Table \ref{tal:storage}. 
Here, reconstruction memory reduction denotes the percentage decrease in reconstruction matrix storage, whereas global memory reduction denotes the percentage decrease in peak physical memory usage measured at runtime. Both reductions are evaluated for the low-storage VFV scheme relative to the conventional VFV scheme.
It can be seen that the low-storage VFV  scheme significantly reduces the global memory requirement across different element types.
\begin{table}[width=.75\linewidth,cols=3]
	\caption{Memory reduction achieved by  the low-storage variational finite volume scheme.}\label{tal:storage}
	\begin{tabular*}{\tblwidth}{@{}CCCC@{} }
		\hline
		Mesh  &Grid size &Reconstruction memory reduction & Global memory reduction   \\
		\hline
		Quadrilateral & 10/256 &80\%  & 42.4\% \\ 
		Triangular         & 10/160  &75\%   & 37.6\%  \\
		\hline   
	\end{tabular*}
\end{table}
\begin{rmk}
	Due to the NaN issue occurring for the low-storage VFV scheme designed with the weights of Huang et al. \cite{huang2022high}  on the lower-quality triangular meshes, subsequent examples will no longer display results using these weights.
\end{rmk}

\subsubsection{Subsonic flow past a NACA0012 airfoil}			
This test case is used to assess the convergence performance of the low-storage VFV schemes for steady-state problems. An inviscid subsonic flow over a NACA0012 airfoil is considered at an angle of attack of \(\alpha=2^\circ\) and a free-stream Mach number of \(Ma_{\infty}=0.5\). The computation is initialized using the free-stream flow conditions.

\begin{figure}
	\centering
	\includegraphics[width=.4\textwidth]{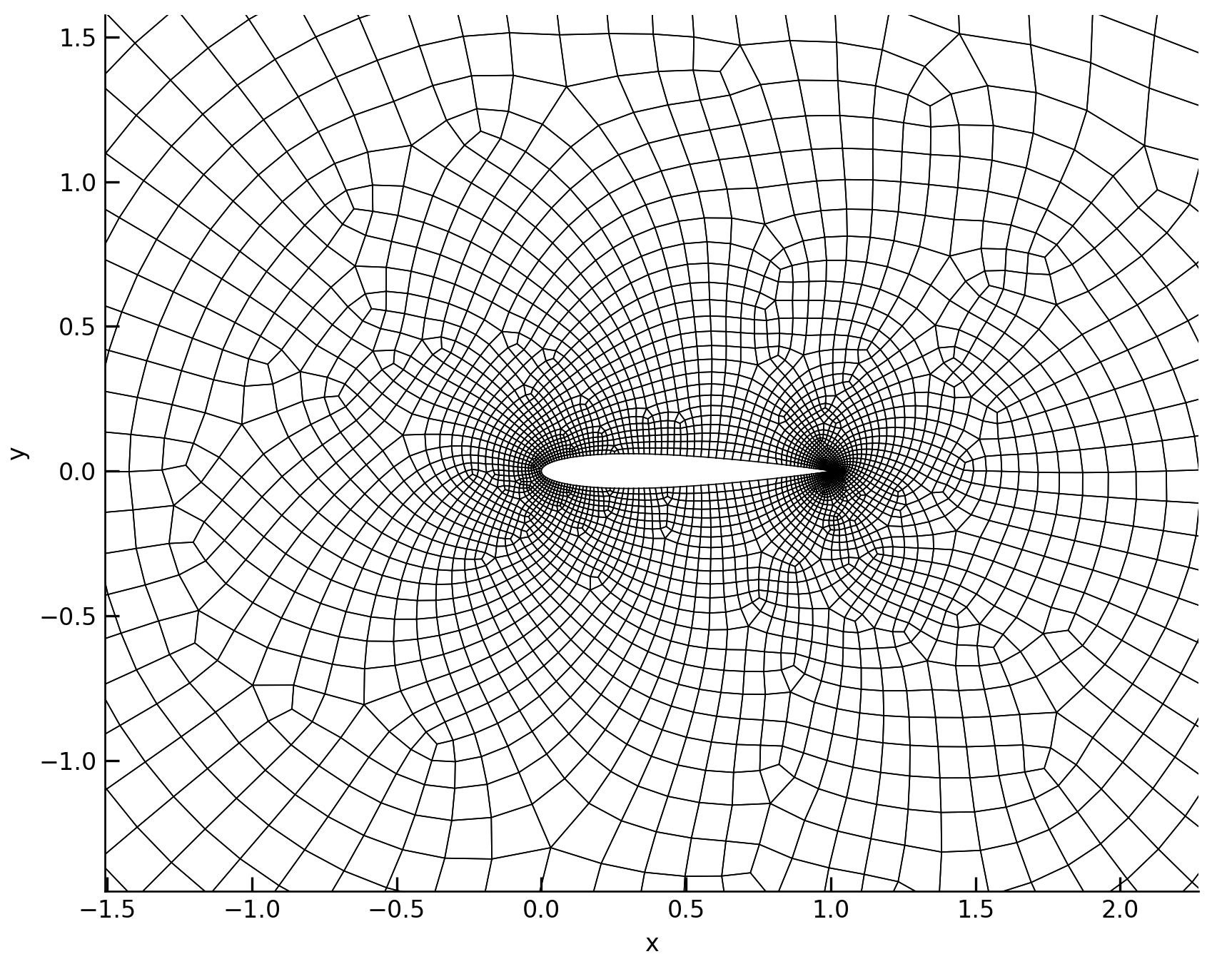}
	\caption{Quadrilateral mesh for the subsonic flow past a NACA0012 airfoil problem.}
	\label{Close-up}
\end{figure}

Only quadrilateral element type is considered for this test case. The computational domain, $[0,10]^2$, is discretized using an O-type quadrilateral mesh consisting of 5,143 elements and 5,253 grid points, with 150 grid points distributed along the airfoil surface. A close-up view of the mesh in the vicinity of the airfoil is shown in Figure~\ref{Close-up}.
The local pseudo-time step is determined using a CFL number of 40, with the relaxation factor in the block SOR method set to \(\omega_{\mathrm{SOR}}=1.3\).

\begin{figure}
	\centering
	\begin{subfigure}{0.45\textwidth}
		\centering
		\includegraphics[width=0.8\linewidth]{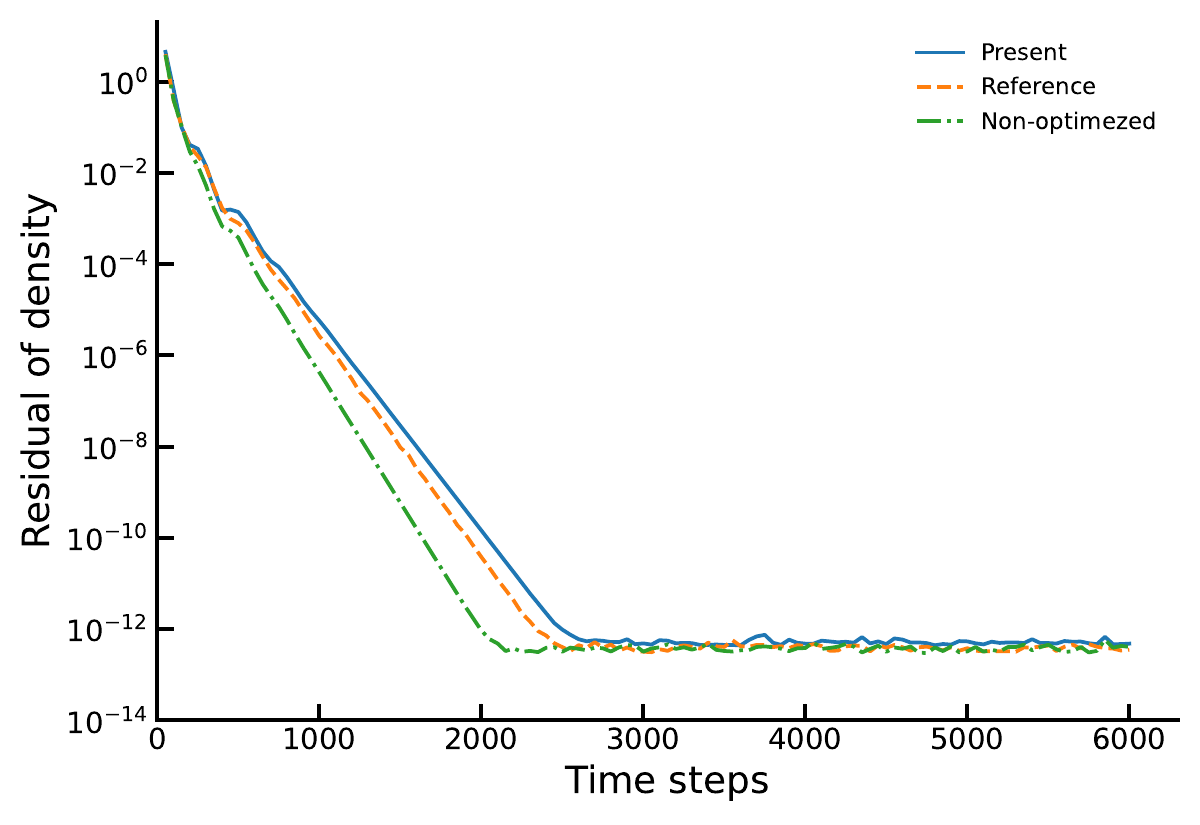}
	\end{subfigure}
	\begin{subfigure}{0.45\textwidth}
		\centering
		\includegraphics[width=0.8\linewidth]{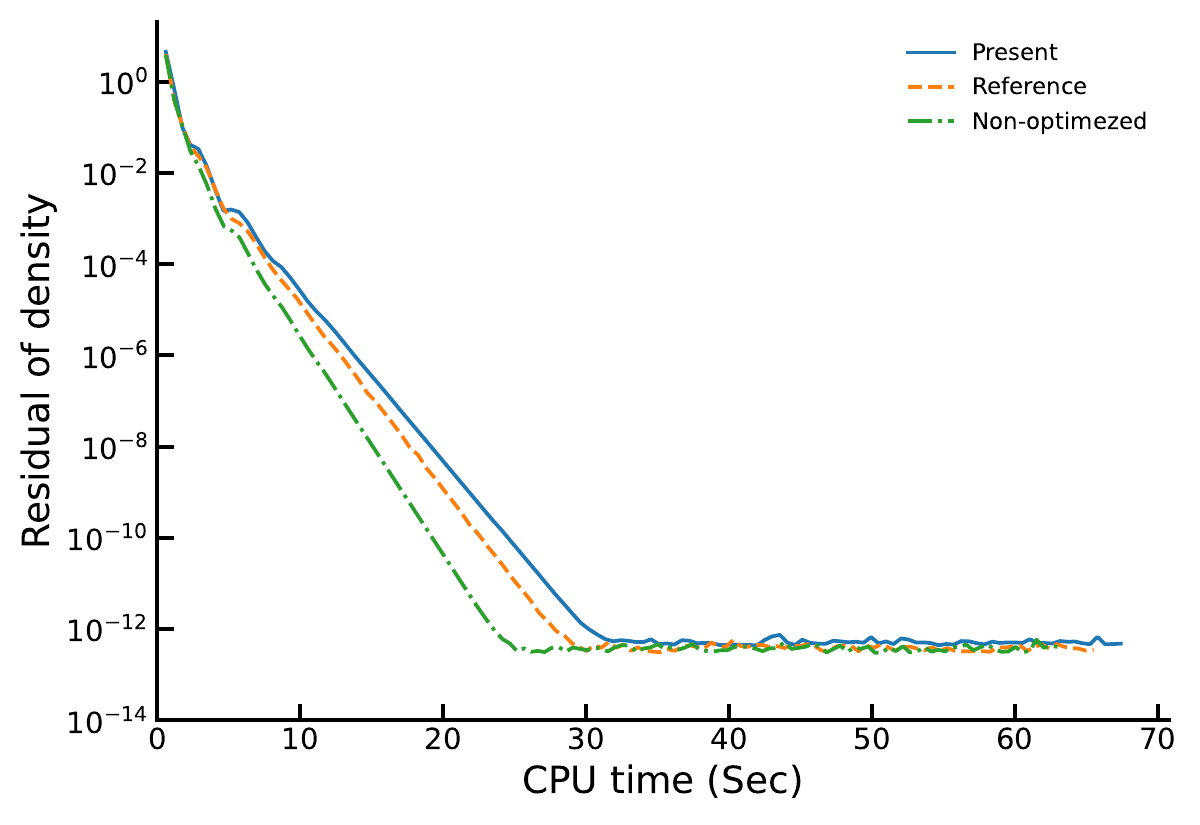}
	\end{subfigure}
	\caption{Convergence history comparison for subsonic flow past a NACA0012 airfoil problem.}
	\label{fig:naca_residual}
\end{figure}

As shown in Figure \ref{fig:naca_residual}, all the schemes converge to machine precision, indicating satisfactory convergence behavior for the steady-state problem. In addition, the CPU times required to reach the steady-state solution are nearly identical among the different schemes. 
The  $L_1,L_2$ and $L_{\infty}$ errors of entropy production are summarized in Table\ref{tab:entropy}. 
The optimized scheme consistently achieves the lowest errors among the three schemes in all three norms.
Compared with the reference scheme, the  $L_1,L_2$ and $L_{\infty}$ errors are reduced by approximately 38.6\%, 36.6\%, and 30.2\%, respectively. More substantial reductions are observed relative to the non-optimized scheme. Considering that the different schemes require nearly the same CPU time to reach the steady-state solution, these results indicate that the optimized scheme achieves improved solution accuracy without increasing the computational cost.
\begin{table}[width=.55\linewidth,cols=4]
	\caption{Entropy errors of the steady-state solution.}		\label{tab:entropy}
	\begin{tabular*}{\tblwidth}{@{} CCCC@{} }
		\hline
		Entropy error	& Present &  Reference & Non-optimized \\
		\hline
		$L_1$  & 3.27E-4 & 5.33E-4 & 1.85E-3 \\
		$L_2$  & 1.44E-3 & 2.27E-3 & 6.17E-3 \\
		$L_\infty$ & 1.96E-2 & 2.81E-2 & 6.02E-2 \\
		\hline
	\end{tabular*}
\end{table}

\subsubsection{Double Mach reflection problem}	
The double Mach reflection problem \cite{woodward1984numerical} is a widely used benchmark for evaluating the shock-capturing capability of high-resolution numerical schemes. The computational domain is $[0,4]\times[0,1]$, with a reflecting wall imposed along the bottom boundary for $x\geq 1/6$. Initially, a right moving Mach 10 shock intersects the bottom boundary at $(x,y)=(1/6,0)$ and is inclined at an angle of $60^\circ$ with respect to the $x$-axis. The simulation is advanced to the final time $T=0.2$.

Comparisons between the optimized and reference schemes are performed on both quadrilateral and triangular meshes.
For the quadrilateral  element type, a grid size of  $h=1/360$ is used with a physical time step of $\Delta t=1\times10^{-4}$, 
whereas for the triangular element type, a grid size of $h=1/240$  is employed with $\Delta t=2\times10^{-4}$.
For both mesh types, the local pseudo-time step is determined using a CFL number of 10, with the relaxation factor in the block SOR method set to \(\omega_{\mathrm{SOR}}=1.3\).
The inner iteration at each physical time step is terminated when the density residual is reduced by 3 orders of magnitude.

\begin{figure}
	\centering
	\begin{subfigure}{0.48\textwidth}
		\centering
		\includegraphics[width=\linewidth]{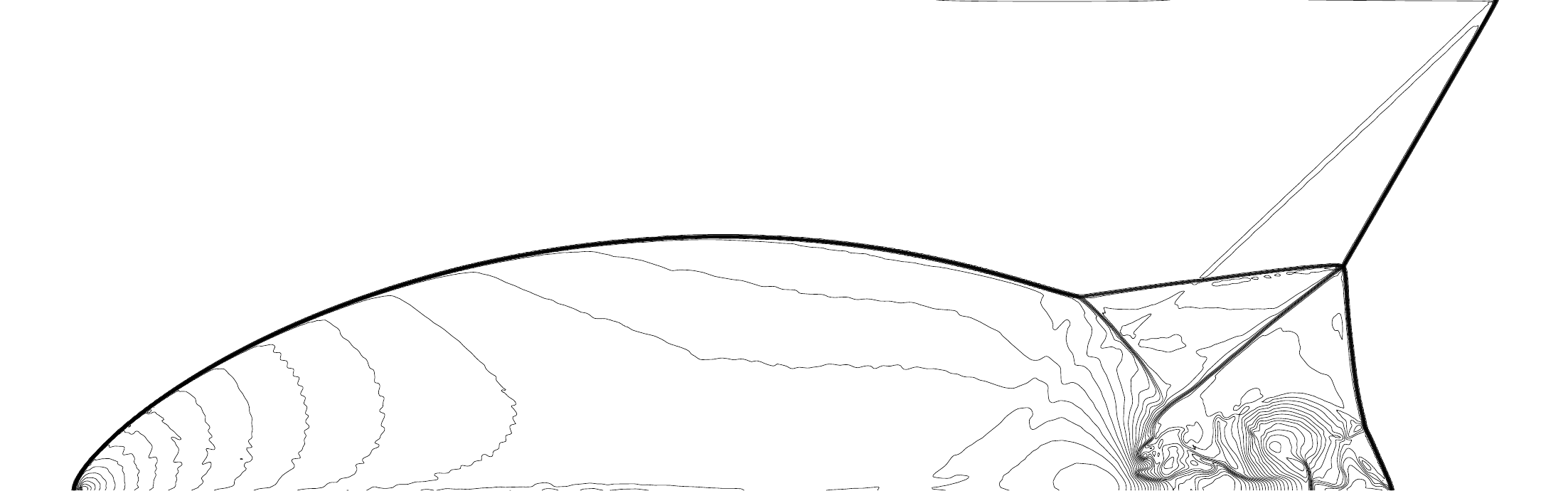}
		\caption{Reference}
	\end{subfigure}
	\hfill
	\begin{subfigure}{0.48\textwidth}
		\centering
		\includegraphics[width=\linewidth]{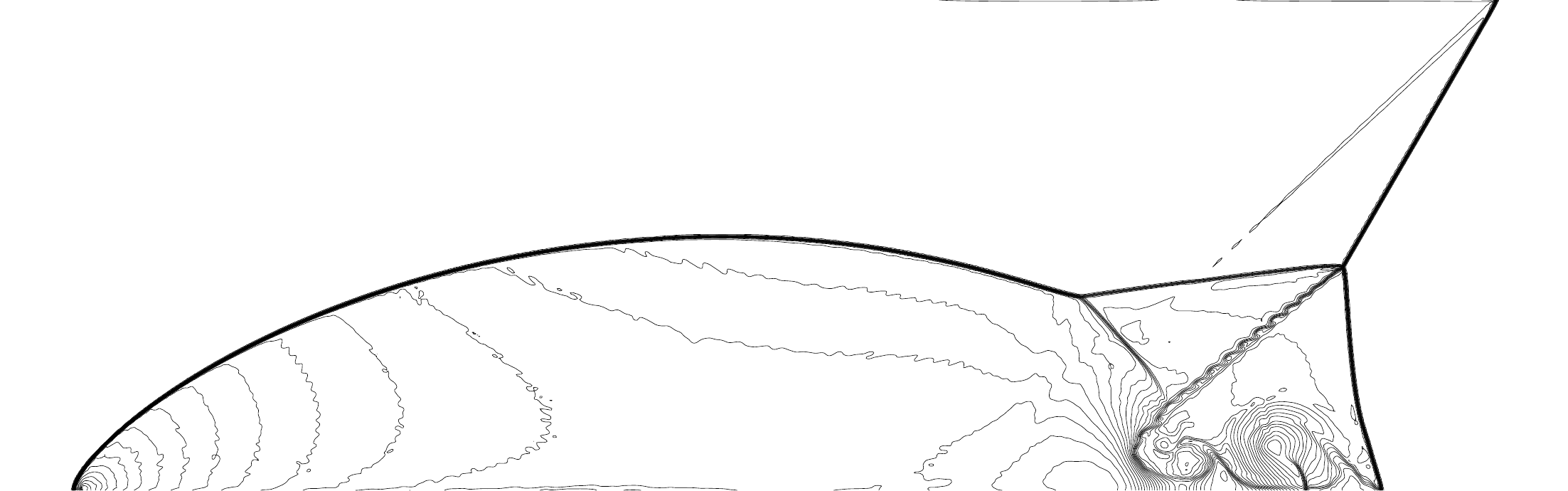}
		\caption{Present}
	\end{subfigure}
	\caption{Comparison of density contours for the double Mach reflection problem at $T=0.2$ on a quadrilateral mesh with grid size $h=1/360$, obtained using the low-storage VFV schemes with the WBAP limiter and troubled-cell detector.}	
	\label{fig:DM_quad}
\end{figure}

\begin{figure}
	\centering
	\begin{subfigure}{0.48\textwidth}
		\centering
		\includegraphics[width=0.8\linewidth]{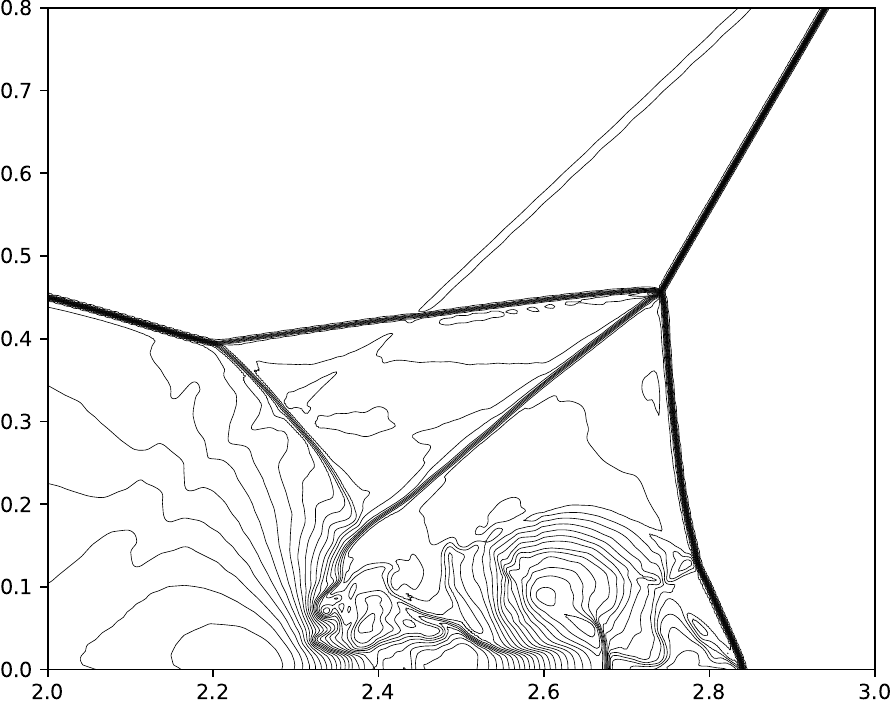}
		\caption{Reference}
	\end{subfigure}
	\hfill
	\begin{subfigure}{0.48\textwidth}
		\centering
		\includegraphics[width=0.8\linewidth]{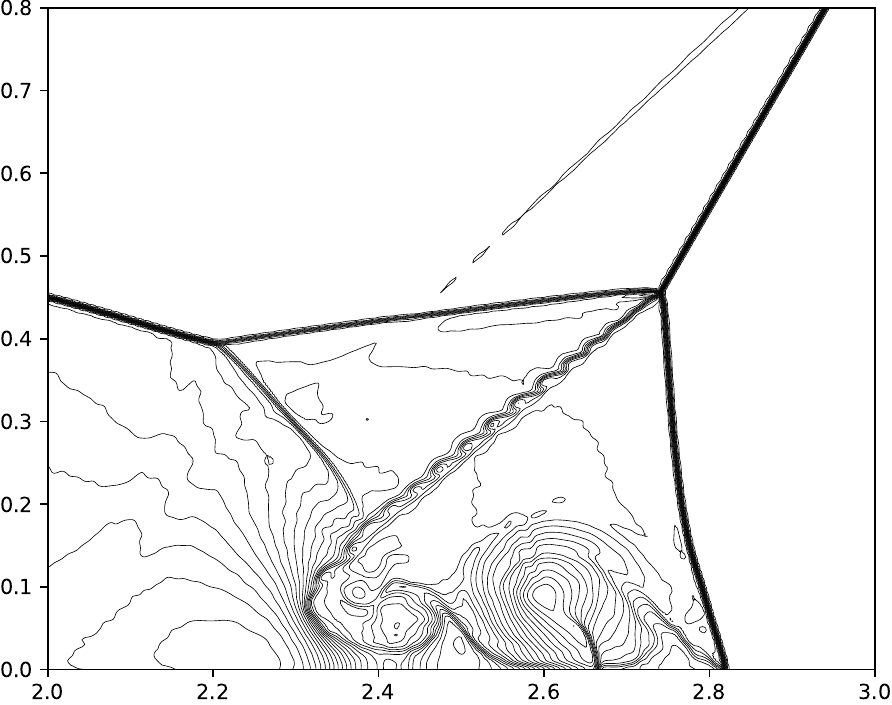}
		\caption{Present}
	\end{subfigure}
	\caption{Close-up view around the double Mach stem of Figure \ref{fig:DM_quad}.}
	\label{fig:DM_quad_big}
\end{figure}

Figures \ref{fig:DM_quad} and \ref{fig:DM_quad_big} show density contour plots generated by the low-storage VFV schemes on the quadrilateral mesh. As shown in these figures, both schemes produce essentially non-oscillatory solutions.  However, the optimized scheme resolves the complex flow structures more sharply than the reference one.  In particular, it captures a clearer shear layer emanating from the triple point and more detailed vortex structures near the Mach stem. Moreover, the Mach stem is better preserved and less distorted in the optimized result, whereas the reference scheme produces a more smeared shear layer and a slightly distorted Mach stem, indicating reduced shock-capturing resolution.

\begin{figure}
	\centering
	\begin{subfigure}{0.48\textwidth}
		\centering
		\includegraphics[width=\linewidth]{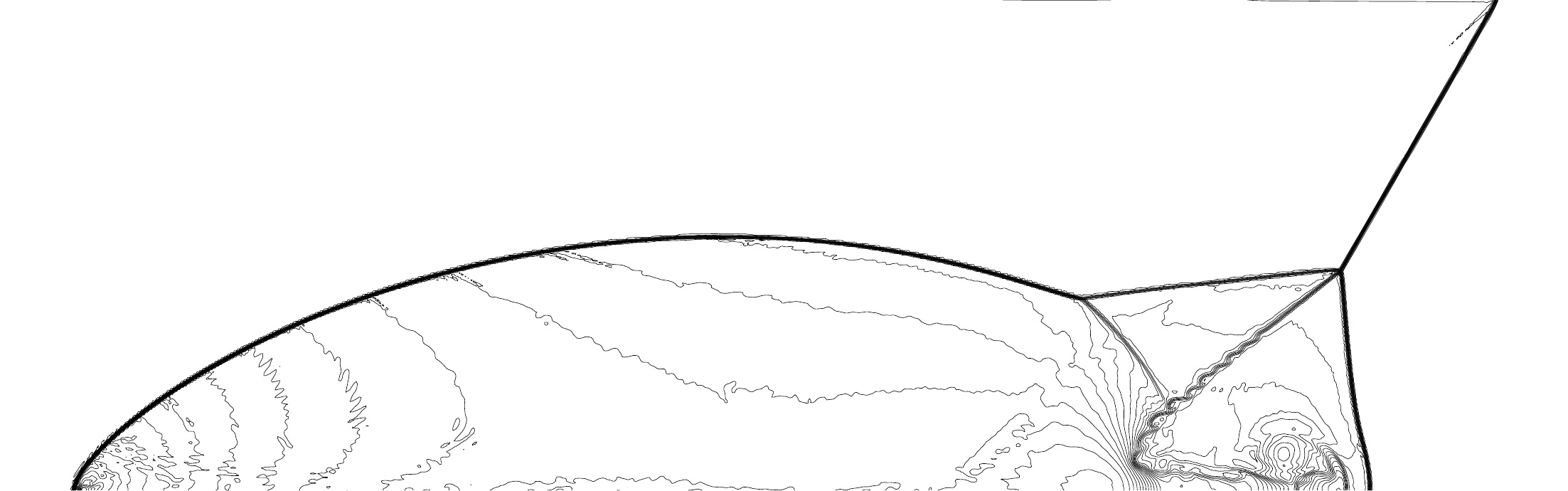}
		\caption{Reference}		
	\end{subfigure}
	\hfill
	\begin{subfigure}{0.48\textwidth}
		\centering
		\includegraphics[width=\linewidth]{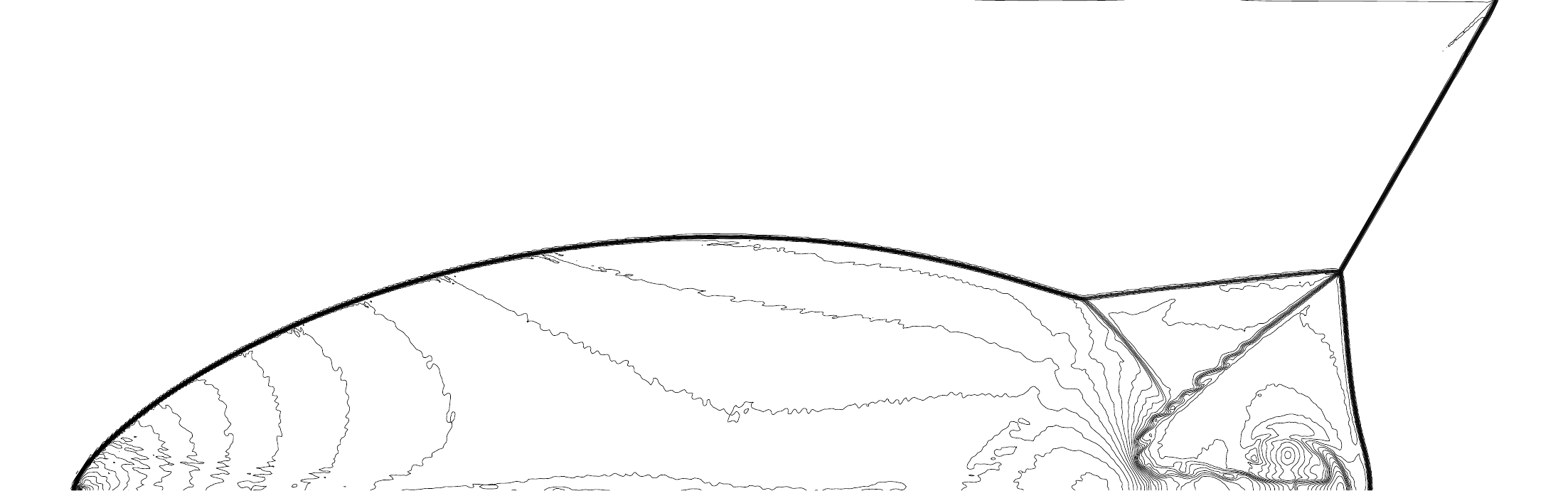}
		\caption{Present}	
	\end{subfigure}
	\caption{Comparison of density contours for the double Mach reflection problem at $T=0.2$ on a triangular  mesh with grid size $h=1/240$, obtained using the low-storage VFV schemes with the WBAP limiter and troubled-cell detector.}	
	\label{fig:DM_tri}	
\end{figure}

\begin{figure}
	\centering
	\begin{subfigure}{0.45\textwidth}
		\centering
		\includegraphics[width=0.8\linewidth]{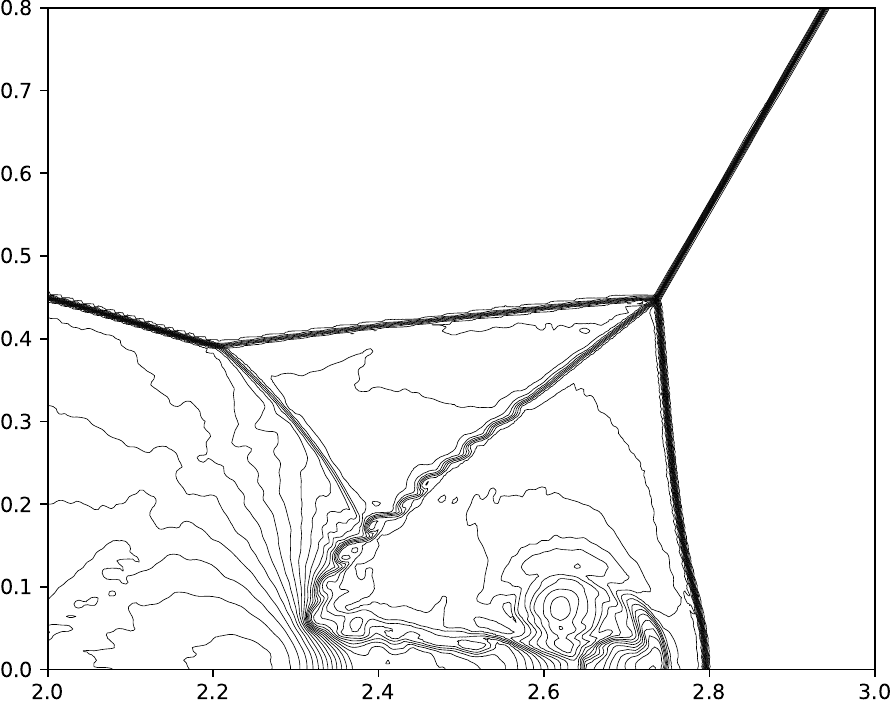}
		\caption{Reference}	
	\end{subfigure}
	\hfill
	\begin{subfigure}{0.45\textwidth}
		\centering
		\includegraphics[width=0.8\linewidth]{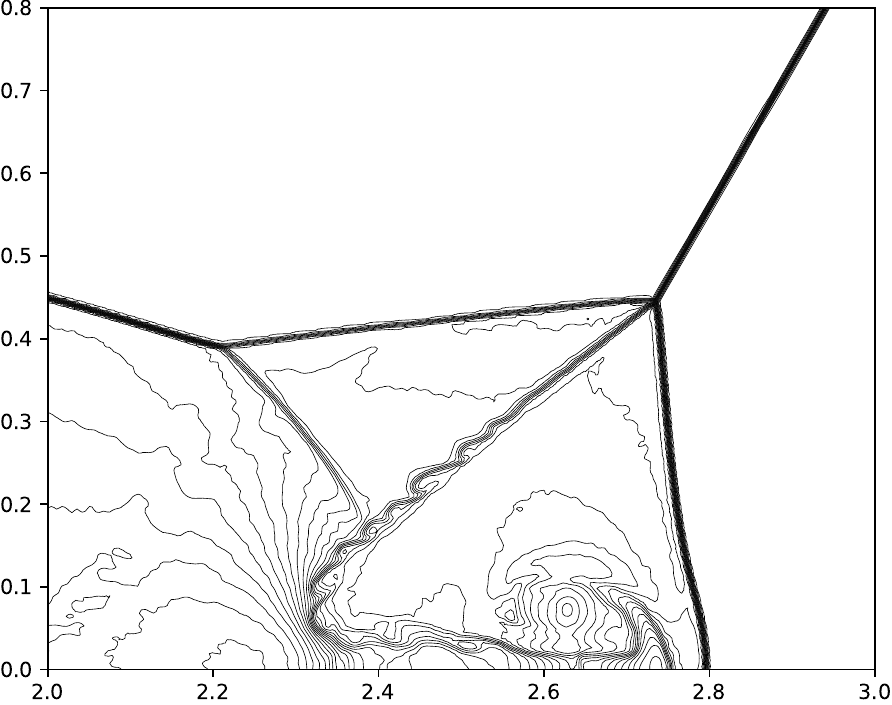}
		\caption{Present}		
	\end{subfigure}
	\caption{Close-up view around the double Mach stem of Figure \ref{fig:DM_tri}. }
	\label{fig:DM_tri_big}		
\end{figure}

Figures \ref{fig:DM_tri}	 and \ref{fig:DM_tri_big} show density contour plots generated by the low-storage VFV schemes on the triangular mesh.  The two schemes yield very similar numerical results, with both accurately capturing the main shock structures and shear-layer patterns. While the optimized scheme shows a slightly more coherent near-wall vortex structure, the overall improvement over the reference scheme is modest. 

Table\ref{tab:cpu_time_DM}  compares the computational cost, in terms of CPU time, of the low-storage VFV schemes constructed using the reference and optimized weights for the double-Mach reflection problem. Compared with the reference scheme, the optimized schemes reduce the CPU time by 30.3\% and 15.7\% on the quadrilateral and triangular meshes, respectively. Therefore, while maintaining comparable or improved resolution, the optimized schemes require lower computational cost, demonstrating a more favorable trade-off between accuracy and efficiency than the reference schemes.
\begin{table}[width=.65\linewidth,cols=3]
	\caption{CPU time comparison for the double Mach reflection problem.}
	\label{tab:cpu_time_DM}
	\begin{tabular*}{\tblwidth}{@{} C|CC|CC@{}}
		\hline
		& \multicolumn{2}{c|}{Quadrilateral }
		& \multicolumn{2}{c}{Triangular} \\
		\hline
		Scheme & Reference & Present & Reference & Present \\
		\hline
		CPU time (s)
		& 62\,025.2 & 43\,245.2
		& 37\,615.8 & 31\,725.1 \\
		CPU time reduction
		& -- & 30.3\%
		& -- & 15.7\%  \\
		\hline
	\end{tabular*}
\end{table}

\subsection{Three-dimensional test cases}
\subsubsection{Isentropic vortex}\label{3d-isentropic}
We use the three-dimensional isentropic vortex transport problem~\cite{williams2013nodal} to assess the accuracy and computational efficiency of the proposed low-storage schemes. We also quantify their memory savings relative to the conventional VFV scheme and compare their computational costs with those of the corresponding full-matrix implementations.
The exact solution can be expressed as
\begin{equation}
\begin{aligned}
	\rho &= \rho_0 \left( 1-\frac{\gamma-1}{2}\Pi^2 \right)^{1/(\gamma-1)},\\
	\rho u &= \rho\left(u_0+r_xc_0\Pi\right),\\
	\rho v &= \rho\left(v_0+r_yc_0\Pi\right),\\
	\rho w &= \rho\left(w_0+r_zc_0\Pi\right),\\
	\rho E &= \frac{p_0}{\gamma-1} \left( 1-\frac{\gamma-1}{2}\Pi^2 \right)^{\gamma/(\gamma-1)}
	+\frac{1}{2}\rho\left(u^2+v^2+w^2\right),
\end{aligned}
\end{equation}
where
$
c_0=\sqrt{\frac{\gamma p_0}{\rho_0}}
$
denotes the reference speed of sound. The vortex strength is described by
\begin{equation*}
	\Pi = \Pi_{\max} \exp\left[ \frac{1-(|\boldsymbol r|/r_0)^2}{2} \right],
\end{equation*}
where $r_0$ is the vortex radius. The vector $\boldsymbol r=(r_x,r_y,r_z)$ specifies the position relative to the vortex axis and is defined by
\begin{equation*}
	\boldsymbol r = \widetilde{\boldsymbol r} \times
	\left( \boldsymbol x-\boldsymbol x_0-\boldsymbol u_0t \right),
\end{equation*}
where $\boldsymbol{x}=(x,y,z)$ denotes the spatial coordinates, $\boldsymbol{x}_0$ is the initial location of the vortex center, $\boldsymbol{u}_0=(u_0,v_0,w_0)$ is the uniform convection velocity, and $\widetilde{\boldsymbol r}$ specifies the orientation of the vortex axis.
In the present computation, the parameters are chosen as
\begin{equation*}
\rho_0=1,\qquad
\gamma=1.4,\qquad
p_0=\gamma^{-1},\qquad
\Pi_{\max}=0.4,
\end{equation*}
\begin{equation*}
\boldsymbol u_0=(1,1,1),\qquad
r_0=1,\qquad
\boldsymbol x_0=(0,0,0),\qquad
\widetilde{\boldsymbol r}=(0,0,1).
\end{equation*}
The computational domain is $\Omega=[-5,5]\times[-5,5]\times[-5,5]$, and periodic boundary conditions are prescribed on all boundaries.
Simulations are carried out up to $T=4.0$, with the fourth-order SDIRK method \cite{ferracina2008strong} employed for time integration. Two sets of successively refined meshes with different mesh qualities are considered. For the hexahedral, prismatic, and tetrahedral meshes, the grid size $h$ is successively refined from $1/2$ to $1/16$, while the corresponding physical time step $\Delta t$ is reduced from $1/10$ to $1/80$.

For all computations in this test case, a CFL number of 40 is used to determine the local pseudo-time step, and the relaxation factor in the block SOR method is fixed at \(\omega_{\mathrm{SOR}}=1\).
The inner iteration is terminated when the density residual is reduced by 8 orders of magnitude for both the higher- and lower-quality hexahedral meshes and by 9 orders of magnitude for the prismatic meshes. For the tetrahedral meshes, reductions of 9 and 8 orders of magnitude are prescribed for the higher- and lower-quality meshes, respectively.

\begin{figure}
	\centering
	\begin{subfigure}{0.49\textwidth}
		\centering
		\includegraphics[width=0.7\linewidth]{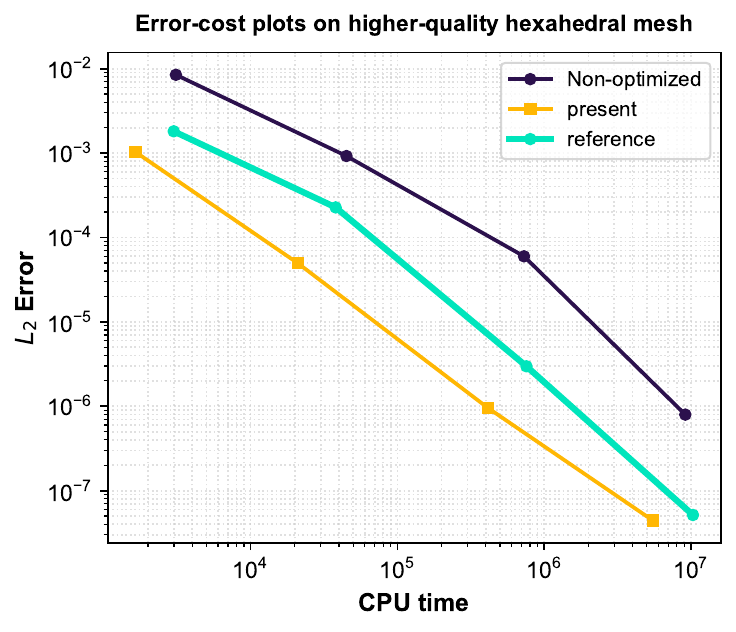}
		\caption{high-quality}
	\end{subfigure}
	\begin{subfigure}{0.49\textwidth}
		\centering
		\includegraphics[width=0.7\linewidth]{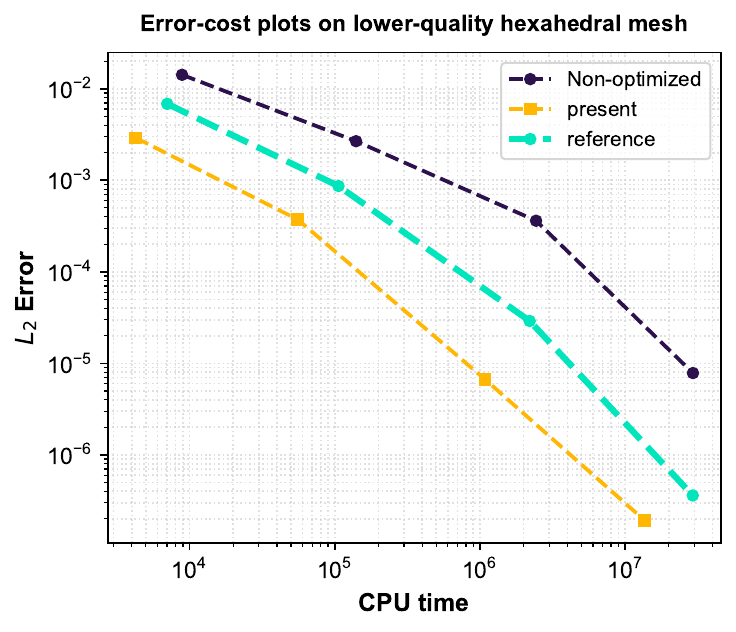}
		\caption{low-quality}
	\end{subfigure}
	\caption{Error-cost plots for the isentropic vortex problem on hexahedral meshes.}
	\label{fig:iso_hex_cost}
\end{figure}

The $L_1$, $L_2$, and $L_{\infty}$ errors in density and the corresponding convergence rates are evaluated on hexahedral, prismatic, and tetrahedral meshes with different mesh qualities. 
For the hexahedral element type, both regular and perturbed meshes are considered, representing higher- and lower-quality meshes, respectively. The corresponding coarse meshes have average mesh-quality values of $1$ and $0.7421$.  The results reported in Tables~\ref{tal:iso_prim_high} and~\ref{tal:iso_prim_low} show that all three low-storage VFV schemes achieve the expected fourth-order convergence rate. The corresponding error-cost curves are presented in Figure \ref{fig:iso_hex_cost}, from which the optimized low-storage VFV scheme is seen to provide higher computational efficiency than the reference and non-optimized schemes.
\begin{table}
	\centering
	\caption{Accuracy test results for the isentropic vortex problem on higher-quality hexahedral  meshes.}
	\begin{tabular}{c c c c c c c c}
		\hline
		Schemes & Grid size & $L_1$ error & Order & $L_2$ error & Order & $L_\infty$ error & Order \\
		\hline
		\multirow{4}{*}{Present}
		& $1/2$   & $4.847\mathrm{E}{-4}$ & --   & $1.027\mathrm{E}{-3}$ & --   & $7.287\mathrm{E}{-3}$ & --   \\
& $1/4$ & $2.072\mathrm{E}{-5}$ & 4.55 & $4.962\mathrm{E}{-5}$ & 4.37 & $4.800\mathrm{E}{-4}$ & 3.92 \\
& $1/8$ & $4.378\mathrm{E}{-7}$ & 5.56 & $9.562\mathrm{E}{-7}$ & 5.70 & $7.335\mathrm{E}{-6}$ & 6.03 \\
& $1/16$ & $2.234\mathrm{E}{-8}$ & 4.29 & $4.431\mathrm{E}{-8}$ & 4.43 & $3.039\mathrm{E}{-7}$ & 4.59 \\
		\hline
		\multirow{4}{*}{Referecne}
		& $1/2$   & $8.741\mathrm{E}{-4}$ & --   & $1.812\mathrm{E}{-3}$ & --   & $1.490\mathrm{E}{-2}$ & --   \\
& $1/4$   & $9.120\mathrm{E}{-5}$ & 3.26 & $2.271\mathrm{E}{-4}$ & 3.00 & $2.674\mathrm{E}{-3}$ & 2.48 \\
& $1/8$   & $1.158\mathrm{E}{-6}$ & 6.30 & $2.976\mathrm{E}{-6}$ & 6.25 & $2.063\mathrm{E}{-5}$ & 7.02 \\
& $1/16$  & $2.458\mathrm{E}{-8}$ & 5.56 & $5.152\mathrm{E}{-8}$ & 5.85 & $3.726\mathrm{E}{-7}$ & 5.79 \\
		\hline
		\multirow{4}{*}{Non-optimized}
		& $1/2$   & $3.198\mathrm{E}{-3}$ & --   & $8.462\mathrm{E}{-3}$ & --   & $7.091\mathrm{E}{-2}$ & --   \\
& $1/4$   & $4.171\mathrm{E}{-4}$ & 2.94 & $9.224\mathrm{E}{-4}$ & 3.20 & $6.972\mathrm{E}{-3}$ & 3.35 \\
& $1/8$   & $2.418\mathrm{E}{-5}$ & 4.11 & $5.982\mathrm{E}{-5}$ & 3.95 & $6.445\mathrm{E}{-4}$ & 3.44 \\
& $1/16$  & $3.051\mathrm{E}{-7}$ & 6.31 & $7.964\mathrm{E}{-7}$ & 6.23 & $5.867\mathrm{E}{-6}$ & 6.78 \\
		\hline
	\end{tabular}
	\label{tal:iso_prim_high}
\end{table}
\begin{table}
	\centering
	\caption{Accuracy test results for the isentropic vortex problem on lower-quality hexahedral meshes.}
	\begin{tabular}{c c c c c c c c}
		\hline
		Schemes & Grid size & $L_1$ error & Order & $L_2$ error & Order & $L_\infty$ error & Order \\
		\hline
		\multirow{4}{*}{Present}
		& $1/2$   & $1.257\mathrm{E}{-3}$ & --   & $2.917\mathrm{E}{-3}$ & --   & $2.211\mathrm{E}{-2}$ & --   \\
& $1/4$ & $1.582\mathrm{E}{-4}$ & 3.05 & $3.730\mathrm{E}{-4}$ & 3.02 & $3.675\mathrm{E}{-3}$ & 2.64 \\
& $1/8$ & $3.132\mathrm{E}{-6}$ & 5.71 & $6.702\mathrm{E}{-6}$ & 5.85 & $5.508\mathrm{E}{-5}$ & 6.12 \\
& $1/16$ & $1.079\mathrm{E}{-7}$ & 4.88 & $1.917\mathrm{E}{-7}$ & 5.15 & $1.459\mathrm{E}{-6}$ & 5.26 \\
		\hline
		\multirow{4}{*}{Referecne}
		& $1/2$   & $2.659\mathrm{E}{-3}$ & --   & $6.846\mathrm{E}{-3}$ & --   & $6.053\mathrm{E}{-2}$ & --   \\
& $1/4$   & $3.845\mathrm{E}{-4}$ & 2.84 & $8.662\mathrm{E}{-4}$ & 3.04 & $7.882\mathrm{E}{-3}$ & 3.00 \\
& $1/8$   & $1.275\mathrm{E}{-5}$ & 4.96 & $2.902\mathrm{E}{-5}$ & 4.95 & $2.379\mathrm{E}{-4}$ & 5.10 \\
& $1/16$  & $1.732\mathrm{E}{-7}$ & 6.23 & $3.602\mathrm{E}{-7}$ & 6.36 & $3.138\mathrm{E}{-6}$ & 6.27 \\
		\hline
		\multirow{4}{*}{Non-optimized}
		& $1/2$   & $5.847\mathrm{E}{-3}$ & --   & $1.422\mathrm{E}{-2}$ & --   & $1.183\mathrm{E}{-1}$ & --   \\
& $1/4$   & $1.190\mathrm{E}{-3}$ & 2.34 & $2.676\mathrm{E}{-3}$ & 2.46 & $2.254\mathrm{E}{-2}$ & 2.44 \\
& $1/8$   & $1.535\mathrm{E}{-4}$ & 2.98 & $3.616\mathrm{E}{-4}$ & 2.91 & $4.220\mathrm{E}{-3}$ & 2.44 \\
& $1/16$  & $3.388\mathrm{E}{-6}$ & 5.53 & $7.831\mathrm{E}{-6}$ & 5.55 & $5.465\mathrm{E}{-5}$ & 6.30 \\
		\hline
	\end{tabular}
	\label{tal:iso_prim_low}
\end{table}

\begin{figure}
	\centering
	\begin{subfigure}{0.49\textwidth}
		\centering
		\includegraphics[width=0.7\linewidth]{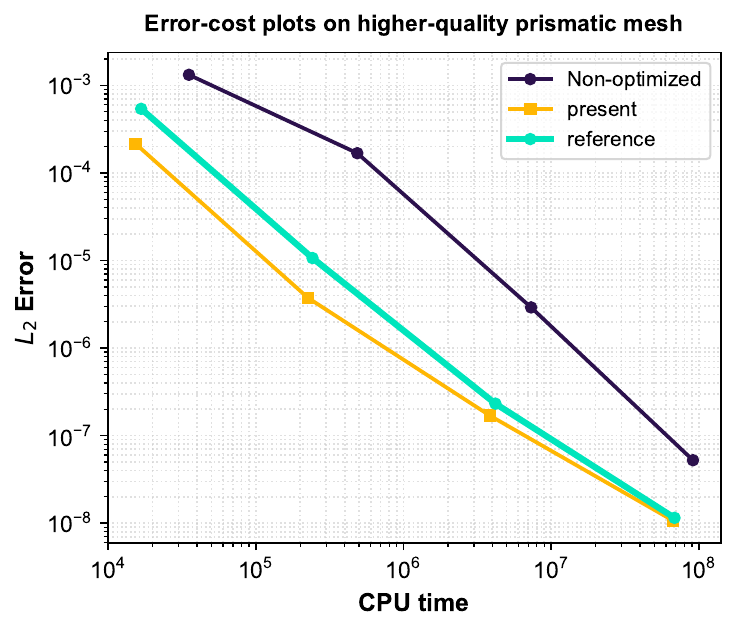}
		\caption{high-quality}
	\end{subfigure}
	\begin{subfigure}{0.49\textwidth}
		\centering
		\includegraphics[width=0.7\linewidth]{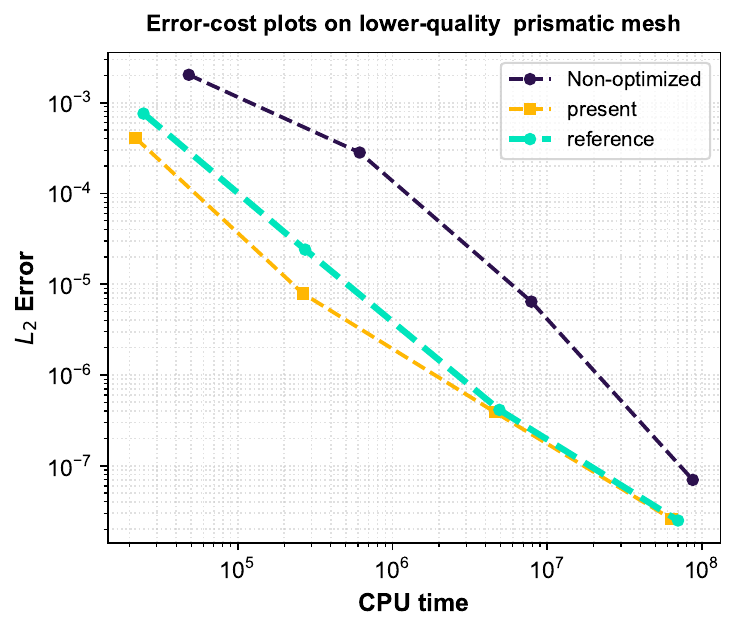}
		\caption{low-quality}
	\end{subfigure}
	\caption{Error-cost plots for the isentropic vortex problem on prismatic  meshes.}
	\label{fig:iso_prim_cost}
\end{figure}

For the prismatic element type, two mesh configurations are considered. The higher-quality configuration consists of nearly regular prismatic meshes, whereas the lower-quality configuration is obtained by subdividing each hexahedral cell into two triangular prisms with right-triangular bases. The corresponding coarse meshes have average mesh-quality values of $0.9891$ and $0.9045$, respectively. As shown in Tables \ref{tal:iso_hex_high} and~\ref{tal:iso_hex_low}, the optimized, reference, and non-optimized low-storage VFV schemes all retain the expected fourth-order convergence rate. The error-cost results in Figure \ref{fig:iso_prim_cost} further demonstrate that the optimized low-storage VFV scheme achieve the highest computational efficiency.
\begin{table}
	\centering
	\caption{Accuracy test results for the isentropic vortex problem on higher-quality  prismatic  meshes.}
	\begin{tabular}{c c c c c c c c}
		\hline
		Schemes & Grid size & $L_1$ error & Order & $L_2$ error & Order & $L_\infty$ error & Order \\
		\hline
		\multirow{4}{*}{Present}
		& $1/2$   & $8.496\mathrm{E}{-5}$ & --   & $2.151\mathrm{E}{-4}$ & --   & $2.828\mathrm{E}{-3}$ & --   \\
& $1/4$   & $1.755\mathrm{E}{-6}$ & 5.60 & $3.747\mathrm{E}{-6}$ & 5.84 & $3.713\mathrm{E}{-5}$ & 6.25 \\
& $1/8$   & $8.973\mathrm{E}{-8}$ & 4.29 & $1.689\mathrm{E}{-7}$ & 4.47 & $1.484\mathrm{E}{-6}$ & 4.65 \\
& $1/16$  & $5.788\mathrm{E}{-9}$ & 3.95 & $1.073\mathrm{E}{-8}$ & 3.98 & $1.133\mathrm{E}{-7}$ & 3.71 \\
		\hline
		\multirow{4}{*}{Referecne}
		& $1/2$   & $2.136\mathrm{E}{-4}$ & --   & $5.402\mathrm{E}{-4}$ & --   & $6.736\mathrm{E}{-3}$ & --   \\
& $1/4$   & $4.272\mathrm{E}{-6}$ & 5.64 & $1.067\mathrm{E}{-5}$ & 5.66 & $8.451\mathrm{E}{-5}$ & 6.32 \\
& $1/8$   & $1.067\mathrm{E}{-7}$ & 5.32 & $2.320\mathrm{E}{-7}$ & 5.52 & $2.910\mathrm{E}{-6}$ & 4.86 \\
& $1/16$  & $5.962\mathrm{E}{-9}$ & 4.16 & $1.150\mathrm{E}{-8}$ & 4.33 & $1.329\mathrm{E}{-7}$ & 4.45 \\
		\hline		
		\multirow{4}{*}{Non-optimized}
		& $1/2$   & $6.629\mathrm{E}{-4}$ & --   & $1.322\mathrm{E}{-3}$ & --   & $8.962\mathrm{E}{-3}$ & --   \\
& $1/4$   & $6.603\mathrm{E}{-5}$ & 3.33 & $1.682\mathrm{E}{-4}$ & 2.97 & $2.119\mathrm{E}{-3}$ & 2.08 \\
& $1/8$   & $1.102\mathrm{E}{-6}$ & 5.90 & $2.915\mathrm{E}{-6}$ & 5.85 & $3.292\mathrm{E}{-5}$ & 6.01 \\
& $1/16$  & $1.833\mathrm{E}{-8}$ & 5.91 & $5.239\mathrm{E}{-8}$ & 5.80 & $8.613\mathrm{E}{-7}$ & 5.26 \\
		\hline
	\end{tabular}
	\label{tal:iso_hex_high}
\end{table}
\begin{table}
	\centering
	\caption{Accuracy test results for the isentropic vortex problem on lower-quality  prismatic  meshes.}
	\begin{tabular}{c c c c c c c c}
		\hline
		Schemes & Grid size & $L_1$ error & Order & $L_2$ error & Order & $L_\infty$ error & Order \\
		\hline
		\multirow{4}{*}{Present}
		& $1/2$   & $1.528\mathrm{E}{-4}$ & --   & $4.075\mathrm{E}{-4}$ & --   & $3.453\mathrm{E}{-3}$ & --   \\
& $1/4$   & $3.098\mathrm{E}{-6}$ & 5.62 & $7.901\mathrm{E}{-6}$ & 5.69 & $6.548\mathrm{E}{-5}$ & 5.72 \\
& $1/8$   & $1.717\mathrm{E}{-7}$ & 4.17 & $3.886\mathrm{E}{-7}$ & 4.35 & $3.516\mathrm{E}{-6}$ & 4.22 \\
& $1/16$  & $1.131\mathrm{E}{-8}$ & 3.93 & $2.584\mathrm{E}{-8}$ & 3.91 & $2.187\mathrm{E}{-7}$ & 4.01 \\
		\hline
		\multirow{4}{*}{Referecne}
		& $1/2$   & $3.110\mathrm{E}{-4}$ & --   & $7.583\mathrm{E}{-4}$ & --   & $6.031\mathrm{E}{-3}$ & --   \\
& $1/4$   & $9.150\mathrm{E}{-6}$ & 5.09 & $2.405\mathrm{E}{-5}$ & 4.98 & $1.803\mathrm{E}{-4}$ & 5.06 \\
& $1/8$   & $1.698\mathrm{E}{-7}$ & 5.75 & $4.126\mathrm{E}{-7}$ & 5.87 & $3.897\mathrm{E}{-6}$ & 5.53 \\
& $1/16$  & $1.101\mathrm{E}{-8}$ & 3.95 & $2.492\mathrm{E}{-8}$ & 4.05 & $2.142\mathrm{E}{-7}$ & 4.19 \\
		\hline
		\multirow{4}{*}{Non-optimized}
		& $1/2$   & $9.886\mathrm{E}{-4}$ & --   & $2.028\mathrm{E}{-3}$ & --   & $1.378\mathrm{E}{-2}$ & --   \\
& $1/4$   & $1.071\mathrm{E}{-4}$ & 3.21 & $2.823\mathrm{E}{-4}$ & 2.85 & $2.968\mathrm{E}{-3}$ & 2.22 \\
& $1/8$   & $2.359\mathrm{E}{-6}$ & 5.50 & $6.427\mathrm{E}{-6}$ & 5.46 & $5.315\mathrm{E}{-5}$ & 5.80 \\
& $1/16$  & $2.474\mathrm{E}{-8}$ & 6.58 & $6.987\mathrm{E}{-8}$ & 6.52 & $6.266\mathrm{E}{-7}$ & 6.41 \\
		\hline
	\end{tabular}
	\label{tal:iso_hex_low}
\end{table}

\begin{figure}
	\centering
	\begin{subfigure}{0.49\textwidth}
		\centering
		\includegraphics[width=0.7\linewidth]{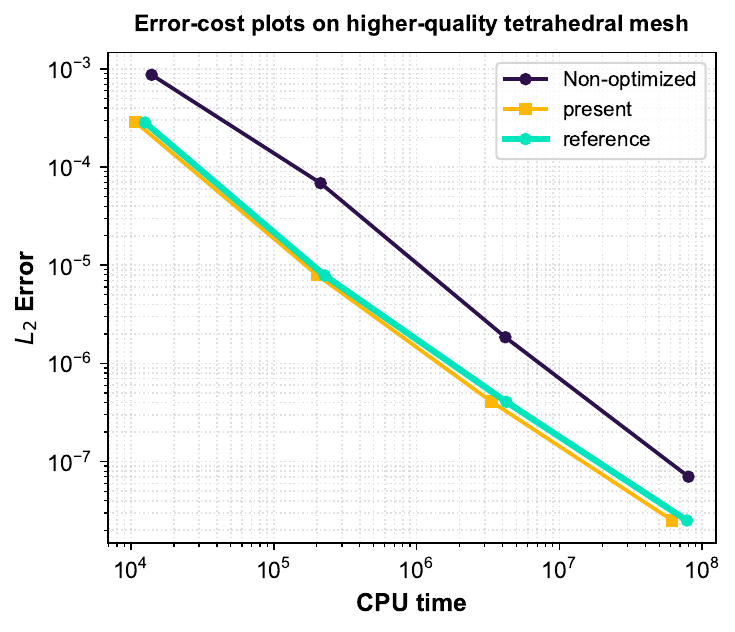}
		\caption{high-quality}
	\end{subfigure}
	\begin{subfigure}{0.49\textwidth}
		\centering
		\includegraphics[width=0.7\linewidth]{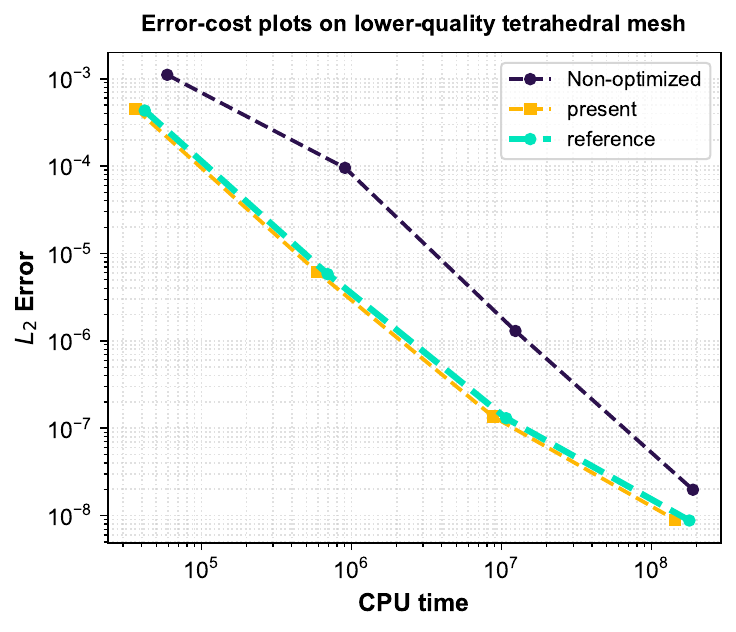}
		\caption{low-quality}
	\end{subfigure}
	\caption{Error-cost plots for the isentropic vortex problem on  tetrahedral meshes.}
	\label{fig:iso_tet_cost}
\end{figure}

For the tetrahedral element type, two mesh configurations are considered. The higher-quality configuration consists of near-regular tetrahedral meshes, whereas the lower-quality configuration is generated by subdividing each hexahedral cell into six tetrahedra. The corresponding coarse meshes have average mesh-quality values of $0.839$ and $0.7436$, respectively.
The results in Tables~\ref{tal:iso_tet_high} and~\ref{tal:iso_tet_low} again confirm the expected fourth-order convergence behavior of all three low-storage VFV schemes. The corresponding error–cost curves in Figure \ref{fig:iso_tet_cost} show that the optimized scheme is clearly more efficient than the non-optimized one and performs comparably to the reference scheme.
\begin{table}
	\centering
	\caption{Accuracy test results for the isentropic vortex problem on higher-quality  tetrahedral  meshes.}
	\begin{tabular}{c c c c c c c c}
		\hline
		Schemes & Grid size & $L_1$ error & Order & $L_2$ error & Order & $L_\infty$ error & Order \\
		\hline
		\multirow{4}{*}{Present}
		& $1/2$   & $1.164\mathrm{E}{-4}$ & --   & $2.879\mathrm{E}{-4}$ & --   & $3.865\mathrm{E}{-3}$ & --   \\
& $1/4$   & $3.770\mathrm{E}{-6}$ & 4.95 & $7.934\mathrm{E}{-6}$ & 5.18 & $1.083\mathrm{E}{-4}$ & 5.16 \\
& $1/8$   & $2.175\mathrm{E}{-7}$ & 4.12 & $4.072\mathrm{E}{-7}$ & 4.28 & $8.352\mathrm{E}{-6}$ & 3.70 \\
& $1/16$  & $1.428\mathrm{E}{-8}$ & 3.93 & $2.519\mathrm{E}{-8}$ & 4.01 & $4.859\mathrm{E}{-7}$ & 4.10 \\
		\hline
		\multirow{4}{*}{Reference}
		& $1/2$   & $1.147\mathrm{E}{-4}$ & --   & $2.844\mathrm{E}{-4}$ & --   & $3.777\mathrm{E}{-3}$ & --   \\
& $1/4$   & $3.757\mathrm{E}{-6}$ & 4.93 & $7.878\mathrm{E}{-6}$ & 5.17 & $1.067\mathrm{E}{-4}$ & 5.15 \\
& $1/8$   & $2.170\mathrm{E}{-7}$ & 4.11 & $4.057\mathrm{E}{-7}$ & 4.28 & $8.161\mathrm{E}{-6}$ & 3.71 \\
& $1/16$  & $1.425\mathrm{E}{-8}$ & 3.93 & $2.512\mathrm{E}{-8}$ & 4.01 & $4.775\mathrm{E}{-7}$ & 4.10 \\
		\hline		
		\multirow{4}{*}{Non-optimized}
		& $1/2$   & $3.907\mathrm{E}{-4}$ & --   & $8.712\mathrm{E}{-4}$ & --   & $6.358\mathrm{E}{-3}$ & --   \\
& $1/4$   & $2.791\mathrm{E}{-5}$ & 3.81 & $6.863\mathrm{E}{-5}$ & 3.67 & $8.962\mathrm{E}{-4}$ & 2.83 \\
& $1/8$   & $8.687\mathrm{E}{-7}$ & 5.01 & $1.849\mathrm{E}{-6}$ & 5.21 & $3.485\mathrm{E}{-5}$ & 4.68 \\
& $1/16$  & $3.561\mathrm{E}{-8}$ & 4.61 & $7.023\mathrm{E}{-8}$ & 4.72 & $1.668\mathrm{E}{-6}$ & 4.39 \\
		\hline
	\end{tabular}
	\label{tal:iso_tet_high}
\end{table}
\begin{table}
	\centering
	\caption{Accuracy test results for the isentropic vortex problem on lower-quality  tetrahedral  meshes.}
	\begin{tabular}{c c c c c c c c}
		\hline
		Schemes & Grid size & $L_1$ error & Order & $L_2$ error & Order & $L_\infty$ error & Order \\
		\hline
		\multirow{4}{*}{Present}
		& $1/2$   & $1.733\mathrm{E}{-4}$ & --   & $4.519\mathrm{E}{-4}$ & --   & $4.988\mathrm{E}{-3}$ & --   \\
& $1/4$   & $2.515\mathrm{E}{-6}$ & 6.11 & $6.152\mathrm{E}{-6}$ & 6.20 & $4.987\mathrm{E}{-5}$ & 6.64 \\
& $1/8$   & $7.082\mathrm{E}{-8}$ & 5.15 & $1.357\mathrm{E}{-7}$ & 5.50 & $1.426\mathrm{E}{-6}$ & 5.13 \\
& $1/16$  & $4.599\mathrm{E}{-9}$ & 3.94 & $8.957\mathrm{E}{-9}$ & 3.92 & $1.088\mathrm{E}{-7}$ & 3.71 \\
		\hline
		\multirow{4}{*}{Referecne}
		& $1/2$   & $1.651\mathrm{E}{-4}$ & --   & $4.316\mathrm{E}{-4}$ & --   & $4.805\mathrm{E}{-3}$ & --   \\
& $1/4$   & $2.364\mathrm{E}{-6}$ & 6.13 & $5.798\mathrm{E}{-6}$ & 6.22 & $4.634\mathrm{E}{-5}$ & 6.70 \\
& $1/8$   & $6.858\mathrm{E}{-8}$ & 5.11 & $1.301\mathrm{E}{-7}$ & 5.48 & $1.404\mathrm{E}{-6}$ & 5.04 \\
& $1/16$  & $4.501\mathrm{E}{-9}$ & 3.93 & $8.784\mathrm{E}{-9}$ & 3.89 & $1.102\mathrm{E}{-7}$ & 3.67 \\
		\hline
		\multirow{4}{*}{Non-optimized}
		& $1/2$   & $5.324\mathrm{E}{-4}$ & --   & $1.107\mathrm{E}{-3}$ & --   & $9.624\mathrm{E}{-3}$ & --   \\
& $1/4$   & $3.657\mathrm{E}{-5}$ & 3.86 & $9.533\mathrm{E}{-5}$ & 3.54 & $1.085\mathrm{E}{-3}$ & 3.15 \\
& $1/8$   & $4.791\mathrm{E}{-7}$ & 6.25 & $1.297\mathrm{E}{-6}$ & 6.20 & $1.184\mathrm{E}{-5}$ & 6.52 \\
& $1/16$  & $9.425\mathrm{E}{-9}$ & 5.67 & $1.977\mathrm{E}{-8}$ & 6.04 & $1.823\mathrm{E}{-7}$ & 6.02 \\
		\hline
	\end{tabular}
	\label{tal:iso_tet_low}
\end{table}

This isentropic vortex transport problem is also used to evaluate the reduction in storage requirements relative to the conventional VFV scheme with the reference weights. The comparison is performed on hexahedral, prismatic, and tetrahedral meshes with grid size $h=1/10$. The results are reported in Table~\ref{tal:storage3d}. It can be seen that the low-storage VFV  scheme significantly reduces the global memory requirement across different element types.
\begin{table}[width=.8\linewidth,cols=4]
	\caption{Memory reduction achieved by the low-storage variational finite volume scheme.}\label{tal:storage3d}
	\begin{tabular*}{\tblwidth}{@{}CCCC@{} }
		\hline
		Mesh  & Grid size&Reconstruction memory reduction & Global memory reduction   \\
		\hline
			Hexahedral& $1/10$ & 85.7\% & 62.9\% \\				
			Prismatic& $1/10$ & 83.3\% & 59.9\% \\				
			Tetrahedral & $1/10$ & 80\% & 57.1\% \\
		\hline   
	\end{tabular*}
\end{table}

We also used this problem to evaluate the computational cost of the variational reconstruction \eqref{interface function} proposed in this work. We compared our proposed low-storage method, which computes the right-hand side $\mathbf r_i$ on the fly, with the traditional method, which requires all the matrices to be stored in advance. The comparison was performed on hexahedral, prismatic, and tetrahedral meshes with grid size $h=1/10$.
Table \ref{tal:cost3d} reports the reduction in computational cost achieved by the low-storage implementation of variational reconstruction relative to the traditional full-matrix approach.
As shown in the table, the proposed low-storage method does not introduce additional computational cost. Instead, it slightly reduces the computational cost for all three types of meshes. This further demonstrates that the proposed method reduces memory requirements without incurring additional computational cost, thereby lowering the overall cost.

\begin{table}[width=.6\linewidth,cols=3]
	\caption{Computational cost reduction achieved by the proposed low-storage method.}\label{tal:cost3d}
	\begin{tabular*}{\tblwidth}{@{}CCC@{}}
		\hline
		Mesh & Grid size &  Computational cost reduction\\
		\hline
		Hexahedral & $1/10$ & 11.8\% \\
		Prismatic & $1/10$ & 4.0\% \\
		Tetrahedral & $1/10$ & 0.9\% \\
		\hline
	\end{tabular*}
\end{table}

\subsubsection{Spherical Riemann problem}

In this subsection, the robustness and resolution capability of the  low-storage VFV scheme for discontinuous flows are assessed using a three-dimensional spherical Riemann problem in a domain bounded by two parallel solid walls at $z=0$ and $z=1$ \cite{langseth2000wave,tu2007characteristic,du2018high}.
The initial discontinuity is defined by a sphere of radius $0.2$ centered at $(0,0,0.4)$. The fluid is initially at rest with a uniform density $\rho=1$, while the pressure is prescribed by
\begin{equation}
	p=\begin{cases}
		5, & r_s\le0.2,\\
		1, & r_s>0.2,
	\end{cases}
\end{equation}
where $r_s$ denotes the distance from the center of the initial sphere.

Since the flow remains axisymmetric about the $z$-axis, only the portion $(x,y,z)\in[0,1.5]\times[0,1.5]\times[0,1]$ is simulated. The domain is discretized by a uniform  hexahedral mesh consisting of $150\times150\times100$ cubic cells. Reflective conditions are applied at the two solid walls, $z=0$ and $z=1$, whereas symmetry conditions are imposed on the planes $x=0$ and $y=0$. Outflow conditions are used on all remaining boundaries. 
The simulation is advanced to $T=0.7$ using a physical time step of $\Delta t=5\times10^{-4}$, with the WBAP limiter and troubled-cell detector enabled.   
A CFL number of 2 is adopted, and the relaxation factor is set to \(\omega_{\mathrm{SOR}}=1\). The inner iterations are terminated once the density residual has decreased by 7 orders of magnitude.

\begin{figure}
	\centering
	\begin{subfigure}{0.49\textwidth}
		\centering
		\includegraphics[width=0.7\linewidth]{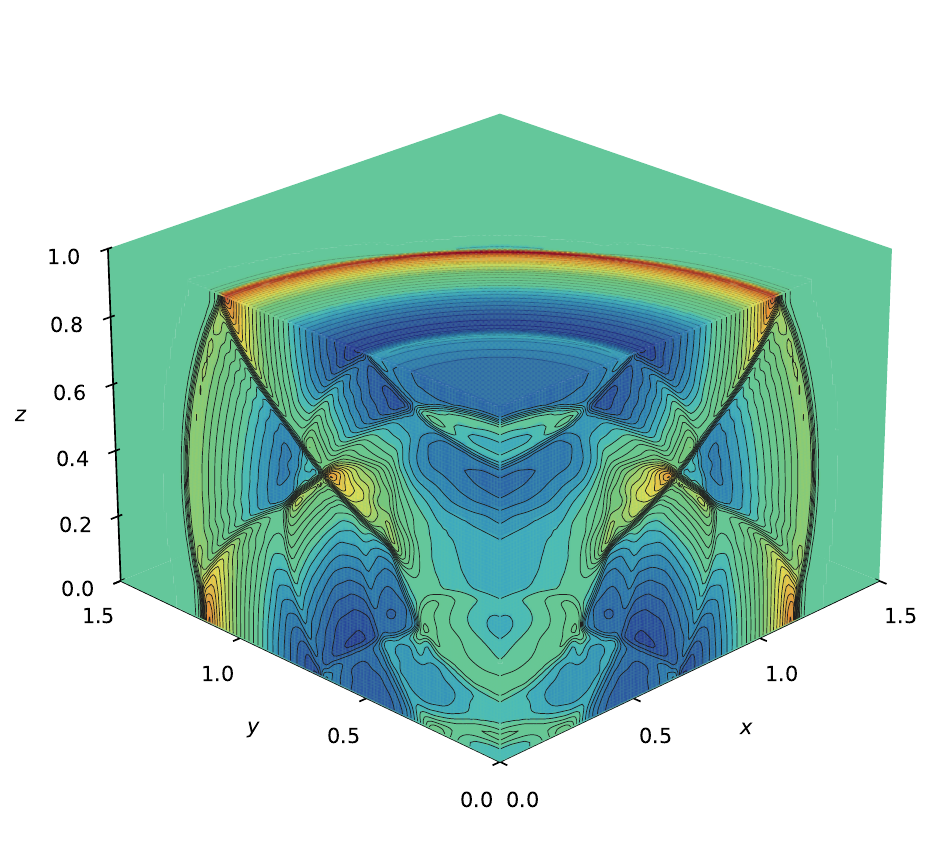}
		\caption{reference}
	\end{subfigure}
	\begin{subfigure}{0.49\textwidth}
		\centering
		\includegraphics[width=0.7\linewidth]{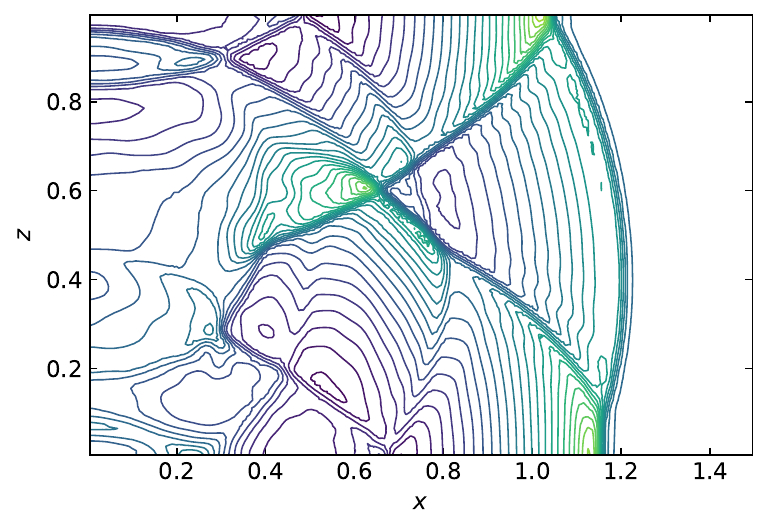}
		\caption{reference}
	\end{subfigure}
	\begin{subfigure}{0.49\textwidth}
	\centering
	\includegraphics[width=0.7\linewidth]{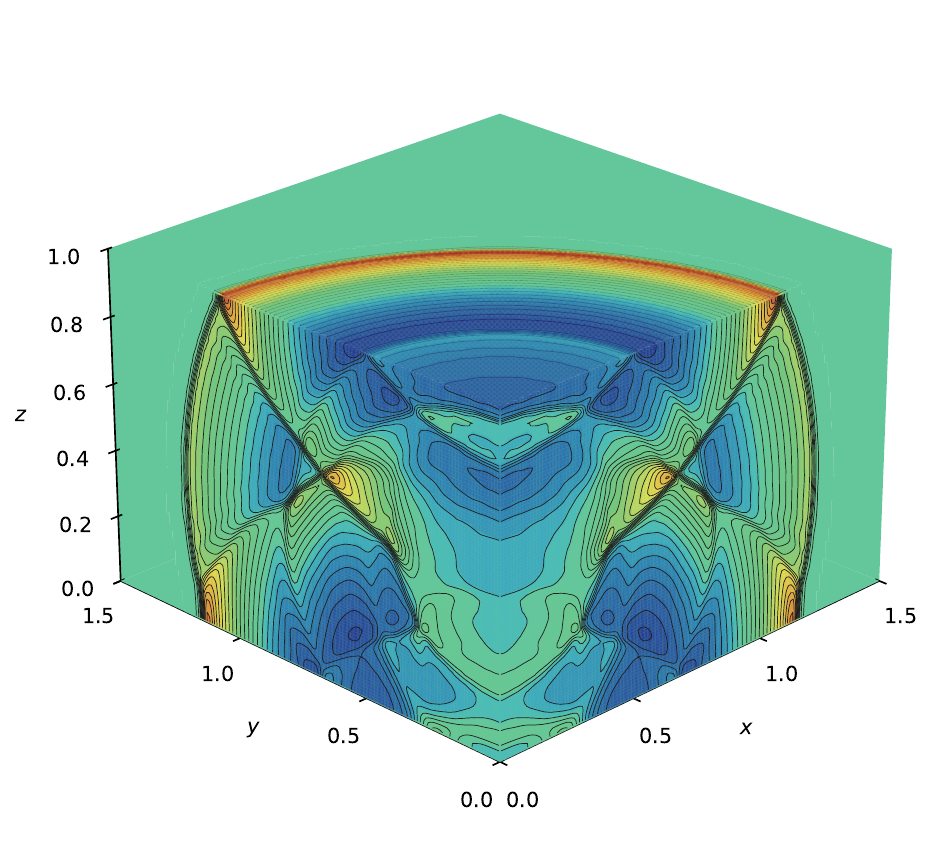}
	\caption{present}
\end{subfigure}
\begin{subfigure}{0.49\textwidth}
	\centering
	\includegraphics[width=0.7\linewidth]{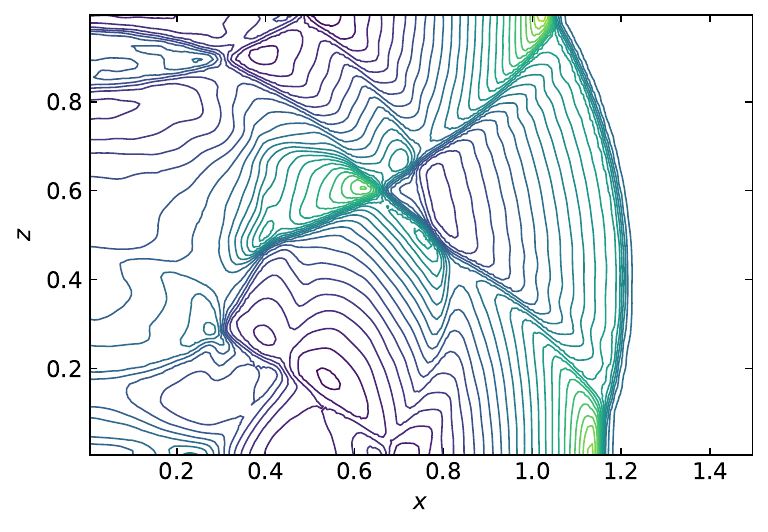}
	\caption{present}
\end{subfigure}	
	\caption{Comparison of pressure contours for the spherical Riemann problem at $T=0.7$ on a $150\times150\times100$ grid, obtained using the reference and optimized schemes. Left: 3D view; right: $x-z$ plane view. }
	\label{fig:sph}
\end{figure}

The pressure contours at  $T=0.7$ are shown in  Figure \ref{fig:sph}. 
As shown in the figure, the flow evolution is characterized by a strong outward-propagating spherical shock and its subsequent interactions with the two reflecting walls, giving rise to complex reflected and secondary wave structures. Both schemes capture the principal flow features reported in previous studies \cite{langseth2000wave,tu2007characteristic,du2018high}.

Finally, Table~\ref{SPH_time} compares the CPU times of the two schemes. The optimized low-storage VFV scheme requires less computational time than the reference scheme, demonstrating its improved computational efficiency.
\begin{table}[width=.5\linewidth,cols=3]
	\caption{CPU time comparison for the spherical Riemann problem.}\label{SPH_time}
	\begin{tabular*}{\tblwidth}{@{} CCC@{} }
		\hline
		Mesh       &  \multicolumn{2}{c}{$150\times150\times100$}  \\
		\hline
			Scheme  & Reference   &Present   \\ 
			\hline			
		   CPU time (s)  & 124\,555.3& 100\,993.8 \\ 
		   		CPU time reduction
		   & -- & 18.9\%  \\
		\hline   
	\end{tabular*}
\end{table}

\subsubsection{Inviscid Taylor Green vortex}
The inviscid Taylor–Green vortex (TGV) \cite{1984Small,2005Numerical,2017Targeted} is employed as a benchmark problem  for evaluating the numerical dissipation of the spatial discretization. 
The initial condition 
is specified by
\begin{equation}
	\begin{aligned}
		\rho &= 1,\\
		u &= \sin x \cos y \cos z,\\
		v &= -\cos x \sin y \cos z,\\
		w &= 0,\\
		p &= 100 + \frac{1}{16}
		\left[
		\left(\cos 2x + \cos 2y\right)
		\left(2+\cos 2z\right)-2
		\right].
	\end{aligned}
\end{equation}
The initial pressure is selected so that the maximum Mach number is below $0.1$. The computational domain is a periodic cube, $\Omega=[0,2\pi]^3$, and the simulation is advanced to a final time of $T=10$. 
Computations are performed on uniform meshes with \(64^3\) and \(128^3\) cells using time-step sizes of \(\Delta t=0.01\) and \(0.005\), respectively. A CFL number of 10 and a relaxation factor of \(\omega_{\mathrm{SOR}}=1\) are employed. For the two mesh resolutions, the inner iterations at each time step are terminated once the density residual has decreased by 6 and 7 orders of magnitude, respectively.

\begin{figure}
	\centering
	\begin{subfigure}{0.45\textwidth}
		\centering
		\includegraphics[width=0.7\linewidth]{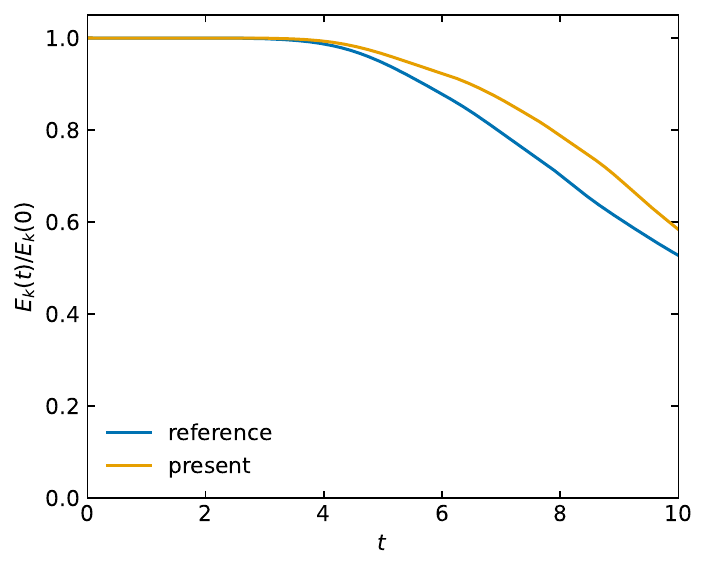}
		\caption{Normalized kinetic energy.}
	\end{subfigure}
	\begin{subfigure}{0.45\textwidth}
		\centering
		\includegraphics[width=0.7\linewidth]{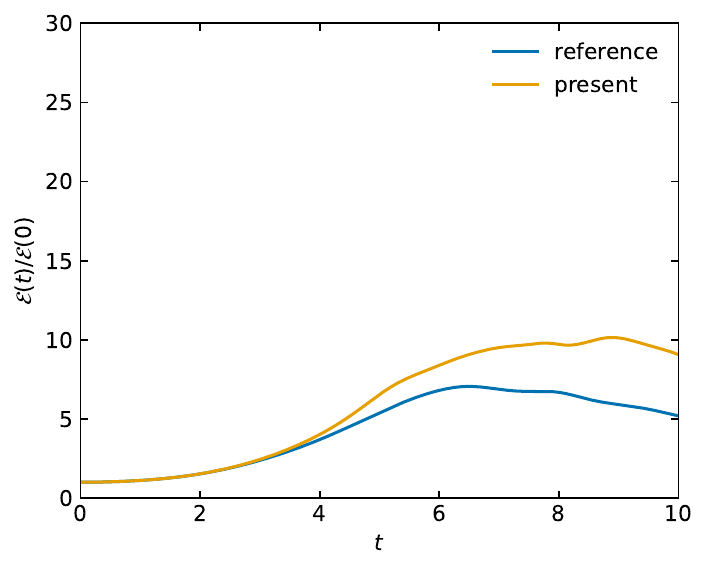}
		\caption{Normalized enstrophy.}
	\end{subfigure}
	\caption{Comparison of the time evolution of the normalized kinetic energy, $E_k(t)/E_k(0)$, and normalized enstrophy, $\mathcal{E}(t)/\mathcal{E}(0)$, obtained using the low-storage VFV schemes on a $64^3$ grid.}
	\label{fig:TGV_comparison_64}
\end{figure}

\begin{figure}
	\centering
	\begin{subfigure}{0.49\textwidth}
		\centering
		\includegraphics[width=0.7\linewidth]{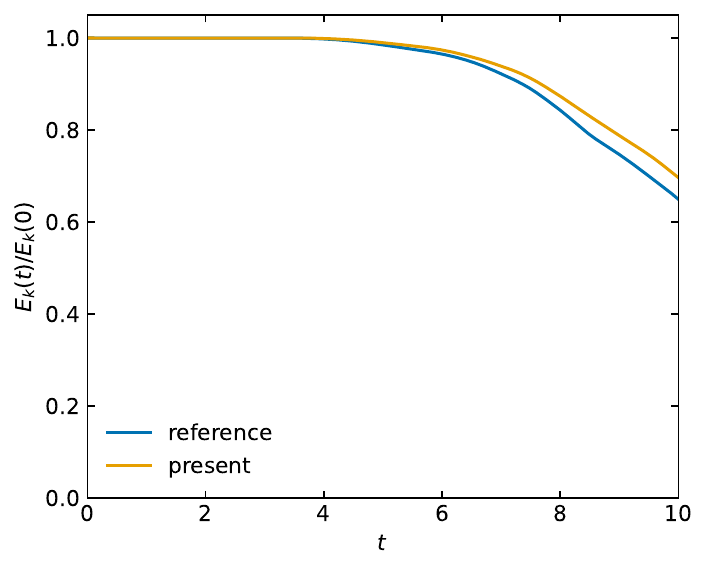}
		\caption{Normalized kinetic energy.}
	\end{subfigure}
	\begin{subfigure}{0.49\textwidth}
		\centering
		\includegraphics[width=0.7\linewidth]{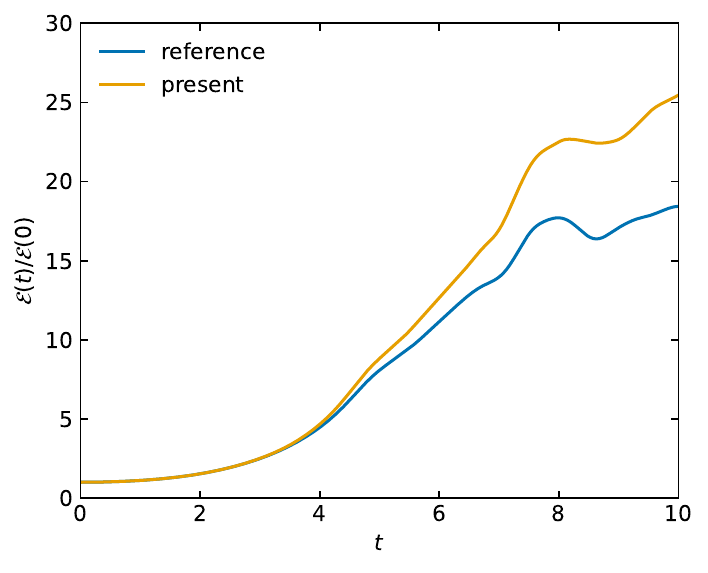}
		\caption{Normalized enstrophy.}
	\end{subfigure}
	\caption{ Comparison of the time evolution of the normalized kinetic energy, $E_k(t)/E_k(0)$, and normalized enstrophy, $\mathcal{E}(t)/\mathcal{E}(0)$, obtained using the low-storage VFV schemes on a $128^3$ grid.}
	\label{fig:TGV_comparison_128}
\end{figure}

\begin{figure}
	\centering
	\begin{subfigure}{0.3\textwidth}
		\centering
		\includegraphics[width=\linewidth]{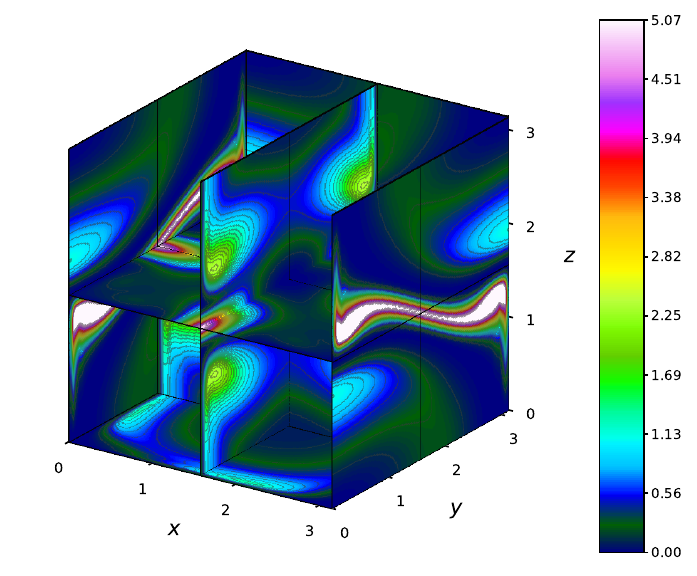}
		\caption{t=3}
	\end{subfigure}
	\begin{subfigure}{0.3\textwidth}
		\centering
		\includegraphics[width=\linewidth]{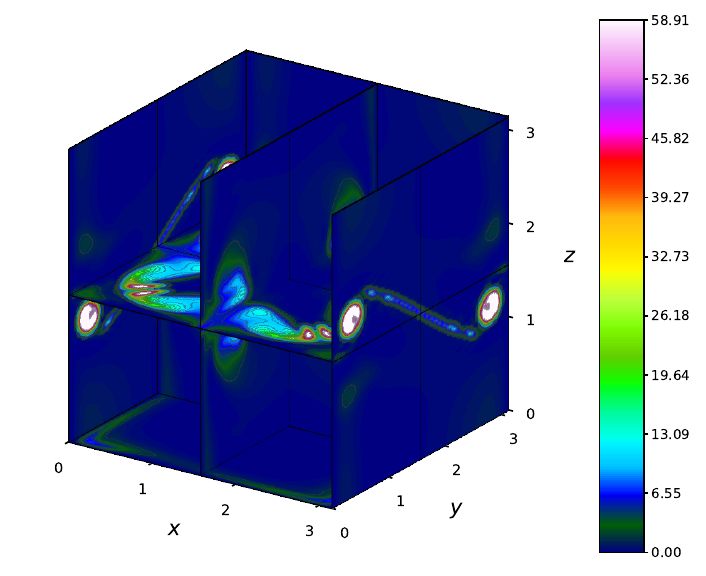}
		\caption{t=5}
	\end{subfigure}
	\begin{subfigure}{0.3\textwidth}
		\centering
		\includegraphics[width=\linewidth]{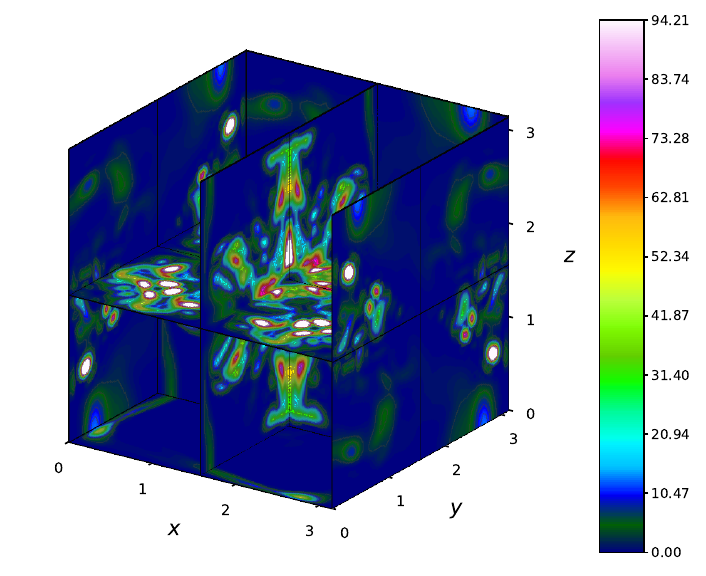}
		\caption{t=10}
	\end{subfigure}	
	\caption{ Plane cut-away views of the enstrophy field $\mathcal{E}(x, t)$ at $t = 3,5,10$  computed using the optimized scheme at a spatial resolution of $128^3$.}
	\label{fig:TGV_cut_enstrophy}
\end{figure}

\begin{figure}
	\centering
	\begin{subfigure}{0.3\textwidth}
		\centering
		\includegraphics[width=\linewidth]{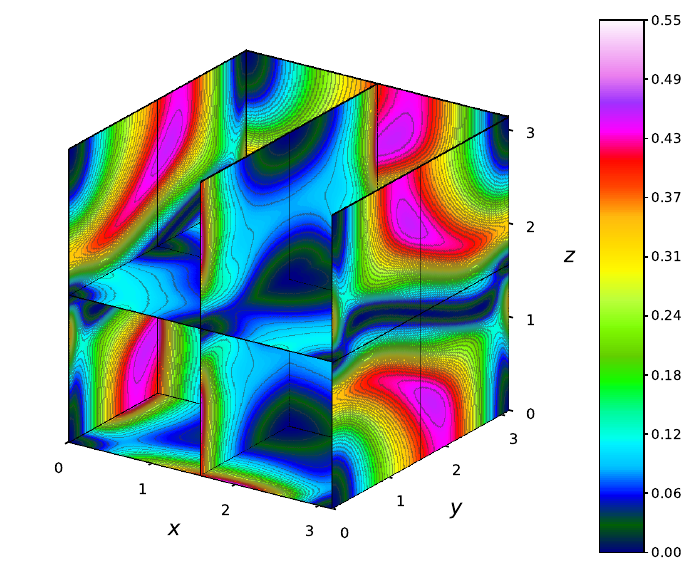}
		\caption{t=3}
	\end{subfigure}
	\begin{subfigure}{0.3\textwidth}
		\centering
		\includegraphics[width=\linewidth]{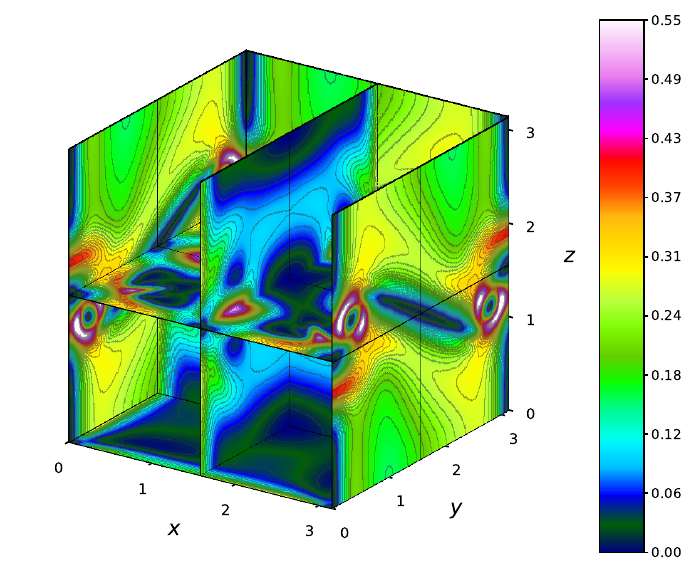}
		\caption{t=5}
	\end{subfigure}
	\begin{subfigure}{0.3\textwidth}
		\centering
		\includegraphics[width=\linewidth]{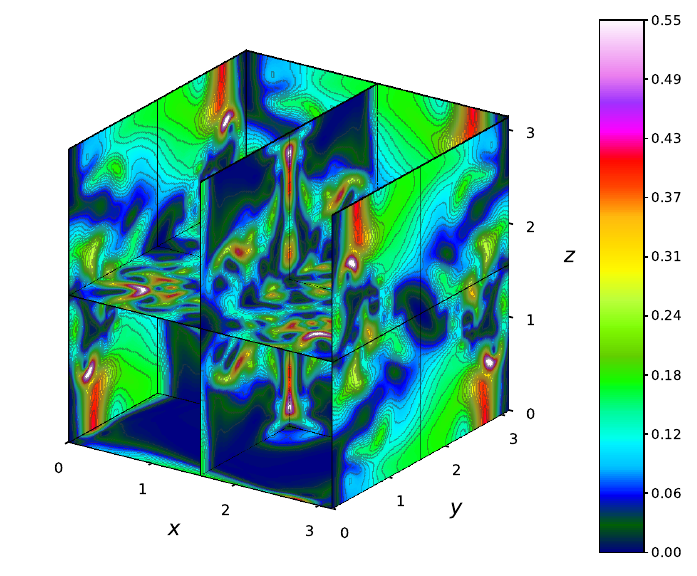}
		\caption{t=10}
	\end{subfigure}	
	\caption{ Plane cut-away views of the kinetic energy field $E_k(x, t)$ at $t = 3,5,10$  computed using the optimized scheme at a spatial resolution of $128^3$.}
	\label{fig:TGV_cut_energy}
\end{figure}

The dissipation characteristics are examined through the temporal evolution of the volume-averaged kinetic energy $E_k$ and enstrophy $\mathcal{E}$, defined by
\begin{equation}
	E_k =
	\frac{1}{2|\Omega|}
	\int_{\Omega}\rho|\boldsymbol{u}|^2\,\mathrm{d}V,
	\qquad
	\mathcal{E} =
	\frac{1}{2|\Omega|}
	\int_{\Omega}|\boldsymbol{\omega}|^2\,\mathrm{d}V,
\end{equation}
where $\boldsymbol{\omega}=\nabla\times\boldsymbol{u}$. 
For comparison, both quantities are normalized by their corresponding initial values, i.e., $E_k(t)/E_k(0)$ and $\mathcal{E}(t)/\mathcal{E}(0)$. 
The results obtained using  the low-storage VFV schemes with different weights on the $64^3$ and $128^3$ meshes are presented in Figures \ref{fig:TGV_comparison_64} and \ref{fig:TGV_comparison_128},  respectively.
Regarding the evolution of the kinetic energy, the optimized scheme exhibits a noticeably slower decay than the reference schemes. 
This behavior indicates that the optimized scheme exhibits lower numerical dissipation and thus better preserves flow structures across a broad range of spatial scales.
A similar trend can be observed in the evolution of the enstrophy. The optimized scheme maintains a higher enstrophy level than the reference scheme, suggesting that a larger amount of small-scale vortical motion is retained during the simulation. To further illustrate the evolution of the vortical structures and the associated energy distribution, Figures~\ref{fig:TGV_cut_enstrophy} and \ref{fig:TGV_cut_energy} present cutaway views of the enstrophy and kinetic energy fields, respectively, obtained with the optimized scheme at $t=3$, $5$, and $10$ on the $128^3$ mesh.

\begin{figure}
	\centering
	\includegraphics[width=.5\textwidth]{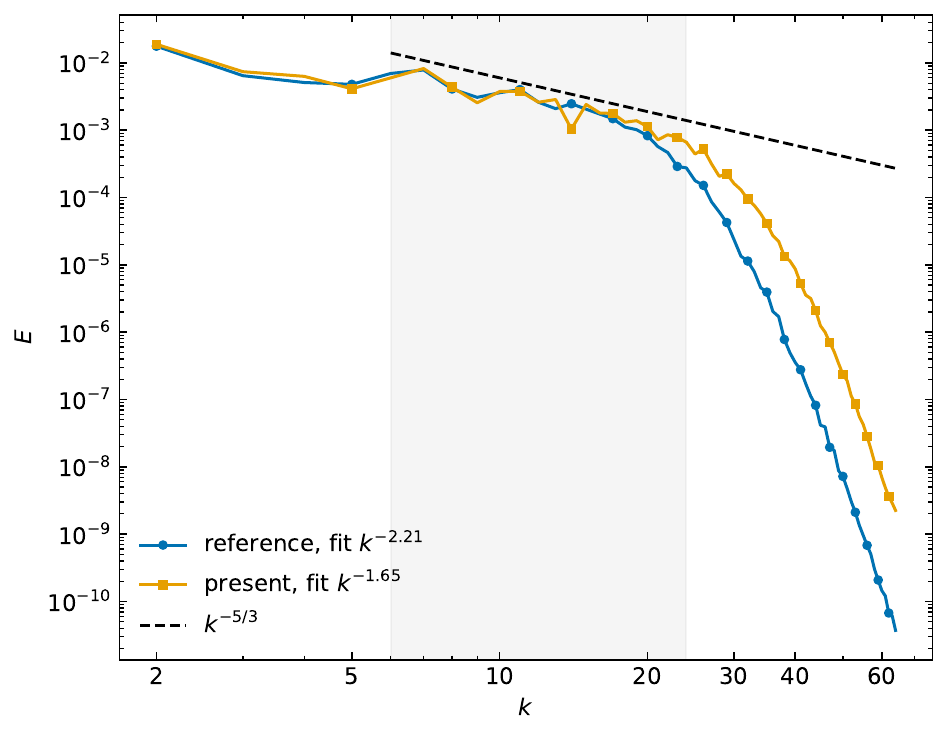}
	\caption{Comparison of the energy spectrum for the three-dimensional inviscid Taylor–Green vortex at \(t=10\), obtained using the optimized and reference low-storage VFV schemes.}
	\label{fig:TGV_energy_spectrum}
\end{figure}

\begin{figure}
	\centering
	\begin{subfigure}{0.49\textwidth}
		\centering
		\includegraphics[width=\linewidth]{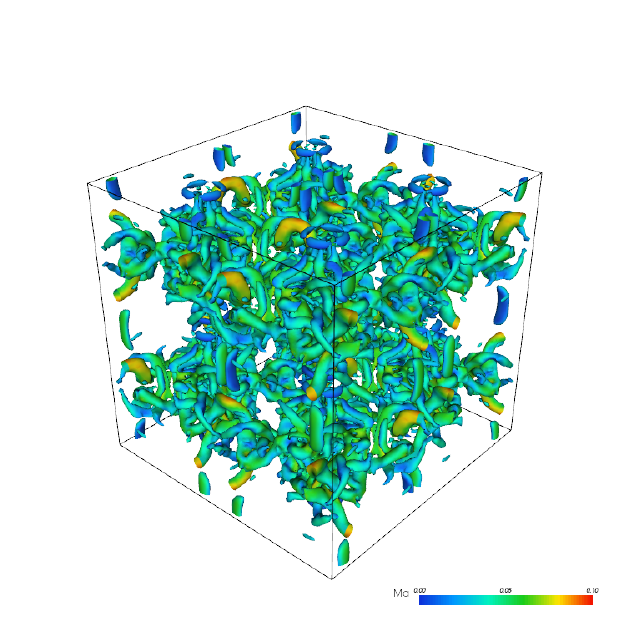}
		\caption{reference}
	\end{subfigure}
	\begin{subfigure}{0.49\textwidth}
		\centering
		\includegraphics[width=\linewidth]{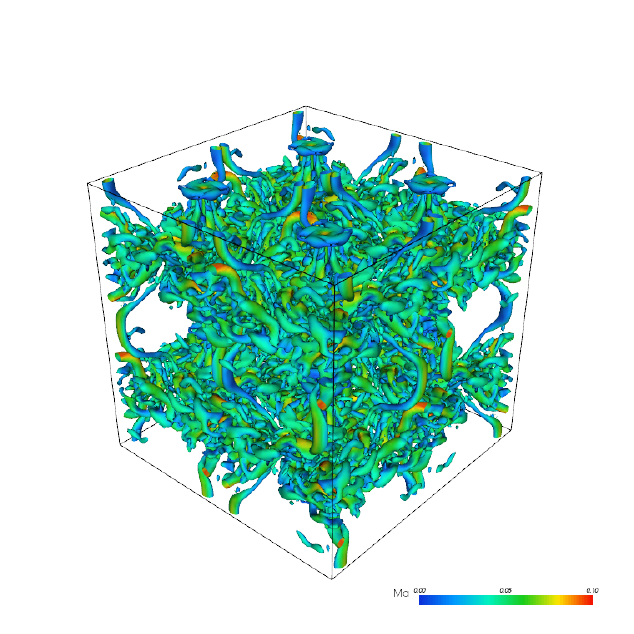}
		\caption{present}
	\end{subfigure}
	\caption{ Isosurfaces of $Q = 3$ for the three-dimensional non-viscous Taylor-Green vortex at $t = 10$.}
	\label{fig:TGV_Q}
\end{figure}

At sufficiently late times, the three-dimensional Taylor-Green vortex develops a broad range of turbulent scales, and the energy spectrum exhibits an approximately $k^{-5/3}$ scaling over part of the inertial range \cite{2009Construction}. A similar spectral behavior is commonly used as an
indicator of whether a numerical method can adequately represent the energy cascade in under-resolved turbulent simulations.  
In particular, the ability to recover the expected spectral slope on relatively coarse grids is often regarded as 
evidence of potential suitability for implicit large-eddy simulation (ILES) \cite{schranner2013physically}. Figure~\ref{fig:TGV_energy_spectrum} presents the energy spectrum at $t=10$. Compared with the reference scheme, the optimized scheme preserves the $k^{-5/3}$ scaling over a wider range of wavenumbers. In contrast, the reference scheme shows a more pronounced attenuation in the high-wavenumber region, indicating stronger numerical dissipation of the small-scale flow structures.
The improved small-scale resolution of the optimized scheme can also be observed from the instantaneous flow structures. Figure~\ref{fig:TGV_Q} shows the $Q=3$ isosurfaces at $t=10$. Compared with the reference scheme, the optimized scheme resolves richer and finer vortical structures, whereas the reference scheme exhibits a stronger loss of small-scale features. This observation is consistent with the slower high-wavenumber attenuation seen in the energy spectrum.

The computational cost is also compared in Table~\ref{tab:TGV_time}. 
The optimized scheme not only exhibits lower numerical dissipation and improved spectral resolution, but also requires considerably less CPU time than the reference scheme.
The computational cost is reduced by approximately $44.2\%$ and
$42.6\%$ on the $64^3$ and $128^3$ meshes, respectively. These results demonstrate that the optimized scheme improves both accuracy and computational efficiency.
\begin{table}[width=.6\linewidth,cols=5]
	\caption{CPU time comparison for the inviscid Taylor Green vortex}	\label{tab:TGV_time}
	\begin{tabular*}{\tblwidth}{@{} C|CC|CC@{} }
		\hline
		Mesh       &  \multicolumn{2}{c|}{$64^3$}   &  \multicolumn{2}{c}{$128^3$}  \\
		\hline
		Scheme & Reference   &Present & Reference   &Present   \\
		\hline			
		CPU time (s) &32\,773.0 & 18\,300.3 & 96\,873.5& 55\,635.8 \\
		CPU time reduction& -- & 44.2\% & -- & 42.6\%  \\				
		\hline   
	\end{tabular*}
\end{table}

\section{Conclusions} \label{sec:conclusion}

We have developed a low-storage variational finite volume (VFV) method for compressible flows on unstructured grids. By evaluating interfacial jumps only at face centers and exploiting the sparsity of basis function derivatives, the proposed method substantially reduces reconstruction matrix storage without incurring additional computational cost.
Furthermore, we have developed an EKI-based framework for optimizing derivative weights through long-time simulations of linear advection on high- and low-quality meshes. Numerical results for two- and three-dimensional benchmark problems demonstrate that the optimized scheme achieves its design order of accuracy, exhibits good robustness, and offers a more favorable trade-off between accuracy and computational cost than both the reference and non-optimized schemes.
The present optimization is restricted to isotropic meshes. Future work will extend the optimization of low-storage variational reconstruction to anisotropic meshes.

\section*{Acknowledgements}
This work was supported by the National Numerical Wind Tunnel Project, the National Natural Science Foundation of China (Grant 12372284), and the Science Challenge Project (Grant TZ2025016).

\appendix
\section{Basis functions and their spatial derivatives}\label{R}
The basis functions are constructed by subtracting the corresponding mean value from each polynomial term. Owing to their polynomial structure, many of their spatial derivatives vanish identically. For compactness and notational convenience, we introduce
\begin{equation}
X=\delta x_i,\qquad
Y=\delta y_i,\qquad
Z=\delta z_i,\qquad
a=\frac{1}{\Delta x_i},\qquad
b=\frac{1}{\Delta y_i},\qquad
c=\frac{1}{\Delta z_i}.
\end{equation}
The basis functions and their corresponding spatial derivatives are summarized in Table~\ref{tab:basis_derivatives}.
\begin{table}
	\centering
	\caption{Basis functions and their spatial derivatives.}
	\label{tab:basis_derivatives}
	
	\setlength{\tabcolsep}{2pt}
	\renewcommand{\arraystretch}{1.25}
	
	\begin{adjustbox}{max width=\textwidth}
		\begin{tabular}{c*{19}{c}}
			\toprule
			
			\textbf{Derivative}
			&
			$\varphi_{1,i}$
			&
			$\varphi_{2,i}$
			&
			$\varphi_{3,i}$
			&
			$\varphi_{4,i}$
			&
			$\varphi_{5,i}$
			&
			$\varphi_{6,i}$
			&
			$\varphi_{7,i}$
			&
			$\varphi_{8,i}$
			&
			$\varphi_{9,i}$
			&
			$\varphi_{10,i}$
			&
			$\varphi_{11,i}$
			&
			$\varphi_{12,i}$
			&
			$\varphi_{13,i}$
			&
			$\varphi_{14,i}$
			&
			$\varphi_{15,i}$
			&
			$\varphi_{16,i}$
			&
			$\varphi_{17,i}$
			&
			$\varphi_{18,i}$
			&
			$\varphi_{19,i}$
			\\
			
			\midrule
			
			$0$
			&
			$X-\bar X$
			&
			$Y-\bar Y$
			&
			$Z-\bar Z$
			&
			$X^2-\overline{X^2}$
			&
			$XY-\overline{XY}$
			&
			$XZ-\overline{XZ}$
			&
			$Y^2-\overline{Y^2}$
			&
			$YZ-\overline{YZ}$
			&
			$Z^2-\overline{Z^2}$
			&
			$X^3-\overline{X^3}$
			&
			$X^2Y-\overline{X^2Y}$
			&
			$X^2Z-\overline{X^2Z}$
			&
			$XY^2-\overline{XY^2}$
			&
			$XYZ-\overline{XYZ}$
			&
			$XZ^2-\overline{XZ^2}$
			&
			$Y^3-\overline{Y^3}$
			&
			$Y^2Z-\overline{Y^2Z}$
			&
			$YZ^2-\overline{YZ^2}$
			&
			$Z^3-\overline{Z^3}$
			\\
			
			\midrule
			
			$\partial_x$
			&
			$a$ & $0$ & $0$
			&
			$2aX$ & $aY$ & $aZ$
			&
			$0$ & $0$ & $0$
			&
			$3aX^2$ & $2aXY$ & $2aXZ$
			&
			$aY^2$ & $aYZ$ & $aZ^2$
			&
			$0$ & $0$ & $0$ & $0$
			\\
			
			$\partial_y$
			&
			$0$ & $b$ & $0$
			&
			$0$ & $bX$ & $0$
			&
			$2bY$ & $bZ$ & $0$
			&
			$0$ & $bX^2$ & $0$
			&
			$2bXY$ & $bXZ$ & $0$
			&
			$3bY^2$ & $2bYZ$ & $bZ^2$ & $0$
			\\
			
			$\partial_z$
			&
			$0$ & $0$ & $c$
			&
			$0$ & $0$ & $cX$
			&
			$0$ & $cY$ & $2cZ$
			&
			$0$ & $0$ & $cX^2$
			&
			$0$ & $cXY$ & $2cXZ$
			&
			$0$ & $cY^2$ & $2cYZ$ & $3cZ^2$
			\\
			
			\midrule
			
			$\partial_{xx}$
			&
			$0$ & $0$ & $0$
			&
			$2a^2$ & $0$ & $0$
			&
			$0$ & $0$ & $0$
			&
			$6a^2X$ & $2a^2Y$ & $2a^2Z$
			&
			$0$ & $0$ & $0$
			&
			$0$ & $0$ & $0$ & $0$
			\\
			
			$\partial_{xy}$
			&
			$0$ & $0$ & $0$
			&
			$0$ & $ab$ & $0$
			&
			$0$ & $0$ & $0$
			&
			$0$ & $2abX$ & $0$
			&
			$2abY$ & $abZ$ & $0$
			&
			$0$ & $0$ & $0$ & $0$
			\\
			
			$\partial_{xz}$
			&
			$0$ & $0$ & $0$
			&
			$0$ & $0$ & $ac$
			&
			$0$ & $0$ & $0$
			&
			$0$ & $0$ & $2acX$
			&
			$0$ & $acY$ & $2acZ$
			&
			$0$ & $0$ & $0$ & $0$
			\\
			
			$\partial_{yy}$
			&
			$0$ & $0$ & $0$
			&
			$0$ & $0$ & $0$
			&
			$2b^2$ & $0$ & $0$
			&
			$0$ & $0$ & $0$
			&
			$2b^2X$ & $0$ & $0$
			&
			$6b^2Y$ & $2b^2Z$ & $0$ & $0$
			\\
			
			$\partial_{yz}$
			&
			$0$ & $0$ & $0$
			&
			$0$ & $0$ & $0$
			&
			$0$ & $bc$ & $0$
			&
			$0$ & $0$ & $0$
			&
			$0$ & $bcX$ & $0$
			&
			$0$ & $2bcY$ & $2bcZ$ & $0$
			\\
			
			$\partial_{zz}$
			&
			$0$ & $0$ & $0$
			&
			$0$ & $0$ & $0$
			&
			$0$ & $0$ & $2c^2$
			&
			$0$ & $0$ & $0$
			&
			$0$ & $0$ & $2c^2X$
			&
			$0$ & $0$ & $2c^2Y$ & $6c^2Z$
			\\
			
			\midrule
			
			$\partial_{xxx}$
			&
			$0$&$0$&$0$&$0$&$0$&$0$&$0$&$0$&$0$
			&
			$6a^3$
			&
			$0$&$0$&$0$&$0$&$0$&$0$&$0$&$0$&$0$
			\\
			
			$\partial_{xxy}$
			&
			$0$&$0$&$0$&$0$&$0$&$0$&$0$&$0$&$0$
			&
			$0$&$2a^2b$&$0$&$0$&$0$&$0$&$0$&$0$&$0$&$0$
			\\
			
			$\partial_{xxz}$
			&
			$0$&$0$&$0$&$0$&$0$&$0$&$0$&$0$&$0$
			&
			$0$&$0$&$2a^2c$&$0$&$0$&$0$&$0$&$0$&$0$&$0$
			\\
			
			$\partial_{xyy}$
			&
			$0$&$0$&$0$&$0$&$0$&$0$&$0$&$0$&$0$
			&
			$0$&$0$&$0$&$2ab^2$&$0$&$0$&$0$&$0$&$0$&$0$
			\\
			
			$\partial_{xyz}$
			&
			$0$&$0$&$0$&$0$&$0$&$0$&$0$&$0$&$0$
			&
			$0$&$0$&$0$&$0$&$abc$&$0$&$0$&$0$&$0$&$0$
			\\
			
			$\partial_{xzz}$
			&
			$0$&$0$&$0$&$0$&$0$&$0$&$0$&$0$&$0$
			&
			$0$&$0$&$0$&$0$&$0$&$2ac^2$&$0$&$0$&$0$&$0$
			\\
			
			$\partial_{yyy}$
			&
			$0$&$0$&$0$&$0$&$0$&$0$&$0$&$0$&$0$
			&
			$0$&$0$&$0$&$0$&$0$&$0$&$6b^3$&$0$&$0$&$0$
			\\
			
			$\partial_{yyz}$
			&
			$0$&$0$&$0$&$0$&$0$&$0$&$0$&$0$&$0$
			&
			$0$&$0$&$0$&$0$&$0$&$0$&$0$&$2b^2c$&$0$&$0$
			\\
			
			$\partial_{yzz}$
			&
			$0$&$0$&$0$&$0$&$0$&$0$&$0$&$0$&$0$
			&
			$0$&$0$&$0$&$0$&$0$&$0$&$0$&$0$&$2bc^2$&$0$
			\\
			
			$\partial_{zzz}$
			&
			$0$&$0$&$0$&$0$&$0$&$0$&$0$&$0$&$0$
			&
			$0$&$0$&$0$&$0$&$0$&$0$&$0$&$0$&$0$&$6c^3$
			\\
			
			\bottomrule
		\end{tabular}%
	\end{adjustbox}
	
\end{table}

\section{EKI convergence termination criteria}
\label{app:eki_convergence}

The accepted-state history consists of the initial ensemble and subsequently accepted candidate ensembles. Let \(\mathcal W_{\mathrm{old}}\) and \(\mathcal W_{\mathrm{recent}}\) denote the latest two consecutive, non-overlapping windows, each containing \(W\) states from this history. Let \(\bar\zeta_k^{\,\ell}=J^{-1}\sum_{j=1}^{J}\zeta_k^{(j),\ell}\) denote the ensemble mean of the \(k\)-th log parameter at state \(\ell\).
The inter-window parameter and loss variations are
\begin{equation}
\begin{aligned}
\Delta_\zeta
&=\max_k\left|
\operatorname{median}_{\ell\in\mathcal W_{\mathrm{recent}}}\bar\zeta_k^{\,\ell}
-\operatorname{median}_{\ell\in\mathcal W_{\mathrm{old}}}\bar\zeta_k^{\,\ell}
\right|,\\[2mm]
\Delta_{\mathcal L,q}
&=\frac{
\left|
\operatorname{median}_{\ell\in\mathcal W_{\mathrm{recent}}}\overline{\mathcal L}_q^{\,\ell}
-\operatorname{median}_{\ell\in\mathcal W_{\mathrm{old}}}\overline{\mathcal L}_q^{\,\ell}
\right|}
{\operatorname{median}_{\ell\in\mathcal W_{\mathrm{old}}}\overline{\mathcal L}_q^{\,\ell}},
\qquad q\in\mathcal Q.
\end{aligned}
\end{equation}
For the current ensemble, the relative ensemble dispersion is
\begin{equation}
\omega_{\mathrm{geo},k}
=\exp\!\left(\frac{1}{J}\sum_{j=1}^{J}\zeta_k^{(j)}\right),
\qquad
s_{\omega,k}^{\mathrm{rel}}=\frac{s_{\omega,k}}{\omega_{\mathrm{geo},k}},
\qquad
\sigma_\omega^{\mathrm{rel}}=\max_k s_{\omega,k}^{\mathrm{rel}},
\end{equation}
where \(s_{\omega,k}\) is the standard deviation of the physical weights across the ensemble, computed with divisor \(J\).

Once the history contains at least \(N_{\min}=2W\) states,
the iterations terminate after an acceptance if
\begin{equation}
  \Delta_\zeta<\zeta_{\mathrm{tol}}
  \quad\text{and}\quad
  \left[
    \min_{q\in\mathcal Q}\Delta_{\mathcal L,q}<\tau_{\mathcal L}
    \quad\text{or}\quad
    \sigma_\omega^{\mathrm{rel}}<\mathrm{std}_{\mathrm{tol}}
  \right],
\end{equation}
where \(\mathcal Q=\{\mathrm{all},\mathrm{high},\mathrm{low}\}\),
and \(\zeta_{\mathrm{tol}}\) and \(\mathrm{std}_{\mathrm{tol}}\)
are the tolerances for log-parameter changes and relative
ensemble spread, respectively.

The iterations also terminate when \(p\ge N_{\mathrm{tol}}\)
or \(N_{\max}\) outer iterations have been completed,
where \(p\) counts consecutive outer iterations
without a reference update.

\section{Baseline runtimes and parameter selection}
\label{app:eki_baseline}

\subsection{Baseline runtimes}

Let \(s=1,\ldots,S\) index the computational resources used for the forward model, and let \(q=1,2\) represent the high- and low-quality mesh conditions, respectively. The baseline calculation employs a prescribed reference weight vector
\(\boldsymbol{\omega}_{\mathrm{ref}}\), which is not necessarily identical to the optimization starting vector \(\boldsymbol{\omega}_{\mathrm{sta}}\).
The low-storage VFV solver is executed $B$ times for each configuration $(s,q)$, 
with the runtime of the $r$-th replicate ($r=1,\dots,B$) denoted by \(t_{s,q,r}\).

To exclude failed executions, only finite, positive runtimes are retained. Let \(\mathcal R_{s,q}\)  denote the set of successful replicate runs, with cardinality \(m_{s,q}=|\mathcal R_{s,q}|\). For a given resource $s$ and mesh condition $q$, the reference CPU time is determined by
\begin{equation}
	T_{\mathrm{cpu},s,q}^{\mathrm{ref}}=\operatorname{median}_{r\in\mathcal R_{s,q}}t_{s,q,r}.
\end{equation}
When a forward model is evaluated under configuration $(s,q)$, we set $T_{\mathrm{cpu}}^{\mathrm{ref}}
=T_{\mathrm{cpu},s,q}^{\mathrm{ref}}$, which remains fixed throughout all subsequent EKI iterations.

\subsection{Runtime noise estimate}
Even when the weights are fixed, repeated solver runs may take different amounts of CPU time. Because CPU time enters the forward-model output, these fluctuations can affect the value of loss function. We estimate their relative scale from the baseline repeats and use it to set the loss tolerance.

Define the mean runtime on each resource
\begin{equation}
	\bar t_{s,q}
	=\frac{1}{m_{s,q}}\sum_{r\in\mathcal R_{s,q}}t_{s,q,r}.
\end{equation}
The pooled relative standard deviation for mesh condition \(q\) is
\begin{equation}
	\nu_{q,\mathrm{std}}
	=
	\left[
	\frac{
		\displaystyle\sum_{s=1}^{S}
		\sum_{r\in\mathcal R_{s,q}}
		\left(\frac{t_{s,q,r}-\bar t_{s,q}}{T_{\mathrm{cpu},s,q}^{\mathrm{ref}}}\right)^2
	}{
		\displaystyle\sum_{s=1}^{S}(m_{s,q}-1)
	}
	\right]^{1/2}.
\end{equation}
Each resource is centered using its own mean before the fluctuations are combined. Differences in the average runtime between resources therefore do not directly enter this noise estimate.

A second estimate is obtained from pairs of repeated runs on the same resource. Collect the pairwise differences
\begin{equation}
	\mathcal D_q
	=
	\left\{
	\frac{t_{s,q,r}-t_{s,q,u}}{\sqrt{2}\,T_{\mathrm{cpu},s,q}^{\mathrm{ref}}}:
	s=1,\ldots,S,\quad
	r,u\in\mathcal R_{s,q},\quad r<u
	\right\}.
\end{equation}
Let \(d_{q,\mathrm{med}}=\operatorname{median}_{d\in\mathcal D_q}d\).
The scaled median absolute deviation is
\begin{equation}
	\nu_{q,\mathrm{MAD}}
	=c_{\mathrm{MAD}}\,
	\operatorname{median}_{d\in\mathcal D_q}
	|d-d_{q,\mathrm{med}}|.
\end{equation}
Here \(c_{\mathrm{MAD}}=1/\Phi^{-1}(3/4)\) is the usual normal-distribution scaling factor, and \(\Phi\) is the standard normal cumulative distribution function. The implementation uses its rounded numerical value. The division by \(\sqrt{2}\) puts differences between two independent runs with the same runtime variance on the standard-deviation scale of a single run.

The adopted relative runtime fluctuation is
\begin{equation}
	\nu_q=\max\{\nu_{q,\mathrm{std}},\nu_{q,\mathrm{MAD}}\},
	\qquad
	\nu_t=\max_{q=1,2}\nu_q.
\end{equation}

\subsection{Loss tolerance}

Let \(\kappa_L>0\) denote the prescribed scaling factor that maps relative runtime fluctuation to the loss noise scale, and let \(\tau_{\mathcal L,\min}>0\) be the prescribed lower bound. The resulting loss tolerance is
\begin{equation}
	\tau_{\mathcal  L,\mathrm{noise}}
	=\kappa_L\nu_t\sqrt{\frac{2}{J}},
	\qquad
	\tau_{\mathcal L}
	=\max\{\tau_{\mathcal  L,\min},\tau_{\mathcal  L,\mathrm{noise}}\}.
\end{equation}
This formula provides an empirical rule for setting the loss
tolerance from the measured relative runtime fluctuation
\(\nu_t\). The resulting \(\tau_{\mathcal{L}}\) is used both to assess
candidate improvements relative to the accepted reference losses
and to check loss stabilization between the two accepted-state
windows.

At least two valid replicates per configuration ($m_{s,q}\geq 2 $) are required for the noise estimation described above. While a single run ($m_{s,q} =1 $) suffices for a preliminary feasibility check, it cannot capture runtime fluctuations. In such cases, the loss tolerance defaults to its prescribed lower bound.
\subsection{Parameter tolerance}

The parameter tolerance in logarithmic coordinates is set as
\begin{equation}
	\zeta_{\mathrm{tol}}
	=\log(1+\delta_{\mathrm{res}}),
\end{equation}
where \(\delta_{\mathrm{res}}>0\) is the prescribed relative
resolution of the weights.
The tolerance for the relative ensemble spread,
\(\mathrm{std}_{\mathrm{tol}}>0\), is specified separately.

\subsection{Parameter settings}

The parameter values used for these calculations are listed in Table~\ref{tab:eki_baseline_parameters}.

\begin{table}
	\centering
	\caption{Parameter values for noise and tolerance calculations.}
	\label{tab:eki_baseline_parameters}
	\small
	\renewcommand{\arraystretch}{1.15}
	\begin{tabular}{@{}p{0.19\linewidth}p{0.55\linewidth}p{0.20\linewidth}@{}}
		\toprule
		Symbol & Description & Value\\
		\midrule
		\(B\)
		& Number of baseline repeats per resource and condition
		& \(3\)\\
		\(c_{\mathrm{MAD}}\)
		& Normal-distribution scaling factor for MAD
		& \(1.4826\)\\
		\(\kappa_L\)
		& Noise multiplier in the loss-tolerance rule
		& \(2.5\)\\
		\(\tau_{L,\min}\)
		& Minimum loss tolerance
		& \(0.01\)\\
		\(\delta_{\mathrm{res}}\)
		& Relative resolution used to set the parameter tolerance
		& \(0.0125\)\\
		\(\mathrm{std}_{\mathrm{tol}}\)
		& Tolerance for the relative spread of the physical weights
		& \(0.01\)\\
		\bottomrule
	\end{tabular}
\end{table}

\section{Data set generation for 2D}\label{2d_para}

The parameters domain for initial condition sampling are set as $k_m\in[0.1\pi/h , 0.7\pi/h]$ and $\theta=\frac{\pi}{4}$ for 2D. 
The CFL number for local pseudo time step is 10 for both quadrilateral and triangular meshes. Other parameter settings are shown in Table \ref{2d_EKI_par}.


\begin{table}[width=.9\linewidth,cols=12]
	\caption{EKI optimization parameters on two-dimensional meshes.}\label{2d_EKI_par}
	\begin{tabular*}{\tblwidth}{@{}CCCCCCCCCCCC@{} }
		\toprule
		Mesh type& $J$ & $\boldsymbol{\sigma}_{\mathrm{psd}}$ &  $\boldsymbol{\omega}_{\text{sta}}$  &  $\gamma_{\text{min}}$ & $\gamma_{\text{max}}$  &$N_{\text{max}}$ & $N_{\text{tol}}$ &  $W$   &$\text{res}_{\text{ord}}$ & $\Delta t$ & $\kappa$\\
		\midrule
		Quadrilateral& 32 & 0.2 & 1.0 &  1.0 &  $1.0\times 10^{4}$ & 200  &  13  & 7 &    7   &  0.0625 & 1.5\\
		\midrule
		Triangle       & 32 & 0.2 & 1.0 &  1.0 &  $1.0\times 10^{4}$ &200  &  13 & 7 &    8   & 0.1 & 1.5 \\
		\bottomrule
	\end{tabular*}
\end{table}


\bibliographystyle{elsarticle-num}
\bibliography{cas-refs}

\end{document}